\documentclass[11pt]{article}
\usepackage{latexformat}
\pdfoutput=1
\usepackage{amsmath,bbm,array,amsfonts,graphicx,wrapfig,lscape,float,mathtools,multirow,longtable,amsthm,upgreek,mathrsfs}
\usepackage[dvipsnames]{xcolor}
\usepackage{stackrel}
\usepackage[all]{xy}
\usepackage[bottom]{footmisc}
\usepackage{tikz}
\usepackage{physics}    
\usepackage{bm}
\usepackage[capitalize]{cleveref}
\AddToHook{cmd/appendix/before}{\crefalias{section}{appendix}}
\usepackage{color}
\usepackage{enumitem}
\usepackage{diagbox}
\numberwithin{equation}{section}
\numberwithin{figure}{section}
\numberwithin{table}{section}
\usepackage{pgfplots}
\usepackage{booktabs}
\usepackage{array}     
\usepackage{tabularx}
\pgfplotsset{compat=1.14}
\usepackage{makecell}
\usepackage[utf8]{inputenc}
\usepackage{comment}  
\usepackage{framed}
\usepackage[most]{tcolorbox}

\allowdisplaybreaks

\newtheorem{theorem}{Theorem}[section]

\newtheorem{lemma}[theorem]{Lemma}

\renewcommand{\d}{\mathrm{d}}
\newcommand{\D}{\mathrm{D}}
\newcommand{\U}{\mathrm{U}}
\newcommand{\SU}{\mathrm{SU}}

\newcommand{\SO}{\mathrm{SO}}

\newcommand{\ee}{\mathrm{e}}
\newcommand{\ii}{\mathrm{i}}

\definecolor{notered}{rgb}{0.80,0.00,0.00}
\definecolor{noteblue}{rgb}{0.00,0.25,0.80}
\definecolor{notegreen}{rgb}{0.00,0.55,0.15}

\usepackage[toc,page]{appendix}

\usepackage{tocloft}

	\title{Maulik--Okounkov $R$-Matrices from M5-M5 Scattering}
	
	\author[a,b,c]{Jiakang Bao,}
    \author[d,e]{Dongao Zhou}
	
	\affiliation[a]{
		Department of Physics, Yonsei University, Seoul 03722, Republic of Korea}
	\affiliation[b]{
		School of Physics, Korea Institute for Advanced Study, 85 Hoegi-ro, Dongdaemun-gu, Seoul 02455, Korea}
	\affiliation[c]{
		Department of Physics, Institute of Science Tokyo, Ookayama 2-12-1, Meguro-ku, Tokyo, 152-8551, Japan}
    \affiliation[d]{Kavli Institute for the Physics and Mathematics of the Universe,\\
    University of Tokyo, Kashiwa, Chiba 277-8583, Japan}
    \affiliation[e]{
        Department of Physics, The University of Tokyo, 7-3-1 Hongo, Bunkyo-ku, Tokyo 113-0033, Japan
    }
	       
	\emailAdd{jiakang.bao@yonsei.ac.kr}
    \emailAdd{dongao.zhou@ipmu.jp}
	
	\preprint{
		\begin{flushright}
			
		\end{flushright}
	}

	\abstract{In the 5d Chern--Simons theory from twisted M-theory with the $\Omega$-deformation, the M5-branes wrapping holomorphic curves become surface defects. We compute the scattering of two M5-branes at the leading order and obtain the (classical) Maulik--Okounkov $R$-matrix. We consider both the $\mathfrak{gl}_1$ and the general $\mathfrak{gl}_K$ cases. By changing the geometry in the holomorphic directions, we also extend the discussions to the trigonometric and elliptic cases. In these two cases, certain geometric twists of the holomorphic directions would give rise to the slopes in the K-theoretic stable envelopes and the dynamical parameters in the elliptic $R$-matrices. Moreover, we discuss the connection of the 5d Chern--Simons setting to the physical construction of the stable envelopes by Dedushenko and Nekrasov, and we propose that the two pictures are unified under M-theory.
	}

\begin{document}
	\maketitle

\section{Introduction and Summary}\label{intro}
A holomorphic-topological theory is a gauge theory that is holomorphic along some directions of the spacetime and topological along the others. Such theories provide deep insights into quantum integrable systems. A prominent example would be the 4d Chern--Simons (CS) theory \cite{Nekrasov1996,Costello:2013zra,Costello:2017dso,Costello:2018gyb,Costello:2019tri} with two topological directions and one (complex) holomorphic direction. In this setting, the amplitudes of two Wilson lines stretched in the two topological directions give rise to the $R$-matrix that solves the Yang--Baxter equation (YBE) due to the topological invariance. One could get the rational, trigonometric, and elliptic $R$-matrix depending on the geometry of the holomorphic direction. In particular, the spectral parameter can be interpreted as the separation of the two Wilson lines in the holomorphic direction. Various integrable lattice models would then arise from the configurations of the Wilson lines \cite{Witten:2016spx,Costello:2017dso,Costello:2018txb}.

In this paper, we shall focus on the 5d $\mathfrak{gl}_K$ CS theory that arises from the twisted M-theory with the $\Omega$-deformation \cite{Costello:2016nkh}. Throughout this paper, we shall put it on $\mathbb{R}_t\times\mathbb{C}_P\times\mathbb{C}^\times_X$ with $\mathbb{R}_t$ (resp.~$\mathbb{C}_P$ and $\mathbb{C}^\times_X$) being topological (resp.~holomorphic)\footnote{\label{fn:coordinates}Notice that $X$ is not a coordinate on $\mathbb{C}^\times$, but rather a coordinate on the cylinder $\mathbb{C}/2\pi\ii\mathbb{Z}$. However, to make the notation less cumbersome and to emphasise the parametrisation using $X$, we shall abuse the notation and write it as $\mathbb{C}^\times_X$. In the literature, the theory is also often written in terms of a multiplicative coordinate on $\mathbb{C}^\times$ (such as in \cite{Haouzi:2024qyo}). We shall denote the coordinates in this convention by $(x,z)$ on $\mathbb{C}_x\times\mathbb{C}^\times_z$, where $z$ is the multiplicative coordinate on $\mathbb{C}^\times$. Then the canonical holomorphic 1-form on $\mathbb{C}^\times_z$ is $\d z/z=\d X$. The two sets of coordinates are related by $z=\ee^X$ and $x=P\ee^{-X}$, or equivalently, $X=\log z$ and $P=xz$. We have $\d P\wedge\d X=\d P\wedge\d z/z=\d x\wedge\d z$ and $\{P,X\}_{\mathrm{Poisson}}=\{x,z\}_{\mathrm{Poisson}}=1$. In other words, the map $(x,z)\mapsto(P,X)$ is a holomorphic symplectomorphism from $\mathbb{C}_x\times\mathbb{C}^\times_z$ to $\mathbb{C}_P\times\mathbb{C}^\times_X\cong T^*\mathbb{C}^\times$. The map is non-linear, and hence does not preserve the Moyal product. However, the general theory of deformation quantisation still guarantees that there exists a differential operator $\mathsf{D}=1+O\left(\kappa^2\right)$ such that $\mathsf{D}(f\star_{xz}g)=(\mathsf{D}f)\star_{PX}(\mathsf{D}g)$ for any functions $f$ and $g$, where $\star_{xz}$ and $\star_{PX}$ are the standard Moyal products in the coordinates $(x,z)$ and $(P,X)$ respectively. Therefore, the theory written in the coordinates $(x,z)$ is equivalent to \eqref{5dCSaction} up to a local field redefinition defined by $\mathsf{D}$.}. The action reads
\begin{equation}
    S=\frac{1}{4\pi^2\varepsilon_1}\int_{\mathbb{R}_t\times\mathbb{C}_P\times\mathbb{C}^\times_X}\d P\wedge\d X\wedge\tr\left(\frac{1}{2}A\star\d A+\frac{1}{3}A\star A\star A\right)\;,\label{5dCSaction}
\end{equation}
where $A$ is a partial $\mathfrak{gl}_K$ connection given by
\begin{equation}
    A=A_t\d t+A_{\overline{P}}\d\overline{P}+A_{\overline{X}}\d\overline{X}\;.
\end{equation}
Here, $\star$ is the Moyal product with the non-commutative parameter $\kappa$:
\begin{equation}
    (f\star g)=\sum_{n\geq0}\frac{1}{n!}\left(\frac{\kappa}{2}\right)^n\sum_{k=0}^n(-1)^k\binom{n}{k}\left(\partial_P^{n-k}\partial_X^kf\right)\left(\partial_X^{n-k}\partial_P^kg\right)\;.
\end{equation}
This indicates the non-commutativity of the holomorphic coordinates, namely, $[P,X]_\star=\kappa$.

As mentioned above, this theory was derived in \cite{Costello:2016nkh} as the protected sector of the twisted M-theory on the $\Omega$-background \cite{Nekrasov:2002qd,Nekrasov:2003rj,Nekrasov:2010ka,Hellerman:2011mv,Hellerman:2012zf}. For $\mathfrak{gl}_1$, the 11-dimensional spacetime is $\mathbb{C}_{\varepsilon_1}\times\mathbb{C}_{\varepsilon_2}\times\mathbb{C}_{\varepsilon_3}\times\mathbb{R}_t\times\mathbb{C}_P\times\mathbb{C}^\times_X$ with the Calabi--Yau condition $\varepsilon_1+\varepsilon_2+\varepsilon_3=0$. Replacing $\mathbb{C}_{\varepsilon_2}\times\mathbb{C}_{\varepsilon_3}$ with the Taub--NUT space $\mathrm{TN}_K$ gives the general $\mathfrak{gl}_K$ case. For our purpose here, we will also consider more general geometries for the two holomorphic directions.

The 5d CS theory has been studied from various aspects. For instance, Koszul duality and twisted holography arise in this context \cite{Costello:2017fbo,Ishtiaque:2018str,Costello:2018zrm,Costello:2020jbh}. One may also consider more general backgrounds such as the conifold \cite{Ashwinkumar:2024bib}.

For these discussions, there are also two kinds of defects in this framework\footnote{In general, they can also occupy other directions in $\mathbb{C}^3_{\varepsilon_1,\varepsilon_2,\varepsilon_3}$, or in $\mathbb{C}_{\varepsilon_1}\times\mathrm{TN}_K$ in the $\mathfrak{gl}_K$ case.}:
\begin{itemize}
    \item The M2-branes wrapping $\mathbb{C}_{\varepsilon_1}\times\mathbb{R}_t$ become the topological line defects along $\mathbb{R}_t$;
    \item The M5-branes wrapping $\mathbb{C}_{\varepsilon_2}\times\mathbb{C}_{\varepsilon_3}\times \mathbb{C}^\times_X$ become the holomorphic surface defects along $\mathbb{C}_X^{\times}$. More generally, they can wrap arbitrary holomorphic curves in $\mathbb{C}_P\times\mathbb{C}_X^{\times}$.
\end{itemize}
One may then compute the scattering amplitudes among these defects. In particular, the absence of the gauge anomaly in the coupled system determines the operator algebras on the defects from Feynman diagram computations \cite{Gaiotto:2019wcc,Oh:2020hph,Oh:2021wes,Oh:2021bwi}. Here, $\varepsilon_1$ serves as the loop-counting parameter (while $\kappa=\sqrt{-\varepsilon_2\varepsilon_3}$). In general, each propagator $\langle AA\rangle$ and each insertion of the background field $A^{(0)}$ from the back reaction of a brane would contribute to one $\varepsilon_1$ order. The leading bulk interaction, which is the cubic vertex of the 5d CS action, would contribute to one $1/\varepsilon_1$ order.

The algebra on the M2-branes in this theory is then expected to be the affine Yangian $Y\left(\widehat{\mathfrak{gl}}_K\right)$, and the algebra on the M5-branes should be the affine $\mathcal{W}$-algebra associated to $\mathfrak{gl}_K$. By considering the M2-M5 intersection\footnote{As it is clear from the directions the branes extend in the 11-dimensional spacetime, they do not really intersect each other. However, for convenience, we shall simply use the words intersections and crossings when discussing such configurations.}, one may obtain the Miura operator $\mathcal{L}$ which intertwines the representations on the two branes \cite{Gaiotto:2020dsq,Gaiotto:2023ynn,Haouzi:2024qyo,Ishtiaque:2024orn,Ashwinkumar:2024vys}. See also, for example, \cite{Prochazka:2018tlo,Rapcak:2019wzw,Eberhardt:2019xmf,Harada:2021xnm}, for the Miura operators for the $\mathcal{W}$-algebras and their $q$-deformations. Given two successive M2-M5 intersections and their corresponding Miura operators $\mathcal{L}_1$, $\mathcal{L}_2$, it is known that they satisfy a relation reminiscent of the YBE:
\begin{equation}
    R\mathcal{L}_1\mathcal{L}_2=\mathcal{L}_2\mathcal{L}_1R\;,
\end{equation}
where $R$ is the Maulik--Okounkov (MO) $R$-matrix \cite{Maulik:2012wi}.

Mathematically, the MO $R$-matrix is constructed from stable envelopes in \cite{Maulik:2012wi}. See also \cite{Okounkov:2015spn,okounkov2017enumerative} for reviews on this topic. In short, given a smooth holomorphic symplectic variety $\mathcal{X}$ with the torus action $T$, let $\mathsf{A}\subset T$ be the sub-torus that preserves the symplectic form. The lattice of the cocharacters of $\mathsf{A}$ (extended to a real vector space) would be divided into different chambers. The stable envelope, which depends on the chamber, is the unique map from $H^*_T\left(\mathcal{X}^{\mathsf{A}}\right)$ to $H^*_T(\mathcal{X})$ satisfying certain conditions. The MO $R$-matrix, as an endomorphism of $H^*_T\left(\mathcal{X}^{\mathsf{A}}\right)$, is then the transition between the stable envelopes of two chambers.

The stable envelopes also have K-theoretic \cite{Okounkov:2015spn,Okounkov:2016sya,Smirnov:2016vaw,rimanyi2015trigonometric,Aganagic:2017gsx} and elliptic \cite{Aganagic:2016jmx,felder2018elliptic,Smirnov:2018drm,Rimanyi:2019zyi,Okounkov2021inductive,Okounkov:2020nql} generalisations. Recently, the discussions have also been extended to non-symplectic varieties \cite{Tamagni:2023wan,Ishtiaque:2023acr} and to critical cohomology/K-theory \cite{Cao:2025yng,Cao:2026pir,Cao:2026vwf,Cao:2026vnl}.

There is a nice physical interpretation of the stable envelopes given by Dedushenko and Nekrasov \cite{Dedushenko:2021mds,Dedushenko:2023qjq} and by Bullimore and Zhang \cite{Bullimore:2021rnr}. In this paper, we shall mainly follow the Dedushenko--Nekrasov (DN) construction, where there is an explicit Type IIA brane realisation. In the physical setup, one considers some 3d $\mathcal{N}=4$ quiver gauge theory with Higgs branch $\mathcal{X}$ on $\mathbb{R}_s\times E_\tau$ (where $E_\tau$ is a 2-torus). In the rational limit where $E_\tau$ reduces to a point, this gives an equivariant $\mathcal{N}=4$ supersymmetric quantum mechanics (SQM) with target $\mathcal{X}$. There, the real mass parameter $m(s)$ that takes value in $\text{Lie}(\mathsf{A}_{\mathbb{R}})$ would vary along the $\mathbb{R}_s$ direction. This leads to the mass Janus interface \cite{Bak:2003jk,Clark:2004sb,Gaiotto:2008sd}. In particular, when $m\neq0$ (resp.~$m=0$), the space of supersymmetric ground states is given by $H^*_T\left(\mathcal{X}^{\mathsf{A}}\right)$ (resp.~$H^*_T(\mathcal{X})$). Changing from a non-zero $m$ to $m=0$ then corresponds to the stable envelope, and passing through this interface goes from one chamber to another as it is the case for the $R$-matrix. By considering the 2d and 3d theory with $S^1$ and $E_\tau$ respectively instead of a point, we can also get the K-theoretic and elliptic versions.

In the 5d CS theory, since the Miura operators can be realised as the M2-M5 intersections and can be computed perturbatively, it is natural to wonder if the M5-M5 intersection\footnote{We also remark that the intersection of surface defects in 6d CS theory was recently studied in \cite{Ashwinkumar:2026vbk}.} would give the MO $R$-matrix. In fact, this was already suggested in \cite{Ishtiaque:2024orn}. Then a configuration of one M2-brane and two M5-branes intersecting pairwise would realise the $R\mathcal{L}\mathcal{L}$ relation. Moreover, three intersecting M5-branes would give rise to the YBE.

In this paper, we shall perform such perturbative computations for the M5-branes. It turns out that we need to consider the M5-branes wrapping some cylinders in the holomorphic directions. Moreover, to get non-trivial perturbative calculations, we should consider the configuration of the two M5-branes as follows. One M5-brane would be a point in $\mathbb{R}_t$, which will be called a horizontal brane. The other M5-brane would extend along $\mathbb{R}_t$, and we shall refer to it as a tilted brane. An illustration can be found in \cref{fig_crossing_configuration}. These M5-branes would be points on the plane $\mathbb{C}_P$ and extend along $\mathbb{C}^\times_X$, and their separation on $\mathbb{C}_P$ would correspond to the spectral parameter in the MO $R$-matrix. By changing the geometry for $P$, we can also implement the trigonometric and elliptic cases. Incidentally, it is worth mentioning that the coordinates $(P,X)$ were also considered in \cite{Tamagni:2026zuu} recently with the limit $\varepsilon_1\rightarrow0$.

We shall start with the Feynman diagram computations for a single M5-brane. We find that either the horizontal or the tilted brane would still give the $\mathcal{W}$-algebra as one may expect. Then we shall consider the M5-M5 intersection and derive the classical $R$-matrix. It turns out that regardless of the rational, trigonometric, or elliptic case, the operator algebra on the M5-brane looks the same at the leading order. However, for these three cases, the leading order computations of the intersecting M5-branes would give the desired rational, trigonometric, and elliptic $R$-matrices. The reason is that the computations are local when obtaining the operator algebra on the M5-brane. For the $R$-matrices, the calculations are global where we integrate over $P$. Therefore, the geometry for $P$, which differs in the three cases, would enter the results of the $R$-matrices.

In the trigonometric and elliptic cases where there are more compact directions, we may consider some extra twists realised by some quotients on the holomorphic directions. In the trigonometric case, this twist plays the role of the slope in the K-theoretic stable envelope \cite{Okounkov:2015spn,Okounkov:2016sya,Smirnov:2016vaw}. Moreover, the stable envelope is locally constant with respect to the slope and jumps when crossing the walls. We shall see that this phenomenon would also be recovered in the 5d CS computations. For the elliptic case, there will be more twists due to more compact directions, and these twists would combine into the dynamical parameter that appears in the dynamical YBE \cite{Felder:1994be,EtingofVarchenko1998,KonnoSmirnov2024}. There would also be shifts in the dynamical parameter coming from the effect of a third M5-brane. This would arise in the elliptic case due to the lack of non-compact directions compared to the rational and trigonometric cases.

With the computations from the 5d CS theory, it is natural to wonder how this could be related to the physical interpretation of the stable envelopes in the DN construction mentioned above. As we shall discuss, the 5d CS theory and the DN construction both have the twisted M-theory with the $\Omega$-deformation as their origin. More concretely, reducing on the Taub--NUT circle would be a D4-D6 system, which is described by the 5d CS theory with surface defects. If we instead reduce the angular circle in $\mathbb{C}^\times_X$, we would get a D0-D4 system, giving rise to the SQFT in the DN construction. We shall give a dictionary between the two pictures. For instance, the exchange of the two surface defects along the $\mathbb{R}_t$ direction would correspond to the mass Janus interface.

We notice that similar circle reductions have also been considered in the literature such as \cite{Dijkgraaf:2007sw,Witten:2009at}. In \cite{Dijkgraaf:2007sw}, different circle reductions would give different descriptions of the same BPS sector, relating certain instanton partition functions and chiral fermion conformal blocks. In \cite{Witten:2009at}, the same space of BPS states can also be computed via different circle reductions for a 6d $(2,0)$ theory put on $M_6=\mathbb{R}\times S^1\times\mathrm{TN}_k$. Here, we shall mainly consider the dynamical aspects of such constructions via the circle reductions.

As we shall mainly contemplate the computations at the $\varepsilon_1$-order, the discussions on all orders would require some further investigations. For instance, the gauge-invariant coupling between the tilted M5-brane and the bulk constructed in \cref{app:all_order_existence_of_tilted_brane} may be non-unique. Unlike the situation of the Yangian of finite type, we do not know a rigidity theorem in affine Yangian (and its relatives) stating the uniqueness of higher-order deformation of $R$-matrix. Without further constraints, we cannot simply push all the results here beyond the leading order. It could be possible that this ambiguity can be fixed by directly studying the reduction of the tilted M5-brane in the twisted M-theory with the $\Omega$-deformation. From the perspective of the correspondence with the DN construction, it would be interesting to consider this connection at all orders which might also in turn constrain the above ambiguity. Moreover, it is natural to wonder what one would get if the M5-branes are put on other holomorphic curves, or if one considers more general Calabi--Yau geometries. Recently, the MO $R$-matrix played the role of certain exchanging/gluing action in the study of spectral networks in \cite{Hollands:2026cho}. It would be nice to find any connections to the framework therein. There are also many other relevant topics that one could explore in future work.

\paragraph{The table of parameters} Since there are many notations and parameters in this paper, we list some of them in \cref{tab:parameters}. Here, we shall not consider stacks of multiple coincident M5-branes for simplicity. For a stack of $n$ coincident M5-branes, the spin-1 current $J$ of the operator algebra would have level $\psi_0=n/\kappa^2=-n/(\varepsilon_2\varepsilon_3)$ with $J(w)J(z)\sim\psi_0/(w-z)^2$.
{\renewcommand{\arraystretch}{1.3}
\begin{longtable}{@{}>{\raggedright\arraybackslash}p{0.15\linewidth}>{\raggedright\arraybackslash}p{0.33\linewidth}>{\raggedright\arraybackslash}p{\dimexpr0.52\linewidth-4\tabcolsep\relax}@{}}
Symbol & Definition/value & Meaning and origin \\ \hline
$\varepsilon_1$, $\varepsilon_2$, $\varepsilon_3$ & $\varepsilon_1+\varepsilon_2+\varepsilon_3=0$, $\varepsilon_2\varepsilon_3<0$ & $\Omega$-background parameters \\
$\hbar$ & $4\pi^2\varepsilon_1$ & Inverse of the prefactor in \eqref{5dCSaction}; counting the bulk loops \\
$\kappa$ & $\sqrt{-\varepsilon_2\varepsilon_3}>0$, equivalently $\kappa^2=\frac{1}{4}(\varepsilon_2-\varepsilon_3)^2-\frac{1}{4}\varepsilon_1^2$ & Non-commutativity parameter: $[P,X]_\star=\kappa$ \\
$\beta$ & $\varepsilon_1/\kappa$ & Expansion parameter of the $R$-matrix: $R(u)=1+\mathrm{sgn}(\lambda)\beta\rho(u)+O\left(\varepsilon_1^2\right)$ \\
$\alpha_s$ & $\kappa/(2\pi\ii)$, so that $\hbar\alpha_s^2=-\kappa^2\varepsilon_1$ & Surface defect coupling in \eqref{simplest_minimal_coupling} \\
$(P,X)$, $s$ & $s=\mathrm{Re}\,X$ & Holomorphic coordinates on $\mathbb{C}_P\times\mathbb{C}^\times_X$ (see \cref{fn:coordinates} for the relation to the coordinates $(x,z)$) and the radial time \\
$P_i$, $u_i$ & $P_i=-\kappa u_i$, $u=u_1-u_2$ & Positions of the M5-branes in $\mathbb{C}_P$ and the spectral parameters \\
$\lambda$ & $t_1(s)=\lambda(s-s_0)+t_2$ & Tilt of the M5 \\
$a_p$, $a_p^\dagger$ & $\left\{a_p,a_q^\dagger\right\}=\delta_{pq}$, $p,q\in\mathbb{Z}+\frac{1}{2}$ & Modes of the complex chiral fermion on an M5-brane, acting on the Fock space $\mathcal{F}$ with $a_p|\varnothing\rangle=0$ ($p<0$) and $a_q^\dagger|\varnothing\rangle=0$ ($q>0$) \\
$E_{qp}$, $j_n$ & $E_{qp}=\,:a_q^\dagger a_p:$, $j_n=\sum\limits_pE_{p+n,p}$ & Fermion bilinears and the normalised $\widehat{\mathfrak{u}}(1)$ current on an M5-brane \\
$\omega_j$, $\theta_j$ & $(P,X)\sim(P+\omega_j,X+2\pi\ii\theta_j)$ & Periods of $C_P=\mathbb{C}^\times$ or $E_\tau$ and the geometric twists ($\omega,\theta$ in the trigonometric case); $\theta$ plays the role of the slope \\
$\tau$, $z_\theta$ & $\tau=\omega_2/\omega_1$, $z_\theta=\theta_2-\tau\theta_1$ & Modulus of $E_\tau$ and the dynamical parameter in the elliptic case \\ \hline
\caption{Some important parameters used in this paper.}\label{tab:parameters}
\end{longtable}
}

\paragraph{Outline} The paper is organised as follows. In \cref{sec:5d_CS_Tilted_M5}, we introduce the horizontal and tilted M5-branes wrapping holomorphic curves. In \cref{currentalg}, we obtain the operator algebra on the M5. In \cref{intersectingM5}, we compute the $R$-matrix at leading order from the intersecting M5-branes. We then generalise the discussions to the $\mathfrak{gl}_K$ case in \cref{glK}, and to the trigonometric and elliptic cases in \cref{sec:trig_ell}, where we shall also see some special features in these cases. In \cref{sec:unification}, we give the correspondence between the 5d CS theory and the DN construction. The gauge invariance of the tilted M5-branes is considered in \cref{app:all_order_existence_of_tilted_brane}. In \cref{anomaly_cancellations_general}, we discuss the general framework of anomaly cancellations on defects and connections to Koszul duality. In \cref{appendix:proof_anomaly_cancellations}, we prove some identities that arise from the anomaly cancellations for horizontal and tilted M5-branes.

\section{The M5-Branes Wrapping Holomorphic Curves}\label{sec:5d_CS_Tilted_M5}
We shall mainly investigate the holomorphic surface defects of the 5d CS theory \eqref{5dCSaction} on $\mathbb{R}_t\times \mathbb{C}_P\times \mathbb{C}^{\times}_X$, with the gauge field $A=A_t\d t+A_{\overline{P}}\d\overline{P}+A_{\overline{X}}\d\overline{X}$ and the Moyal product in the coordinates $(P,X)$. The path integral is weighted by $\ee^{-S-S_{\mathrm{brane}}}$, where the action $S$ in \eqref{5dCSaction} already contains the factor $1/\hbar$ with $\hbar=4\pi^2\varepsilon_1$, and $S_{\mathrm{brane}}$ is the brane coupling \eqref{corrected_interaction}.

\paragraph{An automorphism of the affine Yangian} Let us first explain our motivation to put the M5-branes at fixed $P$. In general, the M5-branes (a.k.a.~holomorphic surface defects in 5d CS) can be put on arbitrary holomorphic curves in $\mathbb{C}_P\times\mathbb{C}^{\times}_X$. Here, we shall consider putting M5-branes on $P=P_0$, which reads $xz=P_0$ in terms of the coordinates $(x,z)$ in \cref{fn:coordinates}. This setup can be motivated from the following fact, which is most naturally stated in the coordinates $(x,z)$ (see also \cite[Appendix A.4]{Ishtiaque:2024orn}):
\begin{itemize}
    \item The standard outer automorphism that shifts the spectral parameter of the M2 representation $\mathcal{A}=\mathbb{C}\left\langle x,z^{\pm1}\right\rangle/[z,x]=\varepsilon_1$ of the affine Yangian $Y\left(\widehat{\mathfrak{gl}}_1\right)$ is given by
    \begin{equation}
    \tau_\sigma~:~\mathcal{A}\to\mathcal{A}\;,\quad z^{\pm 1}\mapsto z^{\pm 1}\;,\quad x\mapsto x+\sigma z^{-1}\;. 
\end{equation}
\end{itemize}
To see this, consider the vector representation $\rho_v$ acting on $\mathcal{V}_1(0)=\bigoplus\limits_{n\in\mathbb{Z}}\mathbb{C}[0]_n$ of the affine Yangian $Y\left(\widehat{\mathfrak{gl}}_1\right)$ given by
\begin{subequations}
    \begin{align}
        &\rho_v(h(u))=\frac{(u+\varepsilon_1z\partial_z-\varepsilon_2)(u+\varepsilon_1z\partial_z-\varepsilon_3)}{(u+\varepsilon_1z\partial_z)(u+\varepsilon_1z\partial_z+\varepsilon_1)}\;,\\
        &\rho_v(e(u))=\frac{1}{\varepsilon_1}z^{-1}(u+\varepsilon_1z\partial_z)^{-1}\;,\\
        &\rho_v(f(u))=-\frac{1}{\varepsilon_1}z(u+\varepsilon_1z\partial_z+\varepsilon_1)^{-1}\;,
    \end{align}
\end{subequations}
where the inverses are expanded formally at $u=\infty$. Conjugating the currents by $z^{\sigma/\varepsilon_1}$ gives the above shift automorphism:
\begin{equation}
    z^{\sigma/\varepsilon_1}\rho_0(e(u))z^{-\sigma/\varepsilon_1}=\frac{1}{\varepsilon_1}z^{-1}(u-\sigma+\varepsilon_1z\partial_z)^{-1}=\rho_0(e(u-\sigma))\;,
\end{equation}
and likewise for the other currents. In terms of the coordinates $(x,z)$ in the 5d CS, where $x$ acts as $-\varepsilon_1\partial_z$, we have
\begin{equation}
    z^{\sigma/\varepsilon_1}xz^{-\sigma/\varepsilon_1}=x+\sigma/z\;.
\end{equation}
In particular, it preserves the bracket, and it is a holomorphic symplectic transformation since $\d(x+\sigma/z)\wedge\d z=\d x\wedge\d z$.

Since $P=xz$ and $X=\log z$, this means that $\tau_{\sigma}$ simply shifts $(P,X)\mapsto (P+\sigma,X)$, while the currents are shifted as $e(u)\mapsto e(u-\sigma)$. Therefore, it is natural to identify $P$ as the spectral parameter, and consider the M5-branes sitting on $P=\mathrm{const}$ and extending along $\mathbb{C}^\times_X$. In particular, the position $P$ of the brane takes values in the full complex plane, and this would give rise to the rational $R$-matrices. Later, when we change the $P$-plane to be $\mathbb{C}^\times$ or a torus $E_\tau$, we will also obtain the trigonometric and elliptic cases.

\paragraph{Tilted M5-branes} So far, we have only discussed the projection of M5-branes onto the holomorphic directions $\mathbb{C}_P\times \mathbb{C}^\times_X$. Now, we take the $\mathbb{R}_t$-direction into consideration. The M5-branes in 5d CS are put on $\Sigma =  \{t=t_0\}\times \mathbb{C}^\times_X\times\{P=0\}$ in the bulk. The most general coupling between the M5-brane and the bulk is then of the form
\begin{equation}
    \sum_{m\geq 0}\frac{1}{m!}\alpha_s\int_{\Sigma}\d^2X\,\partial_{P}^mA_{\overline{X}}W^{(m+1)}(X)\;,\label{simplest_minimal_coupling}
\end{equation}
where $W^{(m+1)}(X)$ is the holomorphic current of spin $(m+1)$ on $\Sigma$. The concrete OPEs of this current algebra can be uniquely determined by the gauge invariance of the bulk-defect coupling.

To derive a non-trivial M5-M5 crossing amplitude that would serve as the ingredient of the MO $R$-matrix, it is not enough to only consider the M5-branes localised on $\mathbb{R}_t$ as they never intersect in $\mathbb{R}_t\times\mathbb{C}^\times_{X}$, and the tree-level amplitude between them is 0. Therefore, we shall generalise the discussion to ``tilted'' M5-branes which are put on the surfaces
\begin{equation}
    \Sigma_f = \left\{t = f\left(X,\overline{X}\right),~P=0\right\}\;.
\end{equation}
We shall take $f$ to be linear here. The coupling as in \eqref{simplest_minimal_coupling} is not gauge invariant for these tilted branes since the vertical diffeomorphism $\Sigma_0\to \Sigma_f$ will change the holomorphic-topological foliation structure in $\mathbb{R}_t\times \mathbb{C}^\times_X$. As we will discuss below, this can be fixed by introducing higher-order corrections.

\paragraph{Coupling to bulk fields} Consider a tilted M5-brane on $\Sigma_f = \left\{t = f\left(X,\overline{X}\right),~P=0\right\}$. Suppose that an arbitrary conserved 1-form current $J$ is coupled to the bulk theory (at linear order) by  
\begin{equation}
    \int_{\Sigma_f} J\wedge A\;.
\end{equation}
The invariance of this coupling under $A\mapsto A+\alpha \d X+ \beta \d P$ and $\delta_c^{\mathrm{lin}}A = \d c$ \footnote{In the BV formalism, this corresponds to the classical master equation of the coupled system.} requires holomorphicity of $J$:
\begin{equation}
    J = J_X(X) \d X\;.
\end{equation}
Hence, the linear coupling between the theory on $\Sigma_{f}$ and bulk theory is still of the form\footnote{For simplicity, in what follows, we shall denote $F|_{\Sigma_f}$ by $\widehat{F}_f$ for any function $F$.}
\begin{equation}
    S_{\mathrm{brane}}^{(0)}=\alpha_s\sum_{m}\frac{1}{m!} \int\d^2X\,\partial_{P}^m a\,W^{(m+1)}(X)\;,\quad a=\widehat{A}_{\overline{X}}+\left(\partial_{\overline{X}}f\right)\widehat{A}_t\;.\label{tilted_minimal_coupling}
\end{equation}
However, the coupling above cannot be invariant under $\delta_{c}A=\d c+[A,c]_\star$. In fact, as the restriction map to $\Sigma_f$ and the Moyal product do not commute, we have
\begin{subequations}
    \begin{align}
        &\delta_c a = \widehat{\d c}+\left[a,\widehat{c}\right]_{\star} +\Delta\;,\\
        &\Delta=-\delta_c^{\mathrm{lin}}\left(\frac{\kappa}{2}\,(\partial_Xf)\,\left\{\widehat{A}_t,\partial_P a\right\}\right)+\frac{\kappa}{2}\,(\partial_Xf)\,\left\{\widehat{F}_{t\overline{X}},\partial_P\widehat{c}\right\}+\partial_{\overline{X}}\left(\frac{\kappa}{2}\,(\partial_Xf)\,\left\{\widehat{A}_t,\partial_P\widehat{c}\right\}\right)+O\left(\kappa^2\right)\;.\label{gauge_variation_Delta}
    \end{align}
\end{subequations}
Here, $\{\text{-},\text{-}\}$ represents the anti-commutator. Note that the first two terms in \eqref{gauge_variation_Delta} are respectively proportional to the gauge variation and the eom, which vanish in the perturbation theory. The last term, however, cannot be cancelled by perturbative anomalies on $\Sigma_f$ as they can only rely on $A_t$ by the combination $a=\widehat{A}_{\overline{X}}+\left(\partial_{\overline{X}}f\right)\widehat{A}_t$.

To make a gauge-invariant coupling, define 
\begin{equation}
   a^{\rm c}:=a+\frac{\kappa}{2}\,(\partial_Xf)\,\left\{\widehat{A}_t,\partial_P a\right\}+O\left(\kappa^2\right)\;,\quad\uplambda:=\widehat{c}+\frac{\kappa}{2}\,(\partial_Xf)\,\left\{\widehat{A}_t,\partial_P\widehat{c}\right\}+O(\kappa^2)
\end{equation}
so that
\begin{equation}
    \delta_c a^{\rm c}=\partial_{\overline{X}}\uplambda+\left[a^{\rm c},\uplambda\right]_{\star}+\frac{\kappa}{2}\,(\partial_Xf)\,\left\{\widehat{F}_{t\overline{X}},\partial_P\widehat{c}\right\}+O\left(\kappa^2\right)\;.
\end{equation}
Up to terms proportional to the eom, $a^c$ transforms as the standard gauge field. Therefore, we can define  
\begin{equation}\label{corrected_interaction}
    S_{\mathrm{brane}} = \alpha_s \sum_{m}\frac{1}{m!} \int \d^2X\,W^{(m+1)}(X) \partial_P^m \left(a+\frac{\kappa}{2}(\partial_Xf) \left\{\widehat{A}_t, \partial_P a \right\}\right)\bigg|_{P=0}\;, 
\end{equation}
and it is gauge invariant up to $O\left(\kappa^2\right)$ order.  In \cref{app:all_order_existence_of_tilted_brane}, we will give a proof of all-order existence of the tilted brane coupling in the BV formalism. We shall also see that the correction terms will not enter the anomaly cancellation condition and the computation of the $R$-matrix at the tree level.

\paragraph{Back reactions} In the Type IIA picture, the back reaction from the M5-brane will induce a singular background $A^{(0)}$ in the bulk. For a horizontal M5-brane supported on $\Sigma_0=\{t=t_0, P=P_0\}$, it is specified by the equation
\begin{equation}
    \frac{\ii}{2\pi} \d F^{(0)} = -\frac{\varepsilon_1}{\kappa}\delta_{\Sigma_0}\;.\label{monopole-eqn}
\end{equation}
For the horizontal M5-brane, it has an explicit expression
\begin{equation}
    A^{(0)} = \d\xi\;,\quad\xi(t,P) = -\frac{\varepsilon_1}{\kappa} \mathrm{arcsinh}\frac{t-t_0}{|P-P_0|}\;.  \label{background_field_u1}
\end{equation}
Note that $\xi$ does not depend on $X$, so $F^{(0)}$ is actually linear in $A^{(0)}$.

We assume that this equation is also applicable to the tilted branes. For a tilted brane on $\Sigma_f$ with projection $\pi_f:\Sigma_f\to \Sigma_0$, the naive pullback $\pi_f^*A^{(0)}$ will depend on $X$, and will hence fail to be an exact solution to \eqref{monopole-eqn}. Nevertheless, it still serves as a good first-order approximation. The full solution in fact has the form
\begin{equation}
    A = \d (\pi^*\xi) + \frac{1}{2}[\d\xi,\xi]_{\star} + O\left(\xi^3\right)\;.\label{Background_field}
\end{equation}
The correction terms will be of order $O\left(\varepsilon_1^2\right)$ and do not appear in the tree-level computations.

\section{Algebras on M5-Branes from Anomaly Cancellations}\label{currentalg}
The M5-branes couple to the bulk gauge field through holomorphic currents $W^{(m+1)}(X)$ and effectively interact with each other through the defect-bulk coupling. To compute the tree-level ($O(\varepsilon_1)$) intersecting amplitude between M5-M5 branes, we need to know the concrete forms (or at least OPEs) of these currents.

Following Koszul duality, it is expected that the algebra on the M5-brane is the $\mathcal{W}_{1+\infty}$ algebra. This can be concretely obtained from the perturbative anomaly cancellation on the M5-brane. We give a comprehensive review of the general principle of these topics in \cref{anomaly_cancellations_general}.

\subsection{Tree-Level Anomaly Cancellations}\label{treelevel}
Here, we shall only discuss the tree-level anomaly cancellation condition for \textbf{horizontal} M5-branes. This will actually suffice as the condition for general \textbf{tilted} M5-branes at the tree level will be exactly the same. We shall give a proof of this in \cref{appendix:proof_anomaly_cancellations}.

\begin{figure}[htbp]
    \centering
    \includegraphics[width=1\linewidth]{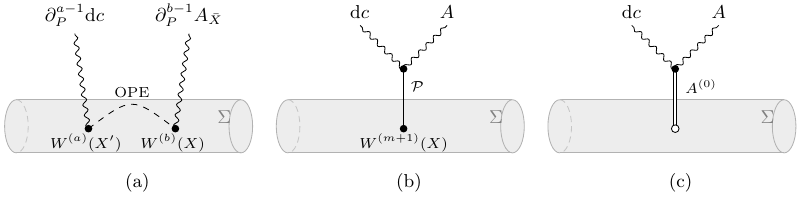}
    \caption{The three classes of diagrams in the leading order anomaly cancellation. The grey cylinder is the surface defect. The black dots are coupling vertices or bulk cubic vertices. The wavy lines are external legs (the BRST variation $\d c$ or the external field $A$). The solid line is the propagator $\mathcal P$. The double line is the back reaction background $A^{(0)}$ of the brane.}
    \label{fig:tree_level_anomaly_cancellation}
\end{figure}

The concrete form of the currents $W^{(m+1)}(X)$ can be determined from the requirement of the anomaly cancellation. To the first order in $\hbar$, there are three types of diagrams contributing to the perturbative anomaly, as shown in \cref{fig:tree_level_anomaly_cancellation}. In particular, the type (b) contains all the cubic vertices from the interaction term $A\star A\star A$.

For simplicity, let us restrict to the horizontal branes at $\Sigma_0 = \{t=t_0,P=P_0\}$. Since the coupling and the background field of the tilted branes are just pullbacks at the tree level, the following results would still hold for the tilted branes.

Suppose that
\begin{equation}
    W^{(a)}(w)W^{(b)}(z) \sim \sum_{k\geq1} \frac{O^{ab}_k(z)}{(w-z)^k}\;.
\end{equation}
The variations of the three diagrams are of the form \cite{Ishtiaque:2024orn}\footnote{In $\delta G_{(b)},\delta G_{(c)}$, we have summed over all cubic vertices from $A\star A\star A$.}:
\begin{subequations}
    \begin{align}
    \delta G_{(a)}&=2\pi\ii\alpha_s^2\sum_{a,b\geq1}\sum_{k\geq1} \frac{1}{(a-1)!(b-1)!(k-1)!} \int \d^2 X \, O_{k}^{ab}\left(\partial_X^{k-1}\partial_P^{a-1}c\right)\left(\partial_P^{b-1}A_{\overline{X}}\right)\;,\label{tree_diagrams_expression_a}\\
    \delta G_{(b)}&=-\alpha_s \sum_{n\geq1} \frac{1}{(n-1)!} \int \d^2 X \, W^{(n)} \partial_P^{n-1}([A,c]_{\star})_{\overline{X}}\;,\label{tree_diagrams_expression_b}\\
    \delta G_{(c)}&=-\frac{1}{\hbar}\int \d P\wedge \d X \wedge\left[\d A^{(0)},c\right]_\star\wedge A=\frac{\ii}{2\pi} \int \d^2 X\,\sum_{n\geq0} \frac{\kappa^{2n}}{4^n(2n+1)!} \partial_P^{2n}\left[\left(\partial_X^{2n+1}c\right)  A_{\overline{X}}\right]\;\label{tree_diagrams_expression_c},
\end{align}
\end{subequations}
and the anomaly cancellation condition is
\begin{equation}
    \delta G_{(a)}+\delta G_{(b)} + \delta G_{(c)} = 0\;. \label{tree_diagrams_cancellation}
\end{equation}
The above expression can also be expressed in terms of the modes. Define
\begin{equation}
    Q(c):= - \alpha_s \oint \d X \sum_{m\geq0} \frac{1}{m!} W^{(m+1)}(X)\partial_P^{m}c\,\bigg|_{P=P_0}\;, \quad c\in \mathbb{C}\left[P,\ee^{\pm X}\right]\;.
\end{equation}
In particular, as $\oint\d X\,\ee^{rX}W^{(m+1)}(X)=2\pi\ii W^{(m+1)}_r$, we obtain
\begin{equation}
    Q\left((P-P_0)^m\ee^{rX}\right)=-2\pi\ii\alpha_sW_r^{(m+1)}\;,\label{gauge_para_to_modes}
\end{equation}
Then \eqref{tree_diagrams_cancellation} can be reformulated in terms of $Q(c)$.
\begin{tcolorbox}
    The tree-level anomaly cancellation condition \eqref{tree_diagrams_cancellation} is equivalent to 
    \begin{equation}\label{charge_anomaly_cancellation}
    [Q(c_1),Q(c_2)] = Q([c_1,c_2]_\star) + Z(c_1,c_2)\;,\quad\forall\, c_1,c_2\in\mathbb{C}\left[P,\ee^{\pm X}\right]\;,
    \end{equation}
    where 
    \begin{equation}
        Z(c_1,c_2):=-\frac{\ii}{2\pi}\oint\d X \,\sum_{n\geq 0} \frac{\kappa^{2n}}{4^n(2n+1)!}\partial_P^{2n} \left(\left(\partial_X^{2n+1}c_1\right)c_2\right)\bigg|_{P=P_0}\;.
    \end{equation}
\end{tcolorbox}
In other words, the condition \eqref{tree_diagrams_cancellation} is equivalent to the modes $\left\{W^{(m+1)}_r\right\}$ constituting a projective representation of the bulk gauge algebra\footnote{This is also consistent with the expectation from Koszul duality that the algebra on the defect must form a representation of the bulk algebra.}, with the central extension given by $Z$. Its proof is presented in \cref{appendix:proof_anomaly_cancellations}.

Take the position of the M5-brane at $P=0$ for simplicity, and consider its small neighbourhood. The Moyal product is
\begin{equation}
    \left[f(P)\ee^{mX},g(P)\ee^{nX}\right]_\star = \left[ f\left(P+\frac{\kappa n}{2}\right)g\left(P-\frac{\kappa m}{2}\right)-g\left(P+\frac{\kappa m}{2}\right)f\left(P-\frac{\kappa n }{2}\right)\right]\ee^{(m+n)X}\;.
\end{equation}
Take $c_1 = P^a \ee^{mX}$ and $c_2 = P^b \ee^{nX}$, we obtain
\begin{align}
    \left[W_m^{(a+1)},W^{(b+1)}_n\right] =& -\frac{1}{\kappa} \left[ \left(P+\frac{\kappa n }{2}\right)^a\left(P-\frac{\kappa m}{2}\right)^b-\left(P+\frac{\kappa m}{2}\right)^b\left(P-  \frac{\kappa n}{2}\right)^a\right]_{{P}^l\rightarrow W_{m+n}^{(l+1)}}\nonumber\\
    &+\frac{1}{\kappa^2}Z\left(P^a\ee^{mX},P^b\ee^{nX}\right)\;, \label{mode_algebra}
\end{align}
where $Z$ can also be worked out explicitly:
\begin{equation}
    Z\left(P^a\ee^{mX},P^b\ee^{-mX}\right)=\begin{cases}
        \frac{\kappa^{a+b}m^{a+b+1}}{2^{a+b}(a+b+1)}\;, & (a+b)\text{ even}\;,\\
        0\;, & (a+b)\text{ odd}\;.
    \end{cases}
\end{equation}

\paragraph{Example: currents of spin \texorpdfstring{$\leq2$}{<=2}} When $a+b\leq2$, \eqref{mode_algebra} reads
\begin{subequations}
    \begin{align}
        &\left[W_m^{(1)},W_n^{(1)}\right] = \frac{1}{\kappa^2}m \delta_{m+n,0}\;,\\
        &\left[W_m^{(2)},W_n^{(1)}\right] = -n W_{m+n}^{(1)}\;,\\
        &\left[W_m^{(2)},W_n^{(2)}\right] = (m-n)W_{m+n}^{(2)} +\frac{1}{12}m^3\delta_{m+n,0}\;.
    \end{align}
\end{subequations}
We see that $W^{(1)}$ is a $\widehat{\mathfrak{u}}(1)$ current at level $1/\kappa^2$. Moreover, $W^{(2)}$ generates the Virasoro algebra with central charge $1$, and $W^{(1)}$ has conformal weight 1 under it. This algebra is isomorphic to the centrally extended algebra of differential operators on $\mathbb{C}^{\times}_X$ under the map $P\mapsto\kappa\partial_X$ (i.e., $\kappa z\partial_z$ with $z=\ee^X$). Hence, the module on the M5-brane must form a representation of the $\mathcal{W}_{1+\infty}$ algebra. We remark that the spin-2 generator $W^{(2)}_0$ has a shift $L_0-\frac{1}{24}$ compared to the usual Virasoro generator $L_0$. This is because the M5-brane here is on a cylinder, and there is a shift in the stress tensor zero mode.

\subsection{A Free Field Realisation}\label{freefield}
In the picture of twisted M-theory, the dofs on the M5-branes can be described by complex chiral fermions on the D4-D6 intersection. We can perform the radial quantisation by taking $s=\operatorname{Re} X$ to be the time direction:
\begin{equation}
    \Psi(X) = \sum_{p\in \mathbb{Z}+\frac{1}{2}} a_p \ee^{pX}\;,\quad \Psi^{\dagger}(X) = \sum_{q\in \mathbb{Z}+\frac{1}{2}} a_{q}^{\dagger} \ee^{-qX}\;,\quad \left\{a_p,a_q^{\dagger}\right\} = \delta_{pq}\;, 
\end{equation}
which act on the fermionic Fock space $\mathcal{F}$. The vacuum $\ket{\varnothing}\in \mathcal{F}$ is the in-state at $s\to -\infty$ such that
\begin{equation}
    a_p \ket{\varnothing} = 0 \ \  (p<0)\;,\quad a_q^{\dagger}\ket{\varnothing}=0 \ \ (q>0)\;,\quad \bra{\varnothing}a_q^{\dagger}a_p\ket{\varnothing} = \delta_{pq}\theta(p)\;.
\end{equation}
Here, $\theta(p)$ is the Heaviside function. The holomorphic currents $W^{(m+1)}(X) = \sum\limits_{r\in \mathbb{Z}} W_r^{(m+1)} \ee^{-rX}$ are bilinear in $\Psi,\Psi^{\dagger}$ \cite{Gaiotto:2020dsq}. In fact, in what follows we shall show that
\begin{tcolorbox}
    \begin{subequations}
        \begin{align}
                    &W_r^{(m+1)}  = -\frac{1}{\kappa} \sum_{p\in \mathbb{Z}+\frac{1}{2}}\left(\kappa\left(p+\frac{r}{2}\right) \right)^m E_{p+r,p} + C_m\delta_{r,0}+O(\hbar)\;,\label{W_algebra_operator_form} \\
                    &E_{qp}:= \  :a_q^{\dagger}a_p:  \ = a_{q}^{\dagger}a_p-\delta_{pq}\theta(p)\;,\quad C_m = -\kappa^{m-1} \zeta\left(-m,\frac{1}{2}\right)\;.
        \end{align}
    \end{subequations}
\end{tcolorbox}
Here, $\zeta$ is the Hurwitz $\zeta$-function.

Define
\begin{equation}
    j_k:=-\kappa W^{(1)}_k\;,\quad L_m:= \frac{1}{2}\sum_{k\in\mathbb{Z}}:j_k j_{m-k}:\;.
\end{equation}
We have $[j_m,j_n]=m\delta_{m+n,0}$, and the identification with the generators of the $\mathcal{W}$-algebra is
\begin{equation}
    W_r^{(1)} = -\frac{j_r}{\kappa}\;,\quad W_r^{(2)} = L_r +C_1\delta_{r,0}\;.\label{L_to_Wr}
\end{equation}
Here, $C_1=-\frac{1}{24}$ can be determined from the central charge, but we leave it as unspecified for now and will give a more systematic way to determine it later. The operators $j_n$ and $L_n$ can also be represented in terms of the fermionic creation and annihilation operators as
\begin{equation}
    j_n = \sum_{p} E_{p+n,p}\;,\quad L_n=-\sum_p\left(p+\frac{n}{2}\right)E_{p+n,p}\;. 
\end{equation}
This is just the standard formulation of the bosonisation. For convenience, let us list some identities that will be applied in what follows:
\begin{equation}
        [E_{ab},E_{cd}]=\delta_{bc}E_{ad}-\delta_{ad}E_{cb}+\delta_{bc}\delta_{ad}(\theta(a)-\theta(b))\;,\quad\left[\sum_qh(q)E_{qq},\,E_{q'+r,q'}\right]=(h(q'+r)-h(q'))E_{q'+r,q'}\;,\label{EE-comm}
\end{equation}
for any function $h:\mathbb{Z}+\frac{1}{2}\rightarrow\mathbb{C}$.

\paragraph{Non-zero modes} Now, let us write the higher-spin modes $W^{(s\geq3)}$ at the tree level from \eqref{charge_anomaly_cancellation} in terms of the free fermion. For the non-zero modes, we have
\begin{tcolorbox}
    \begin{equation}
        W_r^{(m+1)} = -\frac{1}{\kappa} \sum_{p\in\mathbb{Z}+\frac{1}{2}}E_{p+r,p}\left( \kappa\left(p+\frac{r}{2}\right)\right)^m +C_m \delta_{r,0}\;,\label{expected_form}
    \end{equation}
\end{tcolorbox}
where $C_m$ is some complex number. This applies to all $m\geq0$ and $r\neq0$, as well as $m\leq2$ and $r=0$.

Let us prove this by induction. First, for $W^{(3)}_0$, take $c_1=P^2$, $c_2 = \ee^{rX}$ with $r\neq0$ in \eqref{charge_anomaly_cancellation}. We obtain
\begin{equation}
    \left[W^{(3)}_0, j_r\right] = 2\kappa r L_r\quad (r\neq0)\;.
\end{equation}
Note that $\mathtt{Y}:= -\kappa \sum\limits_q q^2 E_{qq}$ satisfies the same commutation relation with $j_r$. From \eqref{EE-comm}, we have $[\mathtt{Y},E_{q+r,q}] = -2\kappa r\left(q+\frac{r}{2}\right)E_{q+r,q}$. Summing over $q$ then gives $[\mathtt{Y},j_r]=2\kappa r L_r$. Therefore, we may write\footnote{Notice that it suffices to check the commutator with $j_n$. The reason is as follows. Suppose that there are two expressions $D_1$ and $D_2$ of the same mode, and their difference is given by $D=D_1-D_2$. Then $[D,j_n]=0$ since they have the same commutator with $j_n$. For $n>0$, we have $j_nD|\varnothing\rangle=Dj_n|\varnothing\rangle=0$. Therefore, $D|\varnothing\rangle$ is annihilated by all the lowering modes, and it has to be a multiple of the vacuum state in the Fock module, i.e., $D|\varnothing\rangle=\upmu|\varnothing\rangle$ for some $\upmu\in\mathbb{C}$. For $n<0$, every state has the form $j_{-n_1}\dots j_{-n_k}|\varnothing\rangle$, and $D$ passes through $j_{n_i}$. Therefore, $D$ multiplies every state of the charge-zero sector by $\upmu$, i.e., $D=\upmu$ there (by the charge-zero sector, we mean the state with fermion number 0, i.e., $j_0$ acts as 0, and this subspace has a basis labelled by the Young diagrams). As a result, this determines the expression up to a constant (on the full Fock space, up to a function of the fermion number $j_0=\sum\limits_pE_{pp}$, which is central).}
\begin{equation}
    W_{0}^{(3)} = -\kappa \sum_{q}q^2E_{qq} +C_2\;.
\end{equation}

Now, suppose that $W^{(k)}_r$ is in the form of \eqref{expected_form}. Take $c_1=P^2$, $c_2 = P^{k-1}\ee^{rX}$ with $k\geq2$ and $r\neq0$ in \eqref{charge_anomaly_cancellation}. We obtain
\begin{equation}
    W_r^{(k+1)} = -\frac{1}{2r}\left[W_0^{(3)},W_r^{(k)}\right]\quad (r\neq0)\;. 
\end{equation}
Plug the expression of $W^{(k)}_r$ into this and apply \cref{EE-comm}. We have
\begin{equation}
    W_r^{(k+1)} = -\frac{1}{\kappa} \sum_q \left(\kappa\left(q+\frac{r}{2}\right)\right)^kE_{q+r,q}\;.
\end{equation}
Let us also make a comment on the constant term for the non-zero modes, which is taken to be $0$. This is due to the level grading which can be seen as follows. Take \eqref{EE-comm} with $h(q)=-q$. Then $\sum\limits_qh(q)E_{qq}$ is $L_0=-\sum\limits_qqE_{qq}$, and we have
\begin{equation}
    [L_0, E_{q+r,q}] = -r E_{q+r,q}\;.
\end{equation}
Therefore,
\begin{equation}
    \left[L_0, W_r^{(k)}\right] = -r W_r^{(k)}\;.
\end{equation}
In other words, $W^{(k)}_r$ shifts the level by $r$ while a constant commutes with $L_0$ and has level $0$. As a result, a constant can only appear in the $r=0$ component. Physically, the brane at $P=P_0$ is invariant under $z\rightarrow\ee^{i\theta}z$, that is, $X\rightarrow X+\ii\theta$ with $P$ fixed. Under this rotation, the parameter $f(P)\ee^{rX}$ picks up a phase $\ee^{\ii r\theta}$. Therefore, $W^{(k)}_r$ must pick up the same phase while a constant cannot.

\paragraph{Zero modes} It remains to determine the zero modes $W_0^{(m+1)} = -Q(P^m)/\kappa$ with $m\geq3$, which contain a normally ordered operator part and a complex number part $C_m$. Take $c_1=f(P)\ee^{mX}$, $c_2=g(P)\ee^{-mX}$ with $m\neq0$, and denote $H:= fg$. The bracket of $c_1$ and $c_2$ would not depend on $X$ and would only rely on $f$, $g$ through $H$:
\begin{equation}
    \left[f\ee^{mX}, g\ee^{-mX}\right]_\star=H\left(P-\frac{\kappa m}{2}\right)-H\left(P+\frac{\kappa m}{2}\right)=-\kappa mH'(P)+O\left(m^3\right)\;.
\end{equation}
Hence, the right hand side of \eqref{charge_anomaly_cancellation} only contains the zero modes:
\begin{equation}\label{zero_mode_eqn}
    \left[Q\left(f\ee^{mX}\right),Q\left(g\ee^{-mX}\right)\right] = Q\left(H\left(P-\frac{\kappa m}{2}\right)-H\left(P+\frac{\kappa m}{2}\right)\right)+Z\left(f\ee^{mX},g\ee^{-mX}\right)\;.
\end{equation}

As an example, take $f=g=P$. Then $H=P^2$, $Q\left(P\ee^{\pm mX}\right) = -\kappa L_{\pm m}$. The left hand side is the Virasoro algebra with $c=1$:
\begin{equation}
    \kappa^2 [L_{m},L_{-m}] = \kappa^2 \left(2m L_0 +\frac{m^3-m}{12}\right)\;.
\end{equation}
The first term on the right hand side is $Q\left(-2\kappa m P+O\left(m^3\right)\right) = 2\kappa^2m W_0^{(2)}+O\left(m^3\right)$, and the second term is $Z\left(P\ee^{mX},P\ee^{-mX}\right) = \frac{\kappa^2}{12}m^3$. Comparing the two sides, the $m^3$ terms match, so the $O\left(m^3\right)$ term on the right hand side is $0$. The terms linear in $m$ give
\begin{equation}
    2\kappa^2mL_0-\frac{\kappa^2}{12}m = 2\kappa^2 m W_0^{(2)}\;.
\end{equation}
Therefore, we obtain
\begin{equation}
    W_{0}^{(2)} = L_0 - \frac{1}{24}\;.
\end{equation}

In fact, all the zero modes can be determined uniquely from the $m$-linear term in \eqref{zero_mode_eqn}. Suppose that the M5-brane is at $P=P_0$. The linear term in $m$ in \eqref{zero_mode_eqn} holds for arbitrary polynomials $f$ and $g$ if and only if\footnote{The charge $Q$ is linear and hence can be written for any polynomial. Equivalently, we may write $Q\left(P^m\right)=\sum\limits_pE_{pp}(P_0+\kappa p)^m+\sum\limits_{i=0}^m\binom{m}{i}P_0^{m-i}\kappa^i\zeta\left(-i,\frac{1}{2}\right)$.}
\begin{equation}\label{zero_mode_to_be_proved}
    Q((P-P_0)^m) = \sum_{p\in\mathbb{Z}+\frac{1}{2}}E_{pp}(\kappa p)^m + \kappa^m \zeta\left(-m,\frac{1}{2}\right)\;.
\end{equation}
In other words, we have
\begin{tcolorbox}
    \begin{equation}
        W_{0}^{(m+1)} = -\frac{1}{\kappa} \sum_{p\in\mathbb{Z}+\frac{1}{2}} (\kappa p)^mE_{pp} + C_m\;,\quad C_m = -\kappa^{m-1}\zeta\left(-m,\frac{1}{2}\right)\;.
    \end{equation}
\end{tcolorbox}

By translational symmetry, we only need to prove the case with the brane at position $P=0$. To simplify the notation, define
\begin{equation}
    H_{\pm}(p):= H\left(\kappa\left(p\pm\frac{m}{2}\right)\right)\;.
\end{equation}
The left hand side of \eqref{zero_mode_eqn} can be computed in the form of $E_{pq}$ with the help of \eqref{EE-comm}:
\begin{equation}
    \left[Q\left(f\ee^{mX}\right),Q\left(g\ee^{-mX}\right)\right] = \sum_p (H_-(p)-H_+(p))E_{pp}+S(m)\;,\quad S(m):= \sum_p H_+(p)(\theta(p+m)-\theta(p))\;.
\end{equation}
As $\theta(p+m)-\theta(p)=1$ only when $p=-\frac{1}{2},-\frac{3}{2},\dots,-m+\frac{1}{2}$ and otherwise $0$, we have
\begin{equation}
    S(m) = \sum_{i=-(m-1)/2}^{(m-1)/2}H(\kappa i)\;. 
\end{equation}
Now, take $H(P)=\ee^{rP}$. We have
\begin{equation}
    Q\left(\ee^{rP}\right) = \sum_{k\geq0} \frac{r^k}{k!} Q\left(P^k\right)\;,\quad H_{\pm} (p) = \ee^{\kappa r(p\pm m/2)}\;.
\end{equation}
Moreover,
\begin{subequations}
    \begin{align}
        &\sum_p(H_-(p)-H_+(p))E_{pp}=-2\sinh(\kappa rm/2)\sum_p\ee^{\kappa rp}E_{pp}\;,\\
        &S(m)=\sum_{i=-(m-1)/2}^{(m-1)/2}\ee^{\kappa ri}=\frac{\sinh(\kappa rm/2)}{\sinh(\kappa r/2)}\;,\\
        &Q\left(H\left(P-\frac{\kappa m}2\right)-H\left(P+\frac{\kappa m}2\right)\right)=-2\sinh(\kappa rm/2)Q\left(\ee^{rP}\right)\;,\\
        &Z=\frac{2}{\kappa r}\sinh(\kappa rm/2)\;.
    \end{align}
\end{subequations}

Note that all these terms only depend on $m$ through the common factor $\sinh(\kappa rm/2)$. Plugging this into \eqref{zero_mode_eqn}, we obtain
\begin{equation}\label{middle_QrP}
    Q\left(\ee^{rP}\right) = \sum_p \ee^{\kappa rp} E_{pp} + \frac{1}{\kappa r} -\frac{1}{2\sinh (\kappa r/2)} =  \sum_p \ee^{\kappa rp} E_{pp} -\sum_{k\geq 0 }\frac{B_{k+1}(1/2)\kappa^kr^k}{(k+1)!}\;, 
\end{equation}
where $B_k$ is the Bernoulli polynomial given by $s\ee^{sx}/(\ee^s-1)=\sum\limits_{k\geq0}B_k(x)s^k/k!$. Take the coefficient of $r^k/k!$ in \eqref{middle_QrP}. We get
\begin{equation}
    Q\left(P^k\right) = \sum_p E_{pp}(\kappa p)^k -\frac{\kappa^k B_{k+1}(1/2)}{k+1} = \sum_p E_{pp}(\kappa p)^k +\kappa^k\zeta\left(-k,\frac{1}{2}\right)\;. 
\end{equation}
More generally, for a brane at position $P$, we have
\begin{align}
    Q\left(f(P)\ee^{mX}\right)=&-\kappa\sum_{k\geq0}\frac{f^{(k)}(P)}{k!}W^{(k+1)}_m\nonumber\\
    =&\sum_{p\in\mathbb{Z}+\frac{1}{2}}f\left(P+\kappa\left(p+\frac{m}{2}\right)\right)E_{p+m,p}+\delta_{m,0}\sum_{k\geq0}\frac{f^{(k)}(P)}{k!}\kappa^k\zeta\left(-k,\frac{1}{2}\right)\label{Q_formula}
\end{align}
for any polynomial $f(P)$.

\section{Perturbative Computations of Intersecting M5-Branes}\label{intersectingM5}
\begin{figure}[htbp]
    \centering
    \includegraphics[width=0.8\linewidth]{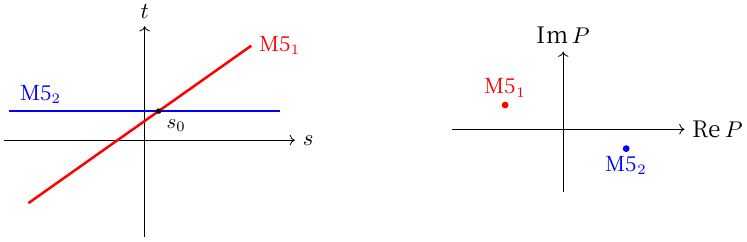}
    \caption{The configuration of two M5-branes which intersect on the projection onto the $(s,t)$-plane.}
    \label{fig_crossing_configuration}
\end{figure}

In this section, we shall obtain the MO $R$-matrix from the intersection of two M5-branes. Define $s:=\mathrm{Re}X$. The two M5-branes are placed at 
\begin{equation}
    \Sigma_1 = \{t = t_1(s) ,P=P_1\}\;,\quad \Sigma_2 = \{t=t_2, P=P_2\}\;,
\end{equation}
where
\begin{equation}
    t_1(s) = \lambda(s-s_0)+t_2\;.
\end{equation}
An illustration can be found in \cref{fig_crossing_configuration}.
On the $(s,t)$-plane, they intersect at $s=s_0$. However, they do not actually cross each other as can be seen from the $P$-plane.

For the propagator $\mathcal{P}$ of the 5d CS theory on $\mathbb{R}_t\times\mathbb{C}_P\times\mathbb{C}^\times_X$, we take the Lorenz gauge such that the propagator satisfies
\begin{equation}\label{eqn:Lorenz_gauge}
    (\partial_t\iota_{\partial_t}+4\partial_X \iota_{\partial_{\overline{X}}}+4\partial_P \iota_{\partial_{\overline{P}}})\mathcal{P}=0\;.
\end{equation}
Then the propagator on the cylinder takes the form\footnote{We shall perform a more detailed analysis on this in \cref{sec:trig_ell}.}
\begin{equation}
    \mathcal{P}(t,P,X) = \sum_{k\in\mathbb{Z}}\mathcal{P}_0(t,P,X+2\pi\ii k)\;,\quad
    \mathcal{P}_{0}(t,P,X)=\frac{3\hbar}{16\pi^2}\frac{\frac{1}{2}t\d\overline{P}\wedge\d\overline{X}+\overline{P}\d\overline{X}\wedge\d t-\overline{X}\d\overline{P}\wedge\d t}{(t^2+|P|^2+|X|^2)^{5/2}}\;,\label{P0}
\end{equation}
where $\mathcal{P}_0$ is the propagator on $\mathbb{R}_t\times\mathbb{C}_P\times\mathbb{C}_X$. In this section, we shall only use its $\left(t,\overline{X}\right)$-component:
\begin{equation}
    \left\langle A_t(v_1)A_{\overline{X}}(v_2)\right\rangle=-\frac{3\hbar}{16\pi^2}\sum_{k\in\mathbb{Z}}\frac{\overline{P}_{12}}{(t_{12}^2+|P_{12}|^2+|X_{12}+2\pi\ii k|^2)^{5/2}}\;,
\end{equation}
where $x_{12}=x_1-x_2$ denotes the difference.

After performing the radial quantisation with $s$ as the radial time, each M5-brane gives a Fock space on the circle $\mathcal{F}_i$. When the two M5-branes exchange their order along the topological direction, the radial evolution operator from $s=-\infty$ to $s=+\infty$ defines a crossing operator $R(\lambda): \mathcal{F}_1\otimes \mathcal{F}_2\to \mathcal{F}_2\otimes \mathcal{F}_1$.

\begin{figure}[htbp]
    \centering
    \includegraphics[width=0.8\textwidth]{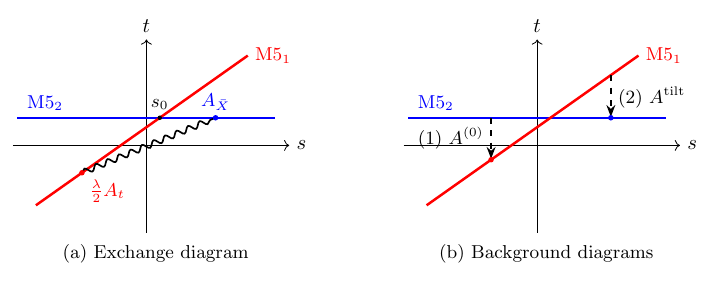}
    \caption{The two classes of diagrams on the $(s,t)$-plane. The horizontal M5$_2$ is located at $t=t_2$, and the tilted M5$_1$ passes through it at $s=s_0$. The branes are separated by $P_{12}\neq0$ in $\mathbb{C}_P$. (a) Exchange diagram: A propagator $\left\langle A_tA_{\overline{X}}\right\rangle$ joins the coupling $\frac{\lambda}{2}A_t$ on M5$_1$ to $A_{\overline{X}}$ on M5$_2$. (b) Background diagrams: The coupling of each brane acts on the back reaction background from the other brane (the arrows point from the source to the coupled brane).}
    \label{fig:intersection_diagrams}
\end{figure}

To the first order in $\hbar\propto\varepsilon_1$, there are two kinds of diagrams that would contribute. As shown in \cref{fig:intersection_diagrams}, one is from a gluon exchange between the two branes, and the other is from the interaction between one brane and the background field induced by the other brane. These interactions may rely linearly or quadratically on the $W$-currents. We denote $R$ as
\begin{equation}
    R=1+R^{(1)}+O\left(\varepsilon_1^2\right)\;,\quad R^{(1)} = R_{\mathrm{2body}}^{(1)} +R_{\mathrm{1body}}^{(1)}+ (\mathrm{scalar})\;.
\end{equation}
Here, we have decomposed $R^{(1)}$ into the 2-body term $R^{(1)}_\text{2body}$ and the 1-body term $R^{(1)}_\text{1body}$. Use the superscript $[i]$ to denote the $i^\text{th}$ brane. The 2-body term $R^{(1)}_\text{2body}$ would be the term composed of terms quadratic in $E_{pq}$, that is, $E^{[1]}_{p_1q_1}E^{[2]}_{p_2q_2}$. The 1-body term $R^{(1)}_\text{1body}$ would be composed of terms linear in $E_{pq}$, that is either $E^{[1]}_{pq}$ or $E^{[2]}_{pq}$. The scalar in $R^{(1)}$ corresponds to an overall factor of $R$ and can be safely discarded in our discussions.

\subsection{The Exchange Diagram}\label{sec:exchange_diagram}
The horizontal $\mathrm{M5}_2$ couples to the bulk through $A_{\overline{X}}$, and the tilted $\mathrm{M5}_1$ couples to the bulk through $A_{\overline{X}}+\frac{\lambda}{2}A_t$. The exchange diagram is
\begin{align}
    R^{(1)}_\text{exch}=&\alpha_s^2\sum_{m,n\geq0}\frac{1}{m!n!}\int_\text{Cyl}\,\d^2X_1\,\int_\text{Cyl}\!\d^2X_2\,W^{[1](m+1)}(X_1)W^{[2](n+1)}(X_2)\,\frac{\lambda}{2}\,\partial_{P_1}^m\partial_{P_2}^n\left\langle A_t(v_1)A_{\overline{X}}(v_2)\right\rangle\;,
\end{align}
where $v_1=(t_1(s_1),P_1,X_1)$ and $v_2 = (t_2,P_2,X_2)$.

Denote $X_i=s_i+\ii \theta_i$. Then $\d X_i=\d s_i+\ii \d \theta_i$ is a complex 1-form, and $\d^2X_{\mathbb{R},i}=\d s_i\wedge\d\theta_i$ is the real area form. In particular, $\d^2X_i = \d X_i \wedge \d \overline{X}_i = -2\ii \d s_i \wedge \d \theta_i = -2\ii \d^2X_{\mathbb{R},i}$. Expand $W^{[i]}(X)=\sum\limits_rW^{[i]}_{r}\ee^{-rX}$. First integrating over $(\theta_1,\theta_2)$, we obtain
\begin{align}
    R^{(1)}_{\mathrm{exch}}=&\alpha_s^2\sum_{m,n\geq0}\frac{1}{m!n!}(-2\ii)^22\pi\sum_rW^{[1](m+1)}_{r}W^{[2](n+1)}_{-r}\int_{\mathbb{R}}\!\d s_1\!\int_{\mathbb{R}}\!\d s_2\,\frac{\lambda}{2}\,\ee^{-r(s_1-s_2)}\int_{-\infty}^{\infty}\!\d\phi\,\ee^{-\mathrm{i}r\phi}\nonumber\\
    &\left(-\frac{3\hbar}{16\pi^2}\right)\partial_{P_1}^m\partial_{P_2}^n\left(\frac{\overline{P}_{12}}{\left(\lambda^2(s_1-s_0)^2+|P_{12}|^2+(s_1-s_2)^2+\phi^2\right)^{5/2}}\right)\;.
\end{align}
Here, we have defined $\phi=\theta_1-\theta_2$ and used the identity
\begin{equation}
    \int_0^{2\pi}\!\d\theta_1\!\int_0^{2\pi}\!\d\theta_2\,\ee^{-\ii r_1\theta_1-\ii r_2\theta_2}\sum_{k\in\mathbb{Z}}G(\theta_1-\theta_2+2\pi k)=2\pi\delta_{r_1+r_2,0}\int_{-\infty}^{\infty}\!\d\phi\,\ee^{-\ii r_1\phi}G(\phi)
\end{equation}
for any function $G(\theta)$ that is absolutely integrable.

Now, apply the substitution $(s_1,s_2)\rightarrow(\mathtt{s}=\lambda(s_1-s_0),s_{12}=s_1-s_2)$, and define $Y:= \sigma+\ii\phi$. The Jacobian is
\begin{equation}
    \lambda \, \d s_1\, \d s_2\, \d\phi = \mathrm{sgn} \lambda \, \d \mathtt{s}\, \d s_{12}\, \d\phi = \mathrm{sgn}\lambda \, \d \mathtt{s}\, \d^2 Y_{\mathbb{R}}\;,
\end{equation}
and we obtain
\begin{equation}
    R^{(1)}_\text{exch}=\alpha_s^2\,\mathrm{sgn}\,(\lambda)\sum_{m,n}\frac{1}{m!n!}\sum_r W^{[1](m+1)}_{r}W^{[2](n+1)}_{-r}(-2\mathrm{i})^2\,2\pi\cdot\frac{1}{2}\mathcal{J}_{m,n}(r)\;,
\end{equation}
where
\begin{equation}
    \mathcal J_{m,n}(r):=\int_{\mathbb{R}}\!\d\mathtt{s} \int_{\mathbb{C}}\!\d^2Y_{\mathbb{R}}\,\ee^{-rY}\partial_{P_1}^m\partial_{P_2}^n\left(-\frac{3\hbar}{16\pi^2}\frac{\overline{P}_{12}}{(\mathtt{s}^2+|P_{12}|^2+|Y|^2)^{5/2}}\right)\;.\label{middle_2}
\end{equation}
Integrating over $\mathtt{s}$ and $Y$ then gives
\begin{equation}
    \int_{\mathbb{R}}\d\mathtt{s}\int_{\mathbb{C}}\d^2Y_{\mathbb{R}}\,\ee^{-rY}\frac{\overline{P}}{(\mathtt{s}^2+|P|^2+|Y|^2)^{5/2}}=\frac{4\pi}{3}\frac{1}{P}\;,\label{middle_res}
\end{equation}
where we have used the identities\footnote{For the second integral, we need to perform the angular integral first as the full integral is not absolutely convergent for $r\neq0$.}
\begin{equation}
    \int_{\mathbb{R}}\d t\,\frac{1}{(t^2+a)^{5/2}}=\frac{4}{3a^2}\;,\quad\int_{\mathbb{C}}\d^2Y_{\mathbb{R}}\,\frac{\ee^{-rY}}{(|Y|^2+a^2)^2}=\frac{\pi}{a^2}\;. 
\end{equation}
Plugging \eqref{middle_res} into \eqref{middle_2}, we have
\begin{tcolorbox}
    \begin{equation}
        R^{(1)}_\text{exch}=\hbar\,\alpha_s^2\,\mathrm{sgn}(\lambda)\,\sum_{m,n\geq0}(-1)^m\binom{m+n}{m}\frac{1}{(P_{12})^{m+n+1}}\sum_{r\in\mathbb{Z}}W^{[1](m+1)}_{r}W^{[2](n+1)}_{-r}\;.\label{exchange_amplitude}
    \end{equation}
\end{tcolorbox}
The mode algebras $W^{[i](m+1)}_{r}$ can be expressed in their operator forms as in \eqref{W_algebra_operator_form}. Then the 2-body term is
\begin{tcolorbox}
    \begin{equation}
    R_\text{2body}^{(1)}=-\varepsilon_1\,\mathrm{sgn}(\lambda)\sum_{q_1-p_1+q_2-p_2=0}\frac{E^{[1]}_{q_1p_1}E^{[2]}_{q_2p_2}}{P_{12}+\kappa(m_1-m_2)}=\mathrm{sgn}(\lambda)\,\beta\sum_{q_1-p_1+q_2-p_2=0}\frac{E^{[1]}_{q_1p_1}E^{[2]}_{q_2p_2}}{u-m_1+m_2}\;,\label{2body_amplitude}
\end{equation}
\end{tcolorbox}
where we have denoted $m_i=\frac{p_i+q_i}{2}$ and used $\hbar \alpha_s^2=-\kappa^2\varepsilon_1$. The positions of the branes and the spectral parameters are related by $P_i=-\kappa u_i$, so that $u:=u_1-u_2=-P_{12}/\kappa$. We have also used the identity
\begin{equation}
    \sum_{m,n\geq0}(-1)^m\binom{m+n}{m}\frac{y_1^my_2^n}{x^{m+n+1}}=\sum_{N\geq0}\frac{(y_2-y_1)^N}{x^{N+1}}=\frac{1}{x+y_1-y_2}\;.
\end{equation}

\subsection{The One-Body Term}\label{One_body_term}
Now, let us consider the one-body term $R^{(1)}_\text{1body}$. There are two sources for the one-body terms:
\begin{enumerate}
    \item \textbf{Single-point functions of currents:} The modes $W_{r}^{[i](m+1)}$ in \eqref{exchange_amplitude} can be written as
    \begin{equation}
        W_{r}^{[i](m+1)} = C_m \delta_{r,0} + :W_{r}^{[i](m+1)}:\;.
    \end{equation}
    The 2-body term in \eqref{2body_amplitude} corresponds to the case when both $W_{r}^{[i](m+1)}$ in \eqref{exchange_amplitude} take their normally ordered parts. We also have the part contributing to the 1-body term
    \begin{equation}
        \mathrm{sgn}\lambda\,\hbar\,\alpha_s^2\,\sum_{m,n\geq0}(-1)^m\binom{m+n}{m}\frac{1}{P_{12}^{m+n+1}}\left(C_n:{W^{[1](m+1)}_{0}:}+C_m:{W^{[2](n+1)}_{0}:}\right)\;. \label{single_term_0}
    \end{equation}
    Here, $:W_{0}^{[i](m+1)}:\,=-\frac{1}{\kappa}\sum\limits_{p}E_{pp}^{[i]}(\kappa p )^m$.
    \item \textbf{Background diagrams:} The currents of one brane are coupled to the back reaction background of the other brane. The angular integrals also only give $W_{0}^{[i](m+1)}$, which is $E_{pp}^{[i]}$ up to some unimportant constant terms.
\end{enumerate}
    
Therefore, in general, the 1-body term has the form
\begin{tcolorbox}
    \begin{equation}
        R_\text{1body}^{(1)}=-\beta\operatorname{sgn}(\lambda)\sum_{p}F_1(p)E_{pp}^{[1]}+\beta\operatorname{sgn}(\lambda)\sum_{p}F_{2}(p)E_{pp}^{[2]}\;. 
    \end{equation}
\end{tcolorbox}
In what follows, we shall compute the background diagrams to determine $F_{1,2}(p)$.

\paragraph{Case 1: M5$_1$ couples to the background of M5$_2$} The background of M5$_2$ is
\begin{equation}
    A_t^{(0,2)} = -\frac{\varepsilon_1}{\kappa}\left((t-t_2)^2+|P-P_2|^2\right)^{-1/2}\;.
\end{equation}
The tilted brane M5$_1$ couples to it through $\frac{1}{2}\lambda A_t$. Performing the substitution $t'=t_1(s)-t_2$, we obtain
\begin{align}
    &2\pi\ii\alpha_s\sum_m\frac{1}{m!}W^{[1](m+1)}_{0}\partial_P^m\!\int_\mathbb{R}\!\d t'\, \mathrm{sgn}\lambda\,A^{(0,2)}_t\bigg|_{P=P_1}\nonumber\\
    =&-\varepsilon_1\,\mathrm{sgn}\lambda\sum_{m\geq1}\frac{(-1)^m}{m}\frac{W^{[1](m+1)}_{0}}{P_{12}^m}\nonumber\\ 
    =&-\beta\,\mathrm{sgn}\lambda\sum_pE^{[1]}_{pp}\log\left(1-\frac pu\right)\;.\label{single_term_1}
\end{align}
Here, we have used the following facts in sequence:
\begin{itemize}
    \item Angular integration: $\int\d^2X_\mathbb{R}\,W(X)f(s)=-2\ii\cdot2\pi W_0\int\d s\,f(s)$.
    \item $\int\d t\,A^{(0)}_t=-\frac{\varepsilon_1}{\kappa}\left(\text{divergence}-\log|P-P_2|^2\right)$, and $\partial_P^m\left(-\log|P-P_2|^2\right)=(-1)^m(m-1)!/(P-P_2)^m$ for $m\geq1$.
    \item $-2\pi\ii\alpha_s/\kappa=-1$.
    \item The term with $m=0$ is proportional to $\text{divergence}\times j_{i,0}$. From the standard picture of bosonisation, the eigenvalue of $j_{i,0}$ is non-physical\footnote{In \cite{Ishtiaque:2024orn}, such logarithmic divergences are cancelled by extra contact terms.}, and we set $j_{i,0}=0$.
\end{itemize}

\paragraph{Case 2: M5$_2$ couples to the background of M5$_1$} The horizontal brane M5$_2$ only couples to $A_{\overline{X}}$. According to \eqref{Background_field}, at $\varepsilon_1$-order, we have $A_{\overline{X}}^{(0,1)} = -\frac{1}{2}\lambda A_t^{(0)}(t-t_1(s),P-P_1)$. Substituting $t'=t_1(s)-t_2$, we obtain
\begin{align}
    &-2\pi\ii\alpha_s\sum_m\frac{1}{m!}W^{[2](m+1)}_{0}\partial_P^m\!\int_\mathbb{R}\!\d t'\,\mathrm{sgn}\lambda\,A^{(0,1)}_t\bigg|_{P=P_2}\nonumber\\
    =&\varepsilon_1\,\mathrm{sgn}\lambda\sum_{m\geq1}\frac{1}{m}\frac{W^{[2](m+1)}_{0}}{(P_{12})^m}\nonumber\\
    =&\beta\,\mathrm{sgn}\lambda\sum_pE^{[2]}_{pp}\log\left(1+\frac pu\right)\;.\label{single_term_2}
\end{align}

\paragraph{Cases (3) and (4): single-point terms} Plugging the free field realisation of the modes in \eqref{W_algebra_operator_form} into \eqref{single_term_0}, we obtain
\begin{equation}
    \beta\,\mathrm{sgn}\lambda\sum_pE_{pp}^{[1]} \sum_{n\geq0}\frac{(-1)^n\zeta(-n,1/2)}{(u-p)^{n+1}} + \beta\,\mathrm{sgn}\lambda\sum_pE_{pp}^{[2]} \sum_{n\geq0}\frac{\zeta(-n,1/2)}{(u+p)^{n+1}}\;.\label{single_term_34}
\end{equation}
By the standard asymptotic expansion\footnote{We may use this asymptotic expansion since these series would enter only through $\sum\limits_pE_{pp}(\dots)$. On each state of the Fock module, only finitely many $E_{pp}$ would be non-zero, and $\sum\limits_pE_{pp}=j_0$ acts as zero in the charge-zero sector $j_0=0$ that we restrict to. Since the entire divergent part of each series is independent of $p$, it drops out.}
\begin{equation}
    \log x - \psi(x+1/2) \sim \sum_{n\geq0} \frac{(-1)^n\zeta(-n,1/2)}{x^{n+1}}\;,\quad\psi(x) = \frac{\d}{\d x}\log \Gamma(x)\;, 
\end{equation}
where $\Gamma(x)$ is the $\Gamma$-function and $\psi(x)$ is the digamma function, we can see that the first term in \eqref{single_term_34} is the asymptotic expansion of $-\psi(1/2+u-p)+\log(u-p)$ while the second term is that of $\psi(1/2+u+p)-\log(u+p)$.

Summing up \eqref{single_term_1}, \eqref{single_term_2}, and \eqref{single_term_34} then gives the coefficients in the 1-body term:
\begin{tcolorbox}
    \begin{subequations}
    \begin{align}
        &F_1(p) = \log \left(1-\frac{p}{u}\right)+\psi\left(\frac{1}{2}+u-p\right)-\log(u-p) = \psi\left(\frac{1}{2}+u-p\right)-\log u\;,\\
        &F_2(p) = \log\left(1+\frac{p}{u}\right)+\psi\left(\frac{1}{2}+u+p\right)-\log(u+p) = \psi\left(\frac{1}{2}-u-p\right)-\pi \cot \pi u-\log u\;.
    \end{align}
\end{subequations}
\end{tcolorbox}
Note that $\log u$ and $\pi \cot \pi u$ do not depend on $p$. They will be multiplied by $\sum\limits_pE_{pp}=j_0$, which is central and vanishes in the charge-zero sector we consider, so they can be discarded.

\subsection{The Maulik--Okounkov \texorpdfstring{$R$-Matrix}{R-Matrix}}\label{Rmat}
The result is
\begin{tcolorbox}
    \begin{equation}
        R(u) = 1+\mathrm{sgn}(\lambda) \beta \rho(u) +O\left(\varepsilon_1^2\right)\;,\quad\beta = \frac{\varepsilon_1}{\sqrt{-\varepsilon_2\varepsilon_3}}\;,\quad u=u_1-u_2=-P_{12}/\kappa\;,
    \end{equation}
\end{tcolorbox}
where
\begin{tcolorbox}
    \begin{equation}
        \rho(u)=\sum_{q_1-p_1+q_2-p_2=0}\frac{E^{[1]}_{q_1p_1} E^{[2]}_{q_2p_2}}{u-\frac{p_1+q_1}{2}+\frac{p_2+q_2}{2}}-\sum_{p}\psi\left(\frac{1}{2}+u-p\right)E^{[1]}_{pp}+\sum_p\psi\left(\frac{1}{2}-u-p\right)E^{[2]}_{pp}\;.\label{rho}
    \end{equation}
\end{tcolorbox}
In the following discussions, we shall also write the first term in \eqref{rho} as $\rho_\text{2body}$ and the latter two terms together as $\rho_\text{1body}$. Our claim is that this is the MO $R$-matrix (at the leading order), and we shall verify this in the next subsection. Before that, we give two remarks:
\begin{itemize}
     \item \textbf{Dependence on $\lambda$:} The result does not depend on the concrete value of $\lambda$ but only on its sign since it will change the order of two branes at $s\to\pm \infty$. It also does not depend on any parameter other than the spectral parameter $u=u_1-u_2$.
     \item \textbf{Unitarity:} Let $\rho_{21}$ denote $\rho_{12}:=\rho$ with its two tensor factors exchanged. Then \eqref{rho} satisfies
     \begin{equation}
        \rho_{21}(-u) = -\rho_{12}(u)\;.
     \end{equation}
     This is the first-order form of the Reidemeister II move condition $R_{12}(u)R_{21}(-u)=1$.
\end{itemize}

\paragraph{Integrable lattice models from intersecting M5-branes} Let us now give a brief comment on integrable lattice models. It is known that integrable lattice models can be constructed from the $R$-matrices satisfying the YBE by setting $R$-matrices to be the Boltzmann weight on the lattice points. For the MO $R$-matrix of the affine Yangian $Y\left(\widehat{\mathfrak{gl}}_1\right)$, it was found in \cite{Litvinov2013ILW} that the corresponding integrable lattice model is the quantum intermediate long wave (ILW) model. The transfer matrix $\mathcal{T}_{\text{qILW}}\in \mathrm{End}(\mathcal{F}_1\otimes\mathcal{F}_2\otimes\dots\otimes\mathcal{F}_N)$ is
\begin{equation}\label{qILW_transfer_mat}
    \mathcal{T}_{\mathrm{qILW}}(\sigma)=\frac{\tr_{\mathcal{F}_0}\left( \mathtt{q}^{L_0^{(0)}}R_{01}(u-u_1)R_{02}(u-u_2)\dots R_{0N}(u-u_N)\right)}{\tr_{\mathcal{F}_0}\mathtt{q}^{L_0^{(0)}}}\;,
\end{equation}
where $R_{0i}(u-u_i)$ is the MO $R$-matrix over the Fock space $\mathcal{F}_0\otimes\mathcal{F}_i$, and $\mathtt{q}=\ee^\sigma$ is the twist parameter. In the limit $\mathtt{q}\rightarrow0$, that is, $\mathrm{Re}\,\sigma\rightarrow-\infty$, this becomes the quantum Benjamin--Ono model.
    
\begin{figure}[htbp]
    \centering
    \includegraphics[width=0.5\linewidth]{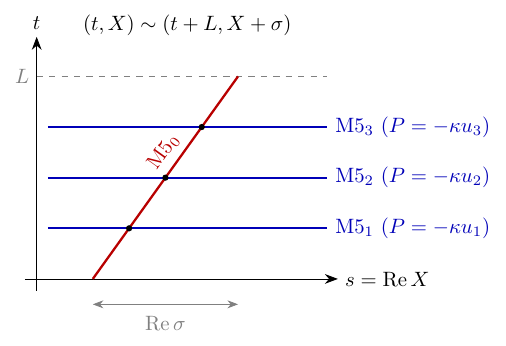}
    \caption{The configuration of M5-branes which leads to the quantum ILW model.}
    \label{fig:lattice_model}
\end{figure}

From the perspective of the 5d CS theory, the interpretation of the above model is clear. As shown in \cref{fig:lattice_model}, we first take the identification $(t,X)\sim(t+L,X+\sigma)$ on $\mathbb{R}_t\times \mathbb{C}_X^{\times}$. Then we put $N$ horizontal M5-branes at $P=-\kappa u_i$ and one tilted M5-brane M5$_0$ crossing all the horizontal M5-branes such that only M5$_0$ is closed. We expect this configuration to recover the transfer matrix \eqref{qILW_transfer_mat}.

\subsection{Verifications}\label{verifications}
Let us now verify that $\rho$ satisfies the first-order intertwining relations of the MO $R$-matrix. Recall that
\begin{equation}
    j^{[i]}_{n}=\sum_pE^{[i]}_{p+n,p}\;,\quad L^{[i]}_{n}=-\sum_p\left(p+\frac{n}{2}\right)E^{[i]}_{p+n,p}\;,
\end{equation}
where the extra superscript $i=1,2$ labels the M5-branes. We have
\begin{equation}
    \left[j^{[i]}_{k},j^{[j]}_{l}\right]=k\delta_{ij}\delta_{k+l,0}\;,\quad L^{[i]}_{n}=\frac{1}{2}\sum_kj^{[i]}_{k}j^{[i]}_{n-k}\;.
\end{equation}
For brevity, write $\Phi_k=j^{[1]}_{k}+j^{[2]}_{k}$, $\upphi_k=j^{[1]}_{k}-j^{[2]}_{k}$ for $k\neq0$, and $\Phi_0=u_1+u_2$, $\upphi_0=u_1-u_2=u$. Define
\begin{equation}
    L^\upphi_n(u)=\frac{1}{2}u\upphi_n+\frac{1}{4}\sum_{k\neq0,n}\upphi_k\upphi_{n-k}\;.
\end{equation}

\begin{figure}[htbp]
    \centering
    \includegraphics[width=0.8\linewidth]{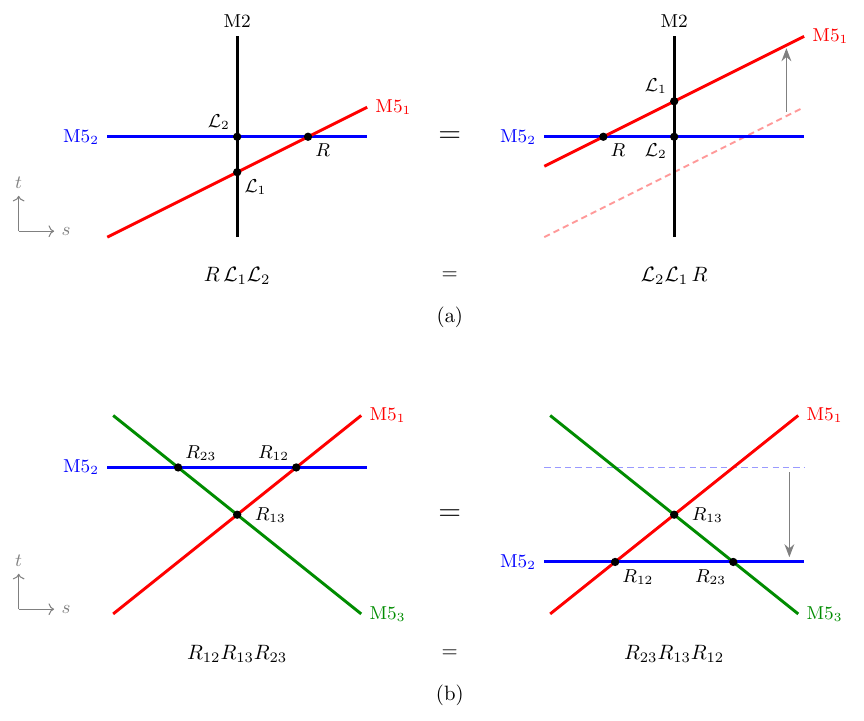}
    \caption{The $R\mathcal{L}\mathcal{L}$ relation (a) and the YBE (b) from translating an M5-brane along $\mathbb{R}_t$. The dashed lines mark its original position.}
    \label{fig:RLL_YBE}
\end{figure}

Now, the $R$-matrix satisfies $R(\mathcal{L}_1\mathcal{L}_2)=(\mathcal{L}_2\mathcal{L}_1)R$ (see \cref{fig:RLL_YBE}(a)) for the two Miura operators\footnote{The reason for the extra factor of $u_i$ is that we have chosen the zero mode $j^{[i]}_0$ to act on the Fock space as $j^{[i]}_0|\varnothing\rangle_{u_i}=0$ rather than $u_i|\varnothing\rangle_{u_i}$.} $\mathcal{L}_i=\varepsilon_1\partial_X+\kappa\left(u_i+j^{[i]}(X)\right)$. Write $\partial=\partial_X$. Expanding the Miura operators, we have
\begin{equation}
    \mathcal{L}_1\mathcal{L}_2=\varepsilon_1^2\partial^2+\varepsilon_1\kappa\left(j^{[1]}+j^{[2]}+u_1+u_2\right)\partial+\varepsilon_1\kappa\partial j^{[2]}+\kappa^2\left(j^{[1]}+u_1\right)\left(j^{[2]}+u_2\right)\;,
\end{equation}
and $\mathcal{L}_2\mathcal{L}_1$ has the same expression but with $\partial j^{[2]}$ replaced by $\partial j^{[1]}$. Therefore, there are two equations we need to verify:
\begin{subequations}
    \begin{align}
        &R\left(j^{[1]}+j^{[2]}+u_1+u_2\right)=\left(j^{[1]}+j^{[2]}+u_1+u_2\right)R\;,\nonumber\\
        &R\left(\left(j^{[1]}+u_1\right)\left(j^{[2]}+u_2\right)+\beta\partial j^{[2]}\right)=\left(\left(j^{[1]}+u_1\right)\left(j^{[2]}+u_2\right)+\beta\partial j^{[1]}\right)R\;.
    \end{align}
\end{subequations}
As $R=1+\beta\rho+O\left(\beta^2\right)$, at the first level, the equations become
\begin{equation}
    [\rho,\Phi]=0\;,\quad\left[\rho,\left(j^{[1]}+u_1\right)\left(j^{[2]}+u_2\right)\right]=\partial\upphi\;,
\end{equation}
where $\Phi$ and $\upphi$ include the zero modes $u_1\pm u_2$. Expand the currents as $j^{[i]}(X)=\sum\limits_nj^{[i]}_n\ee^{-nX}$. The two equations may then be written as
\begin{equation}
    [\rho,\Phi_n]=0\;,\quad\left[L^\upphi_n,\rho\right]=-n\upphi_n\;.\label{commverifications}
\end{equation}
Therefore, it suffices to show that $\rho$ satisfies these equations.

\paragraph{A direct verification} Since $E^\dagger_{qp}=E_{pq}$, we have $j^{[i]\dagger}_{n}=j^{[i]}_{-n}$. Therefore, $\Phi^\dagger_n=\Phi_{-n}$ and $\upphi^\dagger_n=\upphi_{-n}$. Moreover, $\rho(u)^\dagger=\rho\left(\overline{u}\right)$ and $L^\upphi_n(u)^\dagger=L^\upphi_{-n}\left(\overline{u}\right)$. Suppose that the commutators in \eqref{commverifications} hold for $n>0$ (and generic $u$). Then by taking $\overline{u}$ and using $[X,Y]^\dagger=\left[Y^\dagger,X^\dagger\right]$, we get
\begin{equation}
    [\Phi_{-n},\rho(u)]=0\;,\quad\left[\rho(u),L^\upphi_{-n}(u)\right]=-n\upphi_{-n}\;.
\end{equation}
Therefore, it suffices to show the identities for $n>0$, and we shall assume $n>0$.

Let us first show that $[\rho,\Phi_n]=0$. Notice that
\begin{equation}
    [j_n,E_{qp}]=E_{q+n,p}-E_{q,p-n}+\delta_{p,q+n}(\theta(p)-\theta(q))\;.
\end{equation}
The commutator between $\rho_\text{2body}$ and $\Phi_n$ gives
\begin{align}
    &\sum_{q_1-p_1+q_2-p_2=0}\frac{1}{u+p_2-q_1}(E^{[1]}_{q_1+n,p_1}E^{[2]}_{q_2p_2}-E^{[1]}_{q_1,p_1-n}E^{[2]}_{q_2p_2}+E^{[1]}_{q_1p_1}E^{[2]}_{q_2+n,p_2}-E^{[1]}_{q_1p_1}E^{[2]}_{q_2,p_2-n})\nonumber\\
    &+\sum_{q_1-p_1+q_2-p_2=0}\frac{1}{u+p_2-q_1}(\delta_{p_1,q_1+n}(\theta(q_1+n)-\theta(q_1))E^{[2]}_{q_2p_2}+\delta_{p_2,q_2+n}(\theta(q_2+n)-\theta(q_2))E^{[1]}_{q_1p_1})\;.\label{Phirho2body}
\end{align}
Consider the first line. In each of the four sums, change the summation variable so that the terms all become $E^{[1]}_{q_1p_1}E^{[2]}_{q_2p_2}$. In other words, we replace $q_1$ by $q_1-n$ in the first sum, $p_1$ by $p_1+n$ in the second, $q_2$ by $q_2-n$ in the third, and $p_2$ by $p_2+n$ in the fourth. Now, every sum runs over $q_1-p_1+q_2-p_2=n$. The denominators become $u+n+p_2-q_1$, $u+p_2-q_1$, $u+p_2-q_1$, and $u+n+p_2-q_1$ respectively. The coefficient of each factor is therefore
\begin{equation}
    \frac{1}{u+n+p_2-q_1}-\frac{1}{u+p_2-q_1}+\frac{1}{u+p_2-q_1}-\frac{1}{u+n+p_2-q_1}=0\;.
\end{equation}
Now for the second line in \eqref{Phirho2body}, due to the Heaviside functions, the remaining terms would have $q_i<0<q_i+n$. In other words, $q_i=-n+1/2,\dots,-1/2$. Therefore, the surviving terms are
\begin{equation}
    \sum_k\left(\sum_{q_1=-n+1/2}^{-1/2}\frac{1}{u+k-q_1}E^{[2]}_{k+n,k}+\sum_{q_2=-n+1/2}^{-1/2}\frac{1}{u-k+q_2}E^{[1]}_{k+n,k}\right)\;.
\end{equation}

For the commutator between $\Phi_n$ and $\rho_\text{1body}$, we have
\begin{subequations}
    \begin{align}
        &\left[j_{1,n},-\sum_p\psi(1/2+u-p)E^{[1]}_{pp}\right]=-\sum_p\psi(1/2+u-p)\left(E^{[1]}_{p+n,p}-E^{[1]}_{p,p-n}\right)\nonumber\\
        =&-\sum_p(\psi(1/2+u-p)-\psi(1/2+u-p-n))E^{[1]}_{p+n,p}\;,\\
        &\left[j_{2,n},\sum_p\psi(1/2-u-p)E^{[2]}_{pp}\right]=\sum_p\psi(1/2-u-p)\left(E^{[2]}_{p+n,p}-E^{[2]}_{p,p-n}\right)\nonumber\\
        =&\sum_p(\psi(1/2-u-p)-\psi(1/2-u-p-n))E^{[2]}_{p+n,p}\;.
    \end{align}
\end{subequations}
Using the identity $\psi(u+1)-\psi(u)=1/u$ for the digamma function, we have
\begin{subequations}
    \begin{align}
        &-\sum_{j=1}^n\frac{1}{1/2+u-p-j}E^{[1]}_{p+n,p}=-\sum_{q_2=-n+1/2}^{-1/2}\frac{1}{u-p+q_2}E^{[1]}_{p+n,p}\;,\\
        &\sum_{j=1}^n\frac{1}{1/2-u-p-j}E^{[2]}_{p+n,p}=-\sum_{q_1=-n+1/2}^{-1/2}\frac{1}{u+p-q_1}E^{[2]}_{p+n,p}\;.
    \end{align}
\end{subequations}
These cancel the above factors from the contribution of $\rho_\text{2body}$, and hence $[\rho,\Phi_n]$ vanishes.

Now, let us consider the commutator between $L^\upphi_n$ and $\rho$. We may write $L^\upphi_n$ as
\begin{equation}
    L^\upphi_n=L^{[1]}_{n}+L^{[2]}_{n}+\frac{1}{2}u\left(j^{[1]}_{n}-j^{[2]}_{n}\right)-\frac{1}{4}\sum_{k\neq0,n}\Phi_k\Phi_{n-k}\;,
\end{equation}
where
\begin{equation}
    L^{[i]}_{n}=\frac{1}{2}\sum_{k\neq0,n}j^{[i]}_{k}j^{[i]}_{n-k}\;.
\end{equation}
Since $\Phi_n$ commutes with $\rho$, we only need to consider the first three terms. We have
\begin{equation}
    L^{[1]}_{n}+\frac{1}{2}uj^{[1]}_{n}=-\sum_k\left(k+\frac{n}{2}-\frac{u}{2}\right)E^{[1]}_{k+n,k}\;,\quad L^{[2]}_{n}-\frac{1}{2}uj^{[2]}_{n}=-\sum_k\left(k+\frac{n}{2}+\frac{u}{2}\right)E^{[2]}_{k+n,k}\;,
\end{equation}
and we shall consider the commutators of $\rho$ and these two factors. In particular, we have
\begin{subequations}
    \begin{align}
        \left[L^{[1]}_{n}+\frac{1}{2}uj^{[1]}_{n},E^{[1]}_{qp}\right]=&-\left(q+\frac{n}{2}-\frac{u}{2}\right)E^{[1]}_{q+n,p}+\left(p-\frac{n}{2}-\frac{u}{2}\right)E^{[1]}_{q,p-n}\nonumber\\
        &-\delta_{p,q+n}\left(q+\frac{n}{2}-\frac{u}{2}\right)(\theta(p)-\theta(q))\;,\\
        \left[L^{[2]}_{n}-\frac{1}{2}uj^{[2]}_{n},E^{[2]}_{qp}\right]=&-\left(q+\frac{n}{2}+\frac{u}{2}\right)E^{[2]}_{q+n,p}+\left(p-\frac{n}{2}+\frac{u}{2}\right)E^{[2]}_{q,p-n}\nonumber\\
        &-\delta_{p,q+n}\left(q+\frac{n}{2}+\frac{u}{2}\right)(\theta(p)-\theta(q))\;.
    \end{align}
\end{subequations}
Similar to the discussions on $[\rho,\Phi_n]$, we have
\begin{align}
    \left[L^\upphi_n,\rho\right]=&\sum_k\left(\sum_{q=-n+1/2}^{-1/2}\frac{-\left(q+\frac{n}{2}+\frac{u}{2}\right)+\left(k+\frac{n}{2}-\frac{u}{2}\right)}{u-k+q}E^{[1]}_{k+n,k}\right.\nonumber\\
    &\qquad\quad\left.+\sum_{q=-n+1/2}^{-1/2}\frac{-\left(q+\frac{n}{2}-\frac{u}{2}\right)+\left(k+\frac{n}{2}+\frac{u}{2}\right)}{u+k-q}E^{[2]}_{k+n,k}\right)\nonumber\\
    =&-n\left(j^{[1]}_{n}-j^{[2]}_{n}\right)=-n\upphi_n\;.
\end{align}
Therefore, $\rho$ is indeed the MO $R$-matrix at the first order.

\paragraph{A bosonised form} We may also consider the bosonisation of the above fermionic expressions. Recall that
\begin{equation}
    \Psi(X)=\sum_{p\in\mathbb{Z}+\frac{1}{2}}a_p\ee^{pX}\;,\quad\Psi^{\dagger}(X)=\sum_{q\in \mathbb{Z}+\frac{1}{2}}a_{q}^{\dagger}\ee^{-qX}\;.
\end{equation}
Their normally ordered product gives
\begin{equation}
    :\Psi^{[i]\dagger}(X_1)\Psi^{[i]}(X_2):=\sum_{p,q}E^{[i]}_{qp}\ee^{-qX_1+pX_2}\;.
\end{equation}
At $X_1=X_2$, this is equal to $j_i(X)=\sum\limits_nj_{i,n}\ee^{-nX}$. By the standard bosonisation of a free complex fermion, the normally ordered product on the cylinder may be written as
\begin{equation}
    :\Psi^{[i]\dagger}(X_1)\Psi^{[i]}(X_2):=\frac{:\ee^{\int_{X_2}^{X_1}j^{[i]}(X')\d X'}:-1}{2\sinh\frac{X_1-X_2}{2}}\;,
\end{equation}
where $\Psi^{[i]\dagger}(X)=:\ee^{\chi^{[i]}(X)}:$, $\Psi^{[i]}(X)=:\ee^{-\chi^{[i]}(X)}:$, and $j^{[i]}(X)=\partial\chi^{[i]}(X)$, for the free boson $\chi^{[i]}$.

We further use the integral form
\begin{equation}
    \frac{1}{u-m_1+m_2}=\int_0^\infty\d s\,\ee^{-su}\,\ee^{sm_1}\,\ee^{-sm_2}
\end{equation}
when the real part of the denominator is positive. Then the 2-body part can be written as
\begin{equation}
    \rho_\text{2body}=\oint\frac{\d X}{2\pi\ii}\int_0^\infty\d s\,\ee^{-su}:\Psi^{[1]\dagger}(X-s/2)\Psi^{[1]}(X+s/2):\,:\Psi^{[2]\dagger}(X+s/2)\Psi^{[2]}(X-s/2):\;.
\end{equation}
For brevity, denote
\begin{equation}
    \mathtt{A}=:\ee^{-\int_{X-s/2}^{X+s/2}j^{[1]}(X')\d X'}:\;,\quad \mathtt{B}=:\ee^{\int_{X-s/2}^{X+s/2}j^{[2]}(X')\d X'}:\;.
\end{equation}
Then
\begin{equation}
    \rho_\text{2body}=-\oint\frac{\d X}{2\pi\ii}\int_0^\infty\d s\,\ee^{-su}\frac{(\mathtt{A}-1)(\mathtt{B}-1)}{4\sinh^2(s/2)}\;.
\end{equation}
In particular, we have
\begin{equation}
    (\mathtt{A}-1)(\mathtt{B}-1)=\left(:\ee^{-\Xi_s(X)}:-1+s\upphi(X)\right)-((\mathtt{A}-1)+(\mathtt{B}-1)+s\upphi(X))\;,
\end{equation}
where $\Xi_s(X)=\int_{X-s/2}^{X+s/2}\left(j^{[1]}-j^{[2]}\right)$. Therefore, we may write $\rho_\text{2body}$ as the following two integrals:
\begin{align}
    \rho_\text{2body}=&-\oint\frac{\d X}{2\pi\ii}\int_0^\infty\d s\frac{\ee^{-su}}{4\sinh^2(s/2)}\left(:\ee^{-\Xi_s(X)}:-1+s\upphi\right)\nonumber\\
    &+\oint\frac{\d X}{2\pi\ii}\int_0^\infty\d s\frac{\ee^{-su}}{4\sinh^2(s/2)}((\mathtt{A}-1)+(\mathtt{B}-1)+s\upphi)\;.\label{rho2bodyint}
\end{align}
Adding $s\upphi$ ensures the convergence of the integrals at $s\rightarrow0$ due to the factor $\sinh^2(s/2)$ in the denominator.

For the integral in the second line of \eqref{rho2bodyint}, let us write $\mathtt{A}$ and $\mathtt{B}$ using the normal ordered products of $\Psi$. It becomes
\begin{equation}
    \int_0^\infty\d s\,\frac{\ee^{-su}}{2\sinh(s/2)}\left(-\sum_pE^{[1]}_{pp}\,\ee^{sp}+\sum_pE^{[2]}_{pp}\,\ee^{-sp}\right)\;,
\end{equation}
where the contour integral for $X$ only keeps the terms with $E^{[i]}_{pp}$. Since $\sum\limits_pE^{[i]}_{pp}=j^{[i]}_0=0$ in the charge-zero sector, we may write
\begin{equation}
    \int_0^\infty\mathrm{d}s\,\frac{\ee^{-su}}{2\sinh(s/2)}\left(-\sum_pE^{[1]}_{pp}\left(\ee^{sp}-1\right)+\sum_pE^{[2]}_{pp}\left(\ee^{-sp}-1\right)\right)\;.
\end{equation}
By using the fact
\begin{equation}
    \int_0^\infty\d s\,\frac{\ee^{-su}\left(\ee^{sp}-1\right)}{2\sinh(s/2)}=\psi\left(u+\frac{1}{2}\right)-\psi\left(\frac{1}{2}+u-p\right)\;,
\end{equation}
we get
\begin{equation}
    \sum_pE^{[1]}_{pp}\psi\left(\frac{1}{2}+u-p\right)-\sum_pE^{[2]}_{pp}\psi\left(\frac{1}{2}+u+p\right)\;.
\end{equation}
Recall that
\begin{equation}
    \rho_\text{1body}=-\sum_pE^{[1]}_{pp}\psi\left(\frac{1}{2}+u-p\right)+\sum_pE^{[2]}_{pp}\psi\left(\frac{1}{2}-u-p\right)\;.
\end{equation}
We have
\begin{align}
    &\sum_pE^{[1]}_{pp}\psi\left(\frac{1}{2}+u-p\right)-\sum_pE^{[2]}_{pp}\psi\left(\frac{1}{2}+u+p\right)+\rho_\text{1body}\nonumber\\
    =&-\sum_pE^{[2]}_{pp}\psi\left(\frac{1}{2}+u+p\right)+\sum_pE^{[2]}_{pp}\psi\left(\frac{1}{2}-u-p\right)\;.
\end{align}
For each $p$, write $d(p)=\psi\left(\frac{1}{2}+u+p\right)-\psi\left(\frac{1}{2}-u-p\right)$. Let us show that $d(p)=d$ is $p$-independent. To see this, take the difference
\begin{align}
    d(p+1)-d(p)=&\left(\psi\left(\frac{3}{2}+u+p\right)-\psi\left(\frac{1}{2}+u+p\right)\right)-\left(\psi\left(-\frac{1}{2}-u-p\right)-\psi\left(\frac{1}{2}-u-p\right)\right)\nonumber\\
    =&\frac{1}{\frac{1}{2}+u+p}-\frac{1}{\frac{1}{2}+u+p}=0\;.
\end{align}
Therefore, the sum of the second line in \eqref{rho2bodyint} and $\rho_\text{1body}$ is $-d\sum\limits_pE^{[2]}_{pp}=-d\,j^{[2]}_0=0$. As a result,
\begin{align}
    \rho=&-\oint\frac{\d X}{2\pi\ii}\int_0^\infty\d s\,\frac{\ee^{-su}}{4\sinh^2(s/2)}\left(:\ee^{-\Xi_s(X)}:-1+s\upphi\right)\nonumber\\
    =&-\oint\frac{\d X}{2\pi\ii}\int_0^\infty\d s\,\frac{\ee^{-su}}{4\sinh^2(s/2)}\left(:\ee^{-\left(\chi^{[1]}-\chi^{[2]}\right)\left(X+\frac{s}{2}\right)+\left(\chi^{[1]}-\chi^{[2]}\right)\left(X-\frac{s}{2}\right)}:-1+s\partial\left(\chi^{[1]}-\chi^{[2]}\right)(X)\right)\;.
\end{align}

We may now compare this with the result in \cite{Litvinov:2020zeq}. At large $u$, the integral may be performed by expanding the expression around $s=0$. In particular,
\begin{equation}
    :\ee^{-\Xi_s(X)}:-1+s\upphi=\frac{s^2}{2}:\upphi^2:-\frac{s^3}{6}:\upphi^3:-\frac{s^3}{24}\upphi''+O\left(s^4\right)\;.
\end{equation}
Integrating against $\ee^{-su}$, we get
\begin{equation}
    \rho=-\frac{1}{2u}\oint\frac{\d X}{2\pi\ii}:\upphi^2:+\frac{1}{6u^2}\oint\frac{\d X}{2\pi\ii}:\upphi^3:+O\left(u^{-3}\right)\;.
\end{equation}
As $R=1+\beta\rho+\dots$, we have
\begin{equation}
    \log R=\beta\rho+\dots=-\frac{\beta}{2u}\oint\frac{\d X}{2\pi\ii}:\upphi^2:+\frac{\beta}{6u^2}\oint\frac{\d X}{2\pi\ii}:\upphi^3:+O\left(u^{-3}\right)\;.
\end{equation}
This agrees with \cite[(2.14)]{Litvinov:2020zeq} up to a change of variables\footnote{There is a term $2u\log u$ in \cite{Litvinov:2020zeq}. This is because it is not normalised as $R_\text{vac}=1$.}.

For reference, let us also write the actions of the $R$-matrix on the states of the Fock spaces at low levels. We have
\begin{subequations}
    \begin{align}
        &R\upphi_{-1}|\varnothing,\varnothing\rangle_{u_1,u_2}=\frac{u-\beta}{u+\beta}\upphi_{-1}|\varnothing,\varnothing\rangle_{u_1,u_2}\;,\\
        &R\upphi_{-2}|\varnothing,\varnothing\rangle_{u_1,u_2}=\frac{\left(u^3-\left(1+3\beta^2\right)u+\beta\left(1-2\beta^2\right)\right)\upphi_{-2}+2\beta u\upphi_{-1}^2}{(u+\beta)((u+\beta)(u+2\beta)-1)}|\varnothing,\varnothing\rangle_{u_1,u_2}\;,\\
        &R\upphi_{-1}^2|\varnothing,\varnothing\rangle_{u_1,u_2}=\frac{4\beta u\upphi_{-2}+\left(u^3-\left(1+3\beta^2\right)u-\beta\left(1-2\beta^2\right)\right)\upphi_{-1}^2}{(u+\beta)((u+\beta)(u+2\beta)-1)}|\varnothing,\varnothing\rangle_{u_1,u_2}\;.
    \end{align}
\end{subequations}
As we have verified that this gives the MO $R$-matrix and it satisfies the $R\mathcal{L}\mathcal{L}$ relation at generic $u$, it would naturally satisfy the Yang--Baxter equation (see \cref{fig:RLL_YBE}(b)).

\section{Generalisations to \texorpdfstring{$\mathfrak{gl}_K$}{gl(K)}}\label{glK}
The discussions above for the case of $\mathfrak{gl}_1$ naturally generalise to $\mathfrak{gl}_K$ with only some minor modifications. In this case, the gauge field $A$ is valued in $\mathcal{O}(\mathbb{R}_t\times\mathbb{C}_P\times \mathbb{C}_X^{\times})\otimes\mathfrak{gl}_K$ (where $\mathcal{O}$ denotes the holomorphic functions), and the action is understood to include a trace over $\mathfrak{gl}_K$. Given two $\mathfrak{gl}_K$-valued functions $f\otimes M$ and $g\otimes N$, their bracket with respect to the Moyal product $\star$ is given by 
\begin{equation}
    [fM,gN]_{\star} = (f\star g)MN-(g\star f)NM\;.
\end{equation}
Compared to the $\mathfrak{gl}_1$ case, one main difference is the existence of the $\kappa^0$-order term $fg[M,N]$, which gives the 3-point vertex in the ordinary non-abelian CS theory.

\paragraph{Degrees of freedom on the M5-brane} The dofs on a single M5-brane are now given by $K$ complex fermions $\{\Psi_x|x=1,...,K\}$ valued in the fundamental representation of $\mathfrak{gl}_K$. Let us denote their modes by $\{a_{p,x}\}$, where $p\in\mathbb{Z}+1/2$ is the momentum along $S^1$ and $x=1,\dots,K$. We shall still denote the Fock space by $\mathcal{F}$, and
\begin{equation}
    E_{qp}(M):= :a_{q}^{\dagger}Ma_{p}:\;,\quad J_{n}(M):= \sum_p E_{p+n,p}(M)\;,\quad\langle M,N\rangle= \tr (MN)\;.
\end{equation}
We will see later from the tree-level anomaly cancellations that $J_{n}(M)$ generate $\widehat{\mathfrak{gl}}_K$ at level 1.

Here, $a_p=(a_{p,1},\dots,a_{p,K})^{\mathsf T}$ can be regarded as a column vector, and $M\in\mathfrak{gl}_K$ is in the fundamental representation. Therefore, $E_{qp}(M)=\sum\limits_{x,y}M_{xy}:a_{q,x}^{\dagger}a_{p,y}:$ is linear in $M$, and we have the bilinear $:a_{q,x}^{\dagger}a_{p,y}:\,=E_{qp}(\mathsf{E}_{xy})$, where $\mathsf{E}_{xy}$ is the matrix unit with 1 at the entry $(x,y)$ and 0 otherwise. In this notation, the commutator of the fermion bilinears takes the same form as in the $\mathfrak{gl}_1$ case, but with matrices inserted:
\begin{equation}
    [E_{qp}(M),E_{q'p'}(N)] = \delta_{pq'}E_{qp'}(MN)-\delta_{qp'}E_{q'p}(NM)+\delta_{pq'}\delta_{qp'}(\theta(q)-\theta(p))\tr(MN)\;.
\end{equation}

\paragraph{The background field of the M5-brane} Again, we have the back reaction from the M5-brane. The background gauge field of a horizontal M5-brane at $P=P_0$ in the $\mathfrak{gl}_K$ case was worked out in \cite[Section 11.8]{Costello:2016nkh}:
\begin{equation}
    A^{(0)}_{\mathfrak{gl}_K} = 1_K \cdot \d \xi\;,
\end{equation}
where $\xi$ is as defined in \eqref{background_field_u1}.

\subsection{Tree-Level Anomaly Cancellations}\label{treelevelglK}
The anomaly cancellation condition in the $\mathfrak{gl}_K$ case will have the same form as that of \eqref{charge_anomaly_cancellation}:
\begin{tcolorbox}
    \begin{equation}
    [Q(c_1),Q(c_2)] = Q([c_1,c_2]_\star) +Z_{\mathfrak{gl}_K}(c_1,c_2)\;.\label{glK_charge_anomaly_cancel}
\end{equation}
\end{tcolorbox}
In what follows, we shall explain why this holds and work out the explicit form of $Z_{\mathfrak{gl}_K}$.

The two diagrams \cref{fig:tree_level_anomaly_cancellation}(a) and \cref{fig:tree_level_anomaly_cancellation}(b) keep the same form. To see this, we note that the derivations of \eqref{tree_diagrams_expression_a} and \eqref{tree_diagrams_expression_b} only use the following facts:
\begin{enumerate}
    \item The bracket $[\text{-},\text{-}]_{\star}$ satisfies the Jacobi identity.
    \item The pairing $\langle\text{-},\text{-}\rangle$ is symmetric and invariant: $\langle x,y\rangle=\langle y,x\rangle$, and $\langle[x,y]_\star ,z\rangle=\langle x,[y,z]_{\star}\rangle$.
    \item The bulk propagator is defined as the inverse of the kinetic term $\langle A,\d A\rangle$.
    \item The gauge coupling and the charge $Q(c)$ are linear in $A$, $c$ and are holomorphic in the currents on the M5-brane.
\end{enumerate}
Clearly, it did not use any special property of $\mathfrak{gl}_1$, and hence, we conclude that the commutator terms have the same form as in the $\mathfrak{gl}_1$ case. For the anomaly from \cref{fig:tree_level_anomaly_cancellation}(c), a similar computation shows that
\begin{equation}
  Z_{\mathfrak{gl}_K}(c_1,c_2) = -\frac{\ii}{2\pi}\oint\d X\,\sum_{n\geq0}\frac{\kappa^{2n}}{4^n(2n+1)!}\partial_P^{2n}\tr\left(\left(\partial_X^{2n+1}c_1\right)\,c_2\right)\;.
\end{equation}
With this expression of $Z_{\mathfrak{gl}_K}$, the anomaly cancellation condition \eqref{glK_charge_anomaly_cancel} is solved by
\begin{equation}\label{glK_charge_full}
    Q\left((P-P_0)^m\ee^{nX}\otimes M\right)=\sum_p \left(\kappa\left(p+\frac{n}{2}\right)\right)^m\,E_{p+n,p}(M)+\delta_{n,0}\kappa^m\zeta\left(-m,\frac{1}{2}\right)\tr M\;,
\end{equation}
for arbitrary $c_1$ and $c_2$.

\paragraph{The diagonal part} To see this is the expression for $Q$, let us first consider the situation where the $\mathfrak{gl}_K$ parts of $c_1$ and $c_2$ are diagonal so that they simply give $K$ copies of $\mathfrak{gl}_1$. Then \eqref{glK_charge_anomaly_cancel} yields
\begin{equation}
    [Q(f\otimes \mathsf{E}_{xx}),Q(g\otimes\mathsf{E}_{yy})]=\delta_{xy}(Q([f,g]_{\star}\otimes\mathsf{E}_{xx})+Z(f,g))\;.
\end{equation}
Therefore, following exactly the same arguments as in \eqref{charge_anomaly_cancellation}, we have \eqref{glK_charge_anomaly_cancel} being solved by
\begin{equation}
    Q\left((P-P_0)^m\ee^{nX}\otimes\mathsf{E}_{xx}\right)=\sum_p \left(\kappa\left(p+\frac{n}{2}\right)\right)^m\,E_{p+n,p}(\mathsf{E}_{xx})+\delta_{n,0}\kappa^m\zeta\left(-m,\frac{1}{2}\right)\;.\label{glK_charge1}
\end{equation}

\paragraph{The non-diagonal part} The non-diagonal part can be worked out by a global rotation of the colour factors. Take the constant parameter $1\otimes L$. By \eqref{glK_charge_anomaly_cancel}, we have
\begin{equation}
    [Q(1\otimes L),Q(\xi\otimes M)] = Q(\xi \otimes [L,M])\;.
\end{equation}
Therefore, the charge $Q(\xi\otimes M)$ transforms in the adjoint representation under the action of $Q(1\otimes L)$. Now, take $x\neq y$, $L=\mathsf{E}_{xy}$, and $M=\mathsf{E}_{yy}$. By $[\mathsf{E}_{xy},\mathsf{E}_{yy}]=\mathsf{E}_{xy}$, we get
\begin{align}
    Q\left((P-P_0)^m\ee^{nX}\otimes\mathsf{E}_{xy}\right)=& \left[\sum_q E_{qq}(\mathsf{E}_{xy}),Q\left((P-P_0)^m\ee^{nX}\otimes\mathsf{E}_{yy}\right)\right]\nonumber\\
    =&\sum_p \left(\kappa\left(p+\frac{n}{2}\right)\right)^m\,E_{p+n,p}(\mathsf{E}_{xy})\;.\label{glK_charge2}
\end{align}
Combining \eqref{glK_charge1} and \eqref{glK_charge2}, we obtain \eqref{glK_charge_full}.

In the $\mathfrak{gl}_K$ case, the algebra on the M5-brane is expected to be the matrix extended version of the $\mathcal{W}_{1+\infty}$ algebra. The generators can now be written as
\begin{equation}
    W^{(m+1)}_{r,x,y}=-\frac{1}{\kappa}\sum_{p\in\mathbb{Z}+\frac{1}{2}} E_{(p+r)y,\,px}\left(\kappa\left(p+\frac{r}{2}\right)\right)^m-\delta_{r,0}\delta_{xy}\kappa^{m-1}\zeta\left(-m,\frac{1}{2}\right)\;,
\end{equation}
and
\begin{equation}
    Q\left((P-P_0)^m\ee^{rX}\otimes M\right)=-\kappa\tr\left(M\,W^{(m+1)}_r\right)\;.
\end{equation}
In other words, for a brane at position $P$ and any polynomial $f(P)$, we have
\begin{equation}
    Q\left(f(P)\ee^{mX}\otimes M\right)=\sum_{p\in\mathbb{Z}+\frac{1}{2}}f\left(P+\kappa\left(p+\frac{m}{2}\right)\right)E_{p+m,p}(M)+\delta_{m,0}\tr(M)\sum_{k\geq0}\frac{f^{(k)}(P)}{k!}\kappa^k\zeta\left(-k,\frac{1}{2}\right)\;.
\end{equation}
At the tree level, the generators satisfy the commutation relation:
\begin{align}
    \left[W^{(a+1)}_{m,x_1,y_1},\,W^{(b+1)}_{n,x_2,y_2}\right]=&-\frac{\delta_{x_1y_2}}{\kappa}\left(\left(P+\frac{\kappa n}{2}\right)^a\left(P-\frac{\kappa m}{2}\right)^b\right)_{P^l\to W^{(l+1)}_{m+n,x_2,y_1}}\nonumber\\
    &+\frac{\delta_{y_1x_2}}{\kappa}\left(\left(P+\frac{\kappa m}{2}\right)^b\left(P-\frac{\kappa n}{2}\right)^a\right)_{P^l\to W^{(l+1)}_{m+n,x_1,y_2}}\nonumber\\
    &+\delta_{x_1y_2}\delta_{y_1x_2}\delta_{m+n,0}\frac{1+(-1)^{a+b}}{2}\frac{\kappa^{a+b-2}m^{a+b+1}}{2^{a+b}(a+b+1)}\;.
\end{align}

\subsection{The Maulik--Okounkov \texorpdfstring{$R$-Matrix}{R-Matrix}}\label{RmatglK}
The MO $R$-matrix can again be computed by the same M5-M5 crossing. After taking the colour factors into consideration, we have
\begin{tcolorbox}
    \begin{equation}
        R(u) = 1 + \mathrm{sgn}(\lambda)\,\beta\,\rho^{(K)}(u) + O\left(\varepsilon_1^2\right)\;,\quad\beta=\frac{\varepsilon_1}{\kappa}\,,\quad u=u_1-u_2\;,\quad\kappa=\sqrt{-\varepsilon_2\varepsilon_3}\;,
    \end{equation}
\end{tcolorbox}
where
\begin{tcolorbox}
    \begin{align}
        \rho^{(K)}=&\sum_{q_1-p_1+q_2-p_2=0}\frac{E^{[1]}_{q_1p_1}\cdot E^{[2]}_{q_2p_2}}{u-\frac{p_1+q_1}{2}+\frac{p_2+q_2}{2}}\nonumber\\
        &-\sum_{p}E^{[1]}_{pp}(1_K)\psi\left(\frac{1}{2}+u-p\right)+\sum_{p}E^{[2]}_{pp}(1_K)\psi\left(\frac{1}{2}-u-p\right)\;.
    \end{align}
\end{tcolorbox}
Here, $E^{[1]}_{q_1p_1}\cdot E^{[2]}_{q_2p_2}:=\sum\limits_{x,y}E^{[1]}_{q_1p_1}(\mathsf{E}_{xy})E^{[2]}_{q_2p_2}(\mathsf{E}_{yx})$ denotes the contraction with $\Omega=\sum\limits_{x,y}\mathsf{E}_{xy}\otimes\mathsf{E}_{yx}$, the inverse of the trace pairing, i.e., the colour factor of the bulk propagator.

\paragraph{Integrable lattice models from intersecting M5-branes} In the $\mathfrak{gl}_K$ case, the corresponding integrable lattice model is the quantum spin ILW model. See, for example, \cite{Alfimov:2014qua,Bonelli:2015kpa}. In the limit $\mathtt{q}\rightarrow0$, that is, $\mathrm{Re}\,\sigma\rightarrow-\infty$, this becomes the quantum spin Benjamin--Ono model.

\paragraph{A bosonised form} That $\rho^{(K)}$ satisfies the classical YBE may be checked in a similar manner as the $\mathfrak{gl}_1$ case. Moreover, we may likewise write the MO $R$-matrix in a bosonised form. Recall that
\begin{equation}
    \Psi_x(X)=\sum_{p\in\mathbb{Z}+\frac{1}{2}}a_{p,x}\ee^{pX}\;,\quad\Psi^{\dagger}_x(X)=\sum_{q\in\mathbb{Z}+\frac{1}{2}}a_{q,x}^{\dagger}\ee^{-qX}\;,\quad j^{[i]}_x(X)=:\Psi^{[i]\dagger}_x(X)\Psi^{[i]}_x(X):\;,
\end{equation}
where $\Psi^{[i]\dagger}_x(X)=:\ee^{\chi^{[i]}_x(X)}:$, $\Psi^{[i]}_x(X)=:\ee^{-\chi^{[i]}_x(X)}:$, and $j^{[i]}_x(X)=\partial\chi^{[i]}_x(X)$, for the free bosons $\chi^{[i]}_x$. Write $\chi_x=\chi^{[1]}_x-\chi^{[2]}_x$, $\upphi_x=\partial\chi_x=j^{[1]}_x-j^{[2]}_x$, and $\Phi^{xy}_s(X)=\chi_x(X+s/2)-\chi_y(X-s/2)$. Then analogous to the $\mathfrak{gl}_1$ case, we have
\begin{align}
    \rho^{(K)}=&-\oint\frac{\d X}{2\pi\ii}\int_0^\infty\d s\,\frac{\ee^{-su}}{4\sinh^2(s/2)}\left(\sum_{x=1}^K\left(:\ee^{-\Phi^{xx}_s(X)}:-1+s\upphi_x(X)\right)+4\sinh^2(s/2)\sum_{x\neq y}:\ee^{-\Phi^{xy}_s(X)}:\right)\nonumber\\
    =&-\oint\frac{\d X}{2\pi\ii}\int_0^\infty\d s\,\frac{\ee^{-su}}{4\sinh^2(s/2)}\left(\sum_{x=1}^K\left(:\ee^{-\chi_x(X+s/2)+\chi_x(X-s/2)}:-1+s\partial\chi_x(X)\right)\right.\nonumber\\
    &\left.+4\sinh^2(s/2)\sum_{x\neq y}:\ee^{-\chi_y(X+s/2)+\chi_x(X-s/2)}:\right)\;.
\end{align}

At large $u$, the expression reads
\begin{align}
    \rho^{(K)}=&-\frac{1}{u}\oint\frac{\d X}{2\pi\ii}\left(\frac{1}{2}\sum_x:\upphi_x^2:+\sum_{x\neq y}:\ee^{\chi_x-\chi_y}:\right)\nonumber\\
    &+\frac{1}{u^2}\oint\frac{\d X}{2\pi\ii}\left(\frac{1}{6}\sum_x:\upphi_x^3:+\frac{1}{2}\sum_{x\neq y}:(\upphi_x+\upphi_y)\ee^{\chi_x-\chi_y}:\right)+O\left(u^{-3}\right)\;.
\end{align}
For $K=2$, this agrees with \cite{Chistyakova:2021yyd} up to a change of variables.

\section{Trigonometric and Elliptic Cases}\label{sec:trig_ell}
In this section, we shall generalise the (leading order) MO $R$-matrix to the trigonometric and elliptic cases. We need to consider the 5d CS theory defined on $\mathbb{R}_t\times C_P\times \mathbb{C}_{X}^{\times}$, with $C_P\in \{ \mathbb{C},\mathbb{C}^{\times},E_{\tau}\}$ for the rational, trigonometric, and elliptic cases respectively. As we will see, one novel feature is that we have the slope in the trigonometric case and the dynamical parameter in the elliptic case. As before, let us first explain the $\mathfrak{gl}_1$ case and then discuss the generalisation to the $\mathfrak{gl}_K$ case.

\subsection{Boundary Conditions and Propagators}\label{bdrycond}
To perform the perturbation theory around a classical solution in any QFT, it is necessary to specify an appropriate boundary condition and find the inverse of the kinetic operator\footnote{This propagator exists and is unique if and only if the linearised complex (in the sense of the BV formalism) of the equation has a trivial cohomology.}. In our previous discussions, we dismissed this issue and directly gave the propagator for the 5d CS theory on $M=\mathbb{R}_t\times\mathbb{C}_{P}\times\mathbb{C}_X^{\times}$. Here, we shall look into this issue in a more general setting:
\begin{equation}
    M_{\Lambda} = \mathbb{R}_t\times C_{\Lambda}\;,\quad C_{\Lambda} = \left(C_P\times\mathbb{C}^\times_X\right)/\Lambda\;,
\end{equation}
where $\Lambda\subset\mathbb{C}_{P,X}^2$ is a discrete subgroup defined as
\begin{equation}\label{lattice_action_def_Lambda}
    \begin{gathered}
        \Lambda:=\mathbb{Z}\Lambda_0\oplus\bigoplus_{j=1}^r\mathbb{Z}\Lambda_j\;,\\
        \Lambda_0:(P,X)\mapsto(P,X+2\pi\ii)\;,\quad\Lambda_j:(P,X)\mapsto\left(P+\omega_j,X+2\pi\ii\theta_j\right)\;,\quad j=1,\dots,r\;.
    \end{gathered}
\end{equation}
Here, $\Lambda_0$ corresponds to the standard periodicity on $\mathbb{C}_{X}^{\times}$, and $\Lambda_j$ correspond to going around geometric cycles on the spectral curve $C_P$ while twisting $\mathbb{C}_{X}^{\times}$ by $2\pi\ii\theta_j$. The angles $\theta_j$ are therefore parameters of a geometric twist. We shall mainly consider the following three situations:
\begin{enumerate}[label=(\alph*)]
    \item $r=0$: $\Lambda=\mathbb{Z}\Lambda_0$;
    \item $r=1$: $\Lambda=\mathbb{Z}\Lambda_0\oplus\mathbb{Z}(\omega,2\pi\ii \theta)$;
    \item $r=2:$ $\Lambda=\mathbb{Z}\Lambda_0\oplus\mathbb{Z}(\omega_1,2\pi\ii\theta_1)\oplus\mathbb{Z}(\omega_2,2\pi\ii\theta_2)$. 
\end{enumerate}
In the case of $r=2$, we shall also define $\tau:=\omega_2/\omega_1$ and $z_{\theta}:=\theta_2-\tau\theta_1$. Note that when $\theta_j=0$, these three situations are exactly $\mathbb{R}_t\times C_P\times\mathbb{C}_{X}^{\times}$ with $C_P=\mathbb{C},\mathbb{C}^{\times},E_{\tau}$ respectively. In this section, we shall treat the geometric twists as given a priori. We will provide a physical explanation in the framework of M-theory in \cref{sec:unification}.

\paragraph{The decaying boundary condition} Note that $M_{\Lambda}\cong\mathbb{R}^n\times T^m$ with $(n,m)=(4-r,r+1)$. In this paper, we always pick the decaying boundary condition:
\begin{tcolorbox}
    All the fields and the gauge transformation vanish at the infinity of $\mathbb{R}^n$.
\end{tcolorbox}
This is a natural boundary condition in a non-compact space. In this situation, the propagator can always be uniquely solved. However, the zero modes on $T^m$ still have a remarkable feature. Suppose that we decompose the Laplacian into $\Delta = \Delta_{T^m}+\Delta_{\mathbb{R}^n}$, then the modes with non-zero $\Delta_{T^m}$ eigenvalues would decay exponentially in $\mathbb{R}^n$, while those with zero eigenvalues would only power-law decay (since $n\geq2$)\footnote{There is a possible exception if we compactify the $\mathbb{R}_t$-direction to make connection to the lattice integrable systems or the Bethe/gauge correspondence. We leave this issue for future explorations.} and become long-range. This only happens at some special values of the twist parameters. As we shall see later, it would have significant effect on the qualitative behaviour of the M5-M5 interaction.

Now, let us work out the details. The propagator of the 5d CS theory on $M_{\Lambda}$ is specified by the equation
\begin{equation}
    \frac{1}{\hbar}\d P\wedge \d X\wedge \d \mathcal{P} = \delta^{(5)}_{\Lambda}\;,
\end{equation}
where $\delta_{\Lambda}^{(5)}$ is the $\delta$ 5-form on $M_{\Lambda}$. In components,
\begin{equation}
    \mathcal{P}=\mathcal{P}_{\overline{P}\overline{X}}\d\overline{P}\wedge\d\overline{X}+\mathcal{P}_{\overline{X}t}\d\overline{X}\wedge\d t+\mathcal{P}_{t\overline{P}}\d t\wedge\d\overline{P}\;.
\end{equation}
By $\d P\wedge \d X\wedge \d t\wedge \d \overline{P} \wedge  \d \overline{X}=4\d t\d^2P_{\mathbb{R}}\d^2X_{\mathbb{R}}$, the equation becomes
\begin{equation}
    \partial_t\mathcal{P}_{\overline{P}\overline{X}}+\partial_{\overline{P}}\mathcal{P}_{\overline{X}t}+\partial_{\overline{X}}\mathcal{P}_{t\overline{P}}=\frac{\hbar}{4}\delta_\Lambda\;,
\end{equation}
where $\delta_\Lambda$ is the $\delta$-function normalised with respect to $\d t\d^2P_{\mathbb{R}}\d^2X_{\mathbb{R}}$.

\begin{figure}
    \centering
    \includegraphics[width=\linewidth]{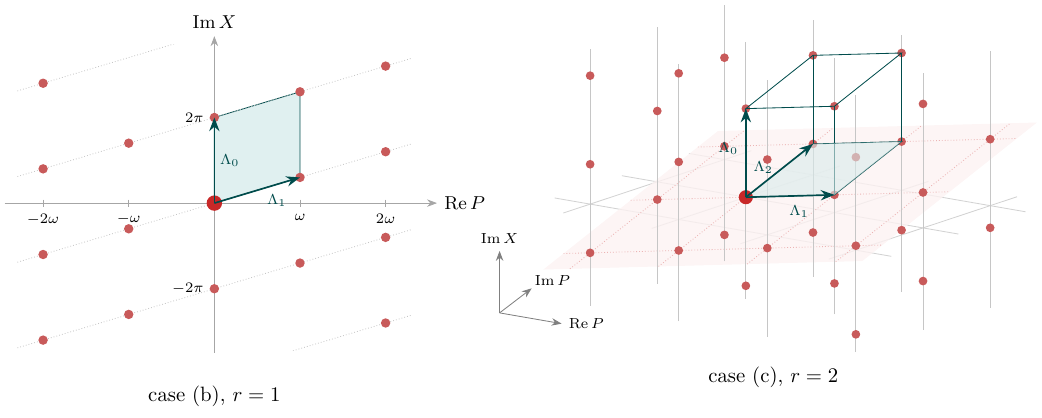}
    \caption{Here, the large point is the origin, and the small points are its images under $\Lambda$. Left: The trigonometric case in the $(\text{Re}P,\text{Im}X)$-plane. The twist shifts the image at $P+m\omega$ by $2\pi m\theta$ in the direction of $\text{Im}X$, so the lattice is sheared. The shaded region is a fundamental domain. Right: The elliptic case with $\text{Im}X$ drawn vertically over the $P$-plane. The images with the same $k$ lie on a tilted plane which is red and shaded, and the box is a fundamental domain.}
    \label{fig:Image_sum_propagator}
\end{figure}

In the Lorenz gauge \eqref{eqn:Lorenz_gauge}, the above equation can be simplified to
\begin{equation}
    \mathcal{P}_{\overline{P}\overline{X}}=-\frac{\hbar}{4}\partial_t\mathcal{G}\;,\quad\mathcal{P}_{\overline{X}t}=-\hbar\partial_P\mathcal{G}\;,\quad\mathcal{P}_{t\overline{P}}=-\hbar\partial_X\mathcal{G}\;,\quad-\Delta\mathcal{G}=\delta_\Lambda\;.
\end{equation}
Here, $\Delta=\partial_t^2+4\partial_{P}\partial_{\overline{P}}+ 4\partial_X \partial_{\overline{X}}$ is the Laplacian, which has no zero modes in the non-compact space with the decaying boundary condition. In the flat space, we have
\begin{equation}
    \mathcal{G}(v)=\frac{1}{8\pi^2|v|^3}\;.
\end{equation}
The solution is given by \eqref{P0}:
\begin{equation}
    \mathcal{P}_{0}=\frac{3\hbar}{16\pi^2}\frac{\frac{1}{2}t\d\overline{P}\wedge\d\overline{X}+\overline{P}\d\overline{X}\wedge\d t-\overline{X}\d\overline{P}\wedge \d t}{(t^2+|P|^2+|X|^2)^{5/2}}\;,
\end{equation}
and the full propagator is given by
\begin{equation}\label{propogator_on_Lambda}
    \mathcal{P}_{\Lambda}(v) = \sum_{\gamma \in \Lambda}\mathcal{P}_{0}(v+\gamma) = \sum_{k\in \mathbb{Z}}\sum_{m\in \mathbb{Z}^r}\mathcal{P}_{0}(t,P+m\cdot\omega ,X+2\pi\ii (k+m\cdot\theta))\;,
\end{equation}
where $\omega$ (resp.~$\theta$) denotes the vector of $\omega_j$ (resp.~$\theta_j$). An illustration of the lattice $\Lambda$ can be found in \cref{fig:Image_sum_propagator}.

\subsection{Integrated Propagators}\label{sec:integrated_propagators}
We would like to compute the MO $R$-matrix in the trigonometric and elliptic cases. For this, we only need to determine the following family of integrated propagators:
\begin{equation}
    \mathcal{K}_n(P):=\frac{4\pi}{\hbar}\int\d t\,\d^2X_{\mathbb{R}}\,\ee^{nX}\mathcal{P}_{\overline{X}t}(t,P,X)\;,\quad n\in\mathbb{Z}\;.
\end{equation}
Then
\begin{equation}
    \rho=-\kappa\sum_n\sum_{q_2-p_2=p_1-q_1=n}\mathcal{K}_n\left(P_{12}+\kappa\left(\frac{q_1+p_1}{2}-\frac{q_2+p_2}{2}\right)\right)E^{[1]}_{q_1p_1}E^{[2]}_{q_2p_2}-\sum_pF_1(p)E^{[1]}_{pp}+\sum_pF_2(p)E^{[2]}_{pp}\;,
\end{equation}
where\footnote{The sums in $F_i(p)$ would diverge in general. In these sums, we shall cut them off at a $p$-independent point of the $P$-plane. In $F_1$ (resp.~$F_2$) we keep only the terms whose argument is $P_{12}-\kappa m$ (resp.~$P_{12}+\kappa m$) with $m\leq M$, i.e., $j\leq M+p-\frac{1}{2}$, where the cutoff $M$ does not depend on $p$. The divergent part is then $\kappa\sum\limits_{m=1}^{M}\mathcal{K}_0(P_{12}-\kappa m)$ (resp.~$-\kappa\sum\limits_{m=1}^{M}\mathcal{K}_0(P_{12}+\kappa m)$), which does not depend on $p$. Notice that $F_i(p)$ would only appear in $\sum\limits_pF_i(p)E^{[i]}_{pp}$. Therefore, this divergent $p$-independent part multiplies $\sum\limits_pE^{[i]}_{pp}=j^{[i]}_0$, which acts trivially on the charge-zero sector. As a result, $\rho$ is well-defined.}
\begin{equation}
    F_1(p)=\kappa\sum_{j\geq0}\mathcal{K}_0\left(P_{12}+\kappa\left(p-j-\frac{1}{2}\right)\right)\;,\quad F_2(p)=-\kappa\sum_{j\geq0}\mathcal{K}_0\left(P_{12}-\kappa\left(p-j-\frac{1}{2}\right)\right)\;.
\end{equation}
Recall that the spectral parameters are related to the positions of the branes by $P_i=-\kappa u_i$. Note that $F_1,F_2$ can also be equivalently realised as the solution to the following difference equation (up to a constant):
\begin{equation}
    F_1(p+1)-F_1(p)=\kappa\mathcal{K}_0\left(P_{12}+\kappa\left(p+\frac{1}{2}\right)\right)\;,\quad F_2(p+1)-F_2(p)=-\kappa\mathcal{K}_0\left(P_{12}-\kappa\left(p+\frac{1}{2}\right)\right)\;.
\end{equation}  

One may physically understand $\mathcal{K}_n$ as the effective $P$-plane  propagator  of the process that the two M5-branes exchange a gauge boson with $n$ units of the $X$-direction momenta. We remark that this integrated propagator has the following properties:
\begin{itemize}
    \item \textbf{Quasi-periodicity:} $\mathcal{K}_n(P+\omega_j) = \ee^{2\pi\ii n\theta_j}\mathcal{K}_n(P)$. 
    \item \textbf{Pole structure:} $\partial_{\overline{P}}\mathcal{K}_n=\pi\delta^2(P)$, where $\delta^2(P)=\delta(P_x)\delta(P_y)$ is the $\delta$-function in the real coordinates of $P=P_x+\ii P_y$. In the elliptic case on a wall $nz_\theta\in\mathbb{Z}+\tau\mathbb{Z}$, where the $k=0$ mode is absent, this is modified to $\partial_{\overline{P}}\mathcal{K}_n=\pi\left(\delta^2(P)-1/A_E\right)$ (see below).
    \item \textbf{Parity:} $\mathcal{K}_{-n}(-P) = -\mathcal{K}_n(P)$. In particular, $\mathcal{K}_0$ is an odd function. 
\end{itemize}
In principle, these functions can be determined uniquely from these properties. Here, we shall perform a direct computation for the rational and trigonometric cases and give a derivation from these properties for the elliptic case.

\paragraph{The rational case} We have already obtained the MO $R$-matrix above. The integrated propagator is simply 
\begin{equation}
    \mathcal{K}_n = \frac{1}{P}
\end{equation}
for all $n$.

\paragraph{The trigonometric case} Let us write $P=\widehat{\omega}(a+\ii b)$ with $\widehat{\omega}=\omega/|\omega|$. Here, $a\in\mathbb{R}/(|\omega|\mathbb{Z})$ is along the $S^1$-direction of the cylinder, and $b$ is along the axial direction of the cylinder. Also denote $X=s+\ii\varphi$ and $w=\ee^{2\pi\ii P/\omega}$. The 2-torus $T^2$ is then given by $\varphi\sim\varphi+2\pi$ from $\Lambda_0$ and $(a,\varphi)\sim(a+|\omega|,\varphi+2\pi\theta)$ from $\Lambda_1$.

By definition of $\mathcal{K}_n$, we have
\begin{equation}
    \mathcal{K}_n(P)=\frac{4\pi}{\hbar}\int\d t\d s\d\varphi\,\ee^{ns+\ii n\varphi}\mathcal{P}_{\overline{X}t}=-4\pi\int_{\mathbb{R}}\d t\int_{\mathbb{R}}\d s\int_0^{2\pi}\d\varphi\,\ee^{ns+\ii n\varphi}\partial_P\mathcal{G}
\end{equation}
with
\begin{equation}
    \mathcal{G}=\sum_{\gamma\in\Lambda}\mathcal{G}_0(v+\gamma)\;,\quad\mathcal{G}_0(v)=\frac{1}{8\pi^2|v|^3}\;.
\end{equation}
The integral contains $\int_0^{2\pi}\d\varphi\,\ee^{\ii n\varphi}\mathcal{G}$ which is the $n^\text{th}$ Fourier mode of $\mathcal{G}$. Therefore, let us take the Fourier expansion
\begin{equation}
    \mathcal{G} = \frac{1}{2\pi |\omega|} \sum_{n,m\in\mathbb{Z}} \ee^{-\ii n\varphi+\ii m a}G(n,m;t,b,s)\;.
\end{equation}
Since $\mathcal{G}$ is a function on $M_\Lambda$, its Fourier modes must also be invariant under the action of $\Lambda$. As $\Lambda_0$ sends $\varphi$ to $\varphi+2\pi$, the modes would pick up a factor of $\ee^{-2\pi\ii n}$. Therefore,
\begin{equation}
    n\in\mathbb{Z}\;.
\end{equation}
Likewise, as $\Lambda_1$ sends $a$ to $a+|\omega|$ together with $\varphi$ to $\varphi+2\pi\theta$, the modes would pick up a factor of $\ee^{\ii m|\omega|-2\pi\ii n\theta}$. Therefore,
\begin{equation}
    \ee^{\ii m|\omega|}\ee^{-2\pi\ii n\theta}=1\,\Rightarrow\,m|\omega|-2\pi n\theta=2\pi\ell\,\Rightarrow\,m=m_\ell:=\frac{2\pi}{|\omega|}(\ell+n\theta)\;,\quad\ell\in\mathbb{Z}\;.
\end{equation}
Then the Fourier expansion can be written as
\begin{equation}
    \mathcal{G}=\frac{1}{2\pi|\omega|}\sum_{n,\ell}\ee^{-\ii n\varphi+\ii m_{\ell}a}G(n,\ell;t,b,s)\;.
\end{equation}
Inserting this into $-\Delta\mathcal{G}=\delta^{(5)}_{\Lambda}$, we obtain $G=\ee^{-M\varrho}/(4\pi\varrho)$, where $M^2=n^2+m_{\ell}^2$ and $\varrho^2=t^2+b^2+s^2$.

Plugging this into the definition of $\mathcal{K}_n$, we get
\begin{equation}\label{t2}
    \mathcal{K}_n = -4\pi \int \d t\d s\d \varphi\, \ee^{ns+\ii n\varphi} \partial_P \mathcal{G} = -\frac{4\pi}{|\omega|}\sum_{\ell} \partial_P \left(\ee^{\ii m_{\ell}a}I_{\ell}(b)\right)\;,\quad I_{\ell}(b):= \int \d t\d s\, \ee^{ns}G(M;\varrho)\;.
\end{equation}
When $m_{\ell}\neq 0$, we have $M>|n|$. The integral of $I_{\ell}$ converges:
\begin{equation}
    I_{\ell}(b) = \frac{\ee^{-\sqrt{M^2-n^2}|b|}}{2\sqrt{M^2-n^2}} = \frac{\ee^{-|m_{\ell}||b|}}{2|m_{\ell}|}\;. 
\end{equation}
Note that $\partial_P=\overline{\widehat{\omega}}\cdot\frac{1}{2}(\partial_a-\ii\partial_b)$, we have
\begin{equation}
    \partial_{P}\left(\ee^{\ii ma} I\right) = \overline{\widehat{\omega}} \frac{\ii}{2}(m+|m|\operatorname{sgn}b)\frac{\ee^{\ii ma}\ee^{-|m||b|}}{2|m|}=\begin{cases}
        \overline{\widehat{\omega}}\frac{\ii}{2}\operatorname{sgn}(b)\,w^{\ell+n\theta}\;, & mb>0\;,\\
        0\;, & \text{otherwise}\;.
    \end{cases}
\end{equation}
Plugging this into the above expression, we obtain
\begin{equation}\label{trignometric_integrated_propogator_in_sum}
    \mathcal{K}_{n}(P) = -\operatorname{sgn}(b)\frac{2\pi\ii}{\omega} \sum_{(\ell+n\theta)\operatorname{sgn}b>0} w^{\ell+n\theta}\;.
\end{equation}

Note that when $n\theta\notin\mathbb{Z}$, we have $m_{\ell}\neq0$ for all $\ell$, and the two series for different signs of $b$ give the same function:
\begin{equation}\label{trignometric_integrated_kernel}
    \mathcal{K}_n(P) = \frac{2\pi\ii}{\omega} \frac{w^{n\theta- \lfloor n\theta \rfloor}}{w-1}\;,\quad n\theta\notin\mathbb{Z}\;.
\end{equation}
On the other hand, if $n\theta\in\mathbb{Z}$, there is one mode $\ell =-n\theta$ with $m_{\ell} =0$, which makes $M=|n|$ and the integral diverges. To regularise this, we take the limit $m_{\ell}\to0$ so that the integral becomes
\begin{equation}
   \int\d t\d s\,\ee^{ns}\frac{\ee^{-\sqrt{n^2+m_{\ell}^2}\sqrt{t^2+b^2+s^2}}}{4\pi\sqrt{t^2+b^2+s^2}}=\frac{1}{2|m_{\ell}|}-\frac{|b|}{2}+O(m_{\ell})\;.
\end{equation}
The first divergent term does not matter since this integral only enters $\mathcal{K}_n$ through its $P$-derivative. Plugging this back and summing over the other modes, we obtain
\begin{equation}
    \mathcal{K}_n(P) = -\frac{\ii\pi}{\omega}\frac{1+w}{1-w} = \frac{\pi}{\omega} \cot \frac{\pi P}{\omega}\;,\quad n\theta\in\mathbb{Z}\;.
\end{equation}
Importantly, $\mathcal{K}_n$ depends on $\theta$ only through $n\theta-\lfloor n\theta\rfloor$. Its value would jump by $\frac{2\pi\ii}{\omega}$ when $\theta$ crosses a rational point:
\begin{subequations}
    \begin{align}
        &\mathcal{K}_n\rightarrow\frac{2\pi\ii}{\omega}\frac{w}{w-1}\;,\quad n\theta\to k^-\;,\\
        &\mathcal{K}_n\rightarrow\frac{2\pi\ii}{\omega}\frac{1}{w-1}\;,\quad n\theta\to k^+\;,
    \end{align}
\end{subequations}
for $k\in\mathbb{Z}$. For a fixed $n$, between two rational points, it depends on $\theta$ only through the factor $w^{n\theta}$:
\begin{equation}
    \mathcal{K}_n=\frac{2\pi\ii}{\omega}\frac{w^{n\theta-k}}{w-1}=w^{n\theta}\frac{2\pi\ii}{\omega}\frac{w^{-k}}{w-1}\;.
\end{equation}

\paragraph{The elliptic case} Let 
\begin{equation}
    g_n(P):= \int\d t\d ^2X_{\mathbb{R}}\,\ee^{nX}\mathcal{G}(t,P,X)\;.
\end{equation}
Then $\mathcal{K}_n = -4\pi\partial_Pg_n$. Recall that $\Delta=\partial_t^2+4\partial_P\partial_{\overline{P}}+4\partial_X\partial_{\overline{X}}$. Multiply $-\Delta\mathcal{G}=\delta_\Lambda$ by $\ee^{nX}$, and integrate over $t$ and $X$. The $\partial_t^2$ term is a total derivative, and the $\partial_X\partial_{\overline{X}}$ term vanishes after integrating by parts since $\partial_{\overline{X}}\ee^{nX}=0$. We get
\begin{equation}
    -4\partial_{P}\partial_{\overline{P}}g_n=\sum_{m\in\mathbb{Z}^2}\ee^{2\pi\ii n\theta\cdot m}\delta(P-\omega\cdot m)\;.\label{t3}   
\end{equation}
Write $P=P_x+\ii P_y$. Since $-4\partial_{P}\partial_{\overline{P}}$ commutes with the translations in $P$, its eigenfunctions are plane waves $\ee^{\ii\operatorname{Re}\left(\overline{k}P\right)}$ with eigenvalues $|k|^2$, where $k=k_x+\ii k_y$ and $\operatorname{Re}\left(\overline{k}P\right)=k_xP_x+k_yP_y$.

Shifting $P$ multiplies a plane wave by a phase, that is, $\ee^{\ii\operatorname{Re}\left(\overline{k}(P+\omega_j)\right)}=\ee^{\ii\operatorname{Re}\left(\overline{k}\omega_j\right)}\ee^{\ii\operatorname{Re}\left(\overline{k}P\right)}$. It satisfies the quasi-periodicity condition $g_n(P+\omega_j) = \ee^{2\pi\ii n\theta_j}g_n(P)$ when $\ee^{\ii\operatorname{Re}\left(\overline{k}\omega_j\right)}=\ee^{2\pi\ii n\theta_j}$ for $j=1,2$. In other words,
\begin{equation}
    k\in \Lambda^*_n := \{ k\in \mathbb{C}:\,\operatorname{Re}\left(\overline{k}\omega_j\right)\in 2\pi(\mathbb{Z}+n\theta_j)\;,\ \ j=1,2\}\;.
\end{equation}
These plane waves form a complete basis as this basis contains all the quasi-periodic functions and $-4\partial_{P}\partial_{\overline{P}}$ acts diagonally on it. Likewise, the right hand side of \eqref{t3} can be expanded in the same basis. Take the fundamental domain of $E_\tau$ to contain $P=0$ in its interior. Then only the $m=0$ term would lie in this fundamental domain. The expansion of the right hand side of \eqref{t3} can be written as
\begin{equation}
    \frac{1}{A_{E}} \sum_{k\in \Lambda^*_n} \ee^{\ii\operatorname{Re} \left(\overline{k}P\right)}\;,
\end{equation}
where $A_{E}= \operatorname{Im}\left(\overline{\omega}_1\omega_2\right)$ is the area of the fundamental domain.

When $nz_{\theta}=n(\theta_2-\tau\theta_1)\notin\mathbb{Z}+\tau\mathbb{Z}$, \eqref{t3} can be directly solved by
\begin{equation}
    g_n = \frac{1}{A_E} \sum_{k\in \Lambda_n^{*}}\frac{\ee^{\ii\operatorname{Re}\left(\overline{k}P\right)}}{|k|^2}\;. 
\end{equation}
As a result,
\begin{equation}\label{elliptic_kernel_1}
    \mathcal{K}_n(P) = \frac{1}{\omega_1} \ee^{2\pi\ii n \theta_1P/\omega_1} \mathsf{F}\left(P/\omega_1,-nz_{\theta}\right)\;,
\end{equation}
where
\begin{equation}
    \mathsf{F}(x_1,x_2) = \frac{\vartheta_1'(0)\vartheta_1(x_1+x_2)}{\vartheta_1(x_1)\vartheta_1(x_2)}\;.
\end{equation}
Here, $\vartheta_1(z)=-\ii q^{1/8}y^{1/2}\prod\limits_{k=1}^\infty\left(1-q^k\right)\left(1-yq^k\right)\left(1-y^{-1}q^{k-1}\right)$ with $q=\ee^{2\pi\ii\tau}$ and $y=\ee^{2\pi\ii z}$, and $\vartheta_1'(0)=2\pi\eta(\tau)^3$ with $\eta(\tau)$ being the Dedekind $\eta$-function. This can be verified by comparing their orders and pole structures.

When $n z_{\theta}\in\mathbb{Z}+\tau\mathbb{Z}$, there is a mode with $k=0$. This term does not contribute to $\mathcal{P}_{\overline{X}t}\propto\partial_P\mathcal{G}$ since it does not depend on $P$. Therefore, $\mathcal{K}_n$ only contains the modes with $k\neq0$:
\begin{equation}
    \mathcal{K}_n=-\frac{2\pi\ii}{A_E}\sum_{k\neq0}\frac{\ee^{\ii\operatorname{Re}\left(\overline{k}P\right)}}{k}\;.
\end{equation}
The function that satisfies the quasi-periodicity and parity conditions above, together with the modified pole structure $\partial_{\overline{P}}\mathcal{K}_n=\pi\left(\delta^2(P)-1/A_E\right)$ (since the $k=0$ mode is absent), is unique, and it can be equivalently written as
\begin{equation}\label{elliptic_kernel_2}
    \mathcal{K}_n = \frac{1}{\omega_1} \mathcal{Z}(P/\omega_1)\;,
\end{equation}
where
\begin{equation}
     \mathcal{Z}(u)=\frac{\vartheta'_1(u)}{\vartheta_1(u)}+\frac{2\pi\ii\operatorname{Im}u}{\operatorname{Im}\tau}\;.
\end{equation}
Note $\mathcal{Z}(u)$ is the non-holomorphic modular completion of  $\vartheta_1'/\vartheta_1$.  In the limit $\operatorname{Im}\tau\to\infty$, the above results degenerate to the trigonometric case. Also, note that when $z_{\theta}$ approaches a wall (where $nz_\theta\in\mathbb{Z}+\tau\mathbb{Z}$) from a generic region, $\mathcal{K}_n$ will diverge due to the existence of the $k=0$ term. This is different from the trigonometric case where $\mathcal{K}_n$ on a wall is well-defined and is the average of its two sides.

One may notice that \eqref{elliptic_kernel_1} is not holomorphic in $z_{\theta}$, which will serve as the dynamical parameter in the elliptic MO $R$-matrix, due to the factor $\ee^{2\pi\ii n\theta_1P/\omega_1}$. However, we will show that the holomorphicity in $z_{\theta}$ can be recovered by a coordinate change (which is equivalent to a gauge transformation of the gauge algebra). Moreover, $\mathcal{Z}(u)$ in \eqref{elliptic_kernel_2} does not depend on $u$ and $\tau$ holomorphically, which cannot be removed by a coordinate change. As we will discuss in the next subsection, it can be cancelled in the (classical) YBE by an extra $\varepsilon_1^2$-order effect from the three-brane interaction.

\subsubsection{Partially Straightened Coordinates}\label{partiallystraightenedcoord}
In the above discussions, we have seen that a part of the coordinate twists would cause problems such as the non-holomorphicity. Here, let us fix these issues by considering the coordinate transformation
\begin{equation}
    (P,X')=(P,X-\mu P)\;,\quad\mu=\begin{cases}
    2\pi\ii\theta/\omega\;,&\text{trigonometric}\;,\\
    2\pi\ii\theta_1/\omega_1\;,&\text{elliptic}\;. 
 \end{cases}
\end{equation}
On the M5-brane, this may be understood as a gauge transformation generated by the gauge parameter $-\mu P^2/(2\kappa)$ since $\ee^{-\operatorname{ad}(\mu P^2/(2\kappa))}X=X-\mu P$. This transformation eliminates the twist $\theta$ in the trigonometric case, and only eliminates the twist $\theta_1$ in the elliptic case while leaving the twist $2\pi\ii z_{\theta}$ along $\omega_2$. In other words, we have $X'\mapsto X'$ under $\Lambda_1$. Therefore, we shall refer to this as the partially straightened coordinates. One important property of this transformation is that the charges \eqref{Q_formula} on the M5-branes transform as
\begin{equation}\label{charge_in_shear_coordinates}
    Q(f(P,X-\mu P))=\mathsf{U}_{\mu}Q(f(P,X))\mathsf{U}_{\mu}^{-1}\;,\quad\mathsf{U}_{\mu}:=\exp Q\left(-\frac{\mu P^2}{2\kappa}\right)=\exp\left(\mu P_0L_0-\frac{\mu\kappa}{2}\sum_{p}p^2E_{pp}\right)\;.
\end{equation}
for an arbitrary function $f$, where $P_0$ is the position of the M5-brane. This follows from \eqref{Q_formula} and $[\log \mathsf{U}_{\mu}, E_{p+n,p}] = -n\mu (P_0+\kappa(p+n/2))E_{p+n,p}$. For multiple M5-branes, we can take $\mathsf{U}_{\mu}=\prod\limits_i\mathsf{U}_{\mu}^{[i]}$.

With the partially straightened coordinates, using $\ee^{nX'}$ instead of $\ee^{nX}$, we have
\begin{equation}
    \widehat{\mathcal{K}}_n(P):=\ee^{-n\mu P}\mathcal{K}_n(P)\;.
\end{equation}
As a result,
\begin{equation}
    \widehat{\mathcal{K}}_n(P)=\begin{cases}
        \frac{2\pi\ii}{\omega}\frac{w^{-\lfloor n\theta \rfloor}}{w-1}\;,&n\theta\notin\mathbb{Z}\;,\text{ trigonometric}\;,\\
        \frac{1}{\omega_1}\mathsf{F}(P/\omega_1,-nz_{\theta})\;,&nz_{\theta}\notin\mathbb{Z}+\tau\mathbb{Z}\;,\text{elliptic}\;.
    \end{cases}
\end{equation}
In the trigonometric case, $\widehat{\mathcal{K}}_n$ only depends on $\theta$ through $\lfloor n\theta \rfloor$, and is hence constant in $\theta$ between any two walls. In the elliptic case, $\widehat{\mathcal{K}}_n$ is meromorphic in $z_{\theta}$. Also note that $\widehat{\mathcal{K}}_0$, which is always given by the expression on the wall, is left intact in the partially straightened coordinates in both cases. In the following discussions, we shall mostly use $\widehat{\mathcal{K}}_n$.

\subsection{The MO \texorpdfstring{$R$-Matrices}{R-Matrices} in the Trigonometric and Elliptic Cases}\label{Rmattrigell}
Let us first mention the operator algebras on the M5-branes in the trigonometric and elliptic cases. The derivation in \cref{currentalg} is completely local. Therefore, the algebra would still satisfy the same relations. Notice that we are only performing the computations to the first order in $\varepsilon_1$ here. The full algebras would be expected to be the trigonometric and elliptic versions of the $\mathcal{W}_{1+\infty}$ algebra with different relations. See, for example, \cite{Awata:1995zk,Harada:2021xnm,kojima2023quadratic,Cheewaphutthisakun:2024nls}.

Now, let us compute the MO $R$-matrices in the trigonometric and elliptic cases. The calculations are exactly the same as those in \cref{sec:exchange_diagram,One_body_term} up to a substitution of the propagator. Recall that $R = 1+\operatorname{sgn}(\lambda)\beta\rho(u)+O\left(\varepsilon_1^2\right)$ with
\begin{equation}\label{general_r_matrix}
    \rho=-\kappa\sum_n\sum_{q_2-p_2=p_1-q_1=n}\mathcal{K}_n\left(P_{12}+\kappa\left(\frac{q_1+p_1}{2}-\frac{q_2+p_2}{2}\right)\right)E^{[1]}_{q_1p_1}E^{[2]}_{q_2p_2}-\sum_pF_1(p)E^{[1]}_{pp}+\sum_pF_2(p)E^{[2]}_{pp}\;,
\end{equation}
where
\begin{equation}
    F_1(p)=\kappa\sum_{j\geq0}\mathcal{K}_0\left(P_{12}+\kappa\left(p-j-\frac{1}{2}\right)\right)\;,\quad F_2(p)=-\kappa\sum_{j\geq0}\mathcal{K}_0\left(P_{12}-\kappa\left(p-j-\frac{1}{2}\right)\right)\;.
\end{equation}
The trigonometric and elliptic cases can be obtained by simply taking the corresponding $\mathcal{K}_n$.

We remark that the 2-body part in \eqref{general_r_matrix} has a compact form that will be useful below. Let 
\begin{equation}
    \mathcal{K}(P_1,X_1;P_2,X_2):=\sum_n\mathcal{K}_n(P_1-P_2)\ee^{-nX_1}\ee^{nX_2}\;,   
\end{equation}
and let $Q^{[1]}\otimes Q^{[2]}$ apply \eqref{Q_formula} of the first brane to the dependence on $(P_1,X_1)$ and that of the second brane to the dependence on $(P_2,X_2)$. Expanding $\mathcal{K}_n(P_1-P_2)$ and applying \eqref{Q_formula} produces the following compact formula:
\begin{equation}\label{rho_compact_formula}
    \rho=-\kappa\left(:Q^{[1]}:\otimes:Q^{[2]}:\right)\mathcal{K}+\rho_\text{1body}\;,
\end{equation}
where $:Q:$ denotes \eqref{Q_formula} without the $\delta_{m,0}$ term. In the partially straightened coordinates, $\mathcal{K}=\sum\limits_n\widehat{\mathcal{K}}_n(P_1-P_2)\ee^{-nX_1'}\ee^{nX_2'}$, and the charges become $\mathsf{U}_{\mu}^{-1}Q^{[i]}\mathsf{U}_{\mu}$ by \eqref{charge_in_shear_coordinates}. Therefore, we may write
\begin{equation}
    \widehat{\rho}=\mathsf{U}_{\mu}^{-1}\rho\mathsf{U}_{\mu}\;.
\end{equation}
Since $\mathsf{U}_\mu$ is a product of operators that act on each brane separately, this conjugation does not affect classical YBE. In what follows, we will always work with $\widehat{\rho}$.

One may directly use the expression of $\widehat{\rho}$ and verify that it satisfies the classical YBE\footnote{As will be discussed in \cref{dynamical} below, in the elliptic case, there is an effect from a third brane which yields the dynamical YBE.}. We have verified this using $\texttt{Mathematica}$. The notebook can be found in the auxiliary file.

\subsubsection{Wall Crossings in the Trigonometric Case}\label{wallcrossingtrig}
Let us remark on a significant phenomenon that only appears in the trigonometric case. For simplicity, let us denote $\mathsf{U}(\theta)=\mathsf{U}_{\mu=2\pi\ii\theta/\omega}$. As a (singular) piecewise function, $\widehat{\rho}$ has the following properties:
\begin{itemize}
    \item \textbf{Quasi-periodicity:} The classical $R$-matrix $\widehat{\rho}$ is periodic up to a conjugation, i.e., $\widehat{\rho}(P_{12},\theta+1)= \mathsf{U}(1)^{-1}\widehat{\rho}(P_{12},\theta)\mathsf{U}(1)$.

    \item \textbf{Analyticity:} In $\widehat{\rho}$, the $\theta$ dependence only appears in the 2-body terms $\widehat{\mathcal{K}}_nE^{[1]}_{q_1p_1}E^{[2]}_{q_2p_2}$ with $n=p_1-q_1=q_2-p_2$, and only through $\lfloor n\theta\rfloor$. The $n^\text{th}$ term would jump when $n\theta$ crosses a wall at $n\theta\in\mathbb{Z}$ as discussed above. In the full Fock space $\mathcal{F}_1\otimes\mathcal{F}_2$, every $n$ occurs, and the walls give $\bigcup\limits_n\frac{1}{n}\mathbb{Z}=\mathbb{Q}$. Since the set of rational numbers is dense, $\widehat{\rho}(P_{12},\theta)$ is not continuous at any point as an operator over the whole Fock space.
    
    \item \textbf{Wall crossings:} If we restrict the Fock space to the subspace with the energy (i.e., the eigenvalue of $L^{[1]}_0+L^{[2]}_0$) less than or equal to $N$, then the terms with $|n|>N$ would act as zero, and only the terms with $|n|\leq N$ would survive\footnote{We will see later that this $N$ corresponds to the ADHM instanton number in the description of the stable envelope. This restriction is equivalent to considering $\bigoplus\limits_{v=0}^N\mathcal{M}(v,2)$.}. To see this, recall that $[L_0,E_{qp}] = (p-q)E_{qp}$, so the two-body term $E_{q_1p_1}^{[1]}E_{q_2p_2}^{[2]}$ would change the energy level of the two branes by
    \begin{equation}
        (\ell_1,\ell_2)\to(\ell_1+n,\ell_2-n)\;,\quad n=q_2-p_2=p_1-q_1\;.
    \end{equation}
    In other words, the two M5-branes would exchange $|n|$ units of energy. Therefore, the set of walls would be $\{\theta=\mathtt{a}/\mathtt{b}\,|\,|\mathtt{b}|\leq N\;,\;\gcd(\mathtt{a},\mathtt{b})=1\}$, and is hence finite in each period. In this case, $\widehat{\rho}$ is constant in each chamber.

    Now, given some $\theta_0=\mathtt{a}/\mathtt{b}$, consider the two limits $\theta_0^{\pm}$ approaching the wall. One can compute the difference of $\widehat{\rho}(P_{12},\theta_0^{\pm})$:
    \begin{equation}\label{tri_wall_crossing}
       \widehat{\rho}(P_{12},\theta_0^+)-\widehat{\rho}(P_{12},\theta_0^-)=\mathsf{U}(\theta_0)^{-1}\left(\sum_{0<n\in \mathtt{b}\mathbb{Z}}\frac{2\pi\ii\kappa}{\omega}\left(j^{[1]}_{-n}j^{[2]}_n-j^{[1]}_nj^{[2]}_{-n}\right)\right)\mathsf{U}(\theta_0)\;.
    \end{equation}
    Note that $j_n$ satisfies $[j_n,j_m]= n\delta_{m+n,0}$ and forms a Heisenberg algebra, and hence so do $\mathsf{U}(\theta_0)^{-1}j_n\mathsf{U}(\theta_0)$. We also remark that this difference is anti-symmetric under the exchange of its two tensor factors.
\end{itemize}

These properties have their counterparts in the K-theoretic stable envelope \cite{Okounkov:2016sya,Okounkov:2015spn,Smirnov:2016vaw}. In particular, $\theta$ here corresponds to the \textbf{slope} introduced in \cite[Section 9.1]{Okounkov:2015spn}. The stable envelope is a locally constant function of the slope and jumps across the walls \cite[Section 2.2.2]{Okounkov:2016sya}. Moreover, the conjugation by $\mathsf{U}(1)$ corresponds to the conjugation by a degree-1 line bundle as $\theta\to\theta+1$ \cite[Section 5.3.3]{Okounkov:2016sya}. The two terms in the jump \eqref{tri_wall_crossing} correspond to the first-order terms of the \textbf{wall $R$-matrices} $R^{\pm}_w$ of the two chambers \cite[Section 2.2.3 and Section 7.2.3]{Okounkov:2016sya}. Indeed, $R^{\pm}_w$ are triangular, and crossing a wall $w$ replaces $R^+_w$ by $R^-_w$. Therefore, at the first order, the jump is the difference of the two. See also \eqref{wall_factorisation} below.

\begin{figure}[htbp]
    \centering
    \includegraphics[width=5cm]{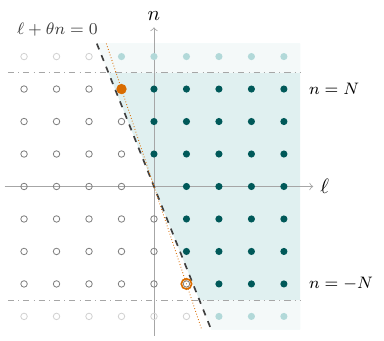}
    \caption{The term in $\widehat{\rho}_\text{2body}$ with $(\ell,n)$ would appear if and only if it lies in the half plane $\ell+\theta n>0$ (which is the shaded region). The faded rows with $|n|>N$ do not contribute. The orange points indicate how a point would be included or excluded when one rotates the line.}
    \label{fig:wall_halfplane}
\end{figure}

\paragraph{Factorisations into walls} The above properties can be seen from a simpler picture, which also reveals the factorisation property of the K-theoretic MO $R$-matrix. Recall that, for $b>0$, $\mathcal{K}_n=-\frac{2\pi\ii}{\omega}\sum\limits_{\ell+n\theta>0}w^{\ell+n\theta}$ (the case $b<0$ gives the same function). Therefore,
\begin{equation}
    \widehat{\mathcal{K}}_n=-\frac{2\pi\ii}{\omega}\sum_{\substack{\ell\in\mathbb{Z}\\\ell+n\theta>0}}w^{\ell}\;.
\end{equation}
Plug this into \eqref{rho_compact_formula} and use $w^{\ell}\ee^{-nX'_1}\ee^{nX'_2}=\left(\ee^{2\pi\ii\ell P_1/\omega}\ee^{-nX'_1}\right)\left(\ee^{-2\pi\ii\ell P_2/\omega}\ee^{nX'_2}\right)$. We have
\begin{equation}
    \widehat{\rho}=\frac{2\pi\ii\kappa}{\omega}\sum_{\substack{(\ell,n)\in\mathbb{Z}^2,n\neq0\\\ell+\theta n>0}}Q^{[1]}\left(\ee^{2\pi\ii\ell P_1/\omega}\ee^{-nX_1'}\right)Q^{[2]}\left(\ee^{-2\pi\ii\ell P_2/\omega}\ee^{nX_2'}\right)+ (\theta\text{-independent terms})\;.
\end{equation}
Therefore, the two-body terms in $\widehat{\rho}$ are labelled by the lattice points $(\ell,n)\in\mathbb{Z}^2$. A term would belong to the sum if and only if its $(\ell,n)$ lies in the half plane $\ell+\theta n>0$. This is illustrated in \cref{fig:wall_halfplane}. When $\theta$ changes, the line $\ell+\theta n=0$ would rotate, and $\widehat{\rho}$ would change only when the line passes the lattice points, i.e., when $\theta$ is rational. This explains its piecewise constant property and the wall crossing phenomenon.

\begin{figure}[htbp]
    \centering
    \includegraphics[width=\linewidth]{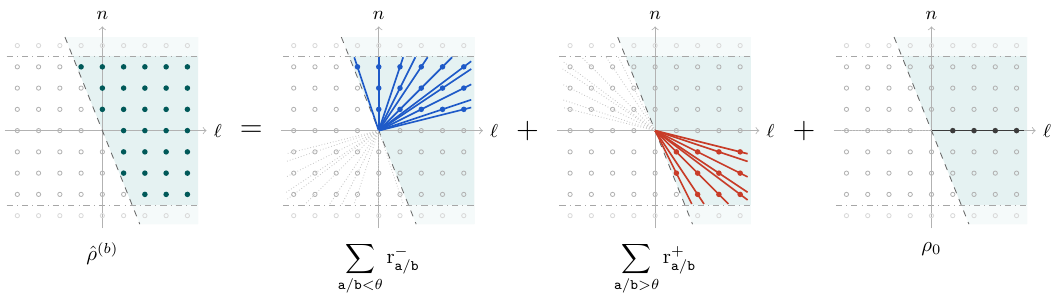}
    \caption{The factorisation \eqref{wall_factorisation}. Each line through the origin is a wall $\mathtt{a}/\mathtt{b}$. It contributes its upper half ($\mathrm{r}^-$) if $\mathtt{a}/\mathtt{b}<\theta$ and its lower half ($\mathrm{r}^+$) if $\mathtt{a}/\mathtt{b}>\theta$. The positive $\ell$-axis gives $\widehat{\rho}_0$.}
    \label{fig:wall_factorisation}
\end{figure}

Grouping the points in the half plane according to the lines through the origin, each line $\mathtt{a}/\mathtt{b}$ contributes its upper half ($n>0$) if $\mathtt{a}/\mathtt{b}<\theta$ and its lower half $(n<0)$ if $\mathtt{a/b}>\theta$. See \cref{fig:wall_factorisation}. In this way, we have
\begin{equation}\label{wall_factorisation}
    \widehat{\rho} = \sum_{\mathtt{a}/\mathtt{b}>\theta} \mathrm{r}_{\mathtt{a}/\mathtt{b}}^+ +\sum_{\mathtt{a}/\mathtt{b}<\theta} \mathrm{r}^-_{\mathtt{a}/\mathtt{b}} + \widehat{\rho}_0\;,
\end{equation}
where
\begin{equation}
    \mathrm{r}_{\mathtt{a}/\mathtt{b}}^{\pm} = \frac{2\pi\ii \kappa}{\omega}\mathsf{U}(\mathtt{a}/\mathtt{b})^{-1}\left(\sum_{0<n\in\mathtt{b}\mathbb{Z}}j_{\pm n}^{[1]}j_{\mp n}^{[2]}\right)\mathsf{U}(\mathtt{a}/\mathtt{b})\;,
\end{equation}
and $\widehat{\rho}_0$ is the $\theta$-independent part. Every wall contributes the same operator $\sum\limits_{0<n\in\mathtt{b}\mathbb{Z}}j_{\pm n}^{[1]}j_{\mp n}^{[2]}$, which only depends on $\mathtt{b}$. The concrete position of the wall only enters through $\mathsf{U}(\mathtt{a}/\mathtt{b})$. Crossing the wall simply replaces $\mathrm{r}_{\mathtt{a}/\mathtt{b}}^+$ by $\mathrm{r}_{\mathtt{a}/\mathtt{b}}^-$, and the jump \eqref{tri_wall_crossing} is $\mathrm{r}_{\mathtt{a}/\mathtt{b}}^--\mathrm{r}_{\mathtt{a/b}}^+$. This is a first-order version of the factorisation property \cite[Section 2.3.3 and Section 7.2.4]{Okounkov:2016sya}, which for the quantum toroidal algebra of $\widehat{\mathfrak{gl}}_1$ is the slope factorisation of its universal R-matrix \cite[Theorem 1.1]{Negut:2020npc}. Here, $\mathrm{r}_{\mathtt{a}/\mathtt{b}}^{\pm}$ correspond to the first-order term of their $R_w^{\pm}$ with $w=\mathtt{a}/\mathtt{b}$.

\subsubsection{The Three-Brane Term in the Elliptic Case and the Dynamical Shift}\label{dynamical}
Before the direct verification of the classical YBE, let us first discuss another interesting feature appearing in the elliptic case. Let us write $\widehat{\rho}(P)=\widehat{\rho}(P,z_\theta)$ and $\widehat{\mathcal{K}}_n(P)=\widehat{\mathcal{K}}_n(P,z_\theta)$ with the explicit dependence on the argument $z_\theta$. Then they should satisfy a dynamical version of the YBE \cite{KonnoSmirnov2024,EtingofVarchenko1998}, namely,
\begin{align}\label{eq:DYBE}
    &R_{12}\left(P_{12},z_\theta-\frac{\varepsilon_1}{2\omega_1}\right)R_{13}\left(P_{13},z_\theta+\frac{\varepsilon_1}{2\omega_1}\right)R_{23}\left(P_{23},z_\theta-\frac{\varepsilon_1}{2\omega_1}\right)\nonumber\\
    =&R_{23}\left(P_{23},z_\theta+\frac{\varepsilon_1}{2\omega_1}\right)R_{13}\left(P_{13},z_\theta-\frac{\varepsilon_1}{2\omega_1}\right)R_{12}\left(P_{12},z_\theta+\frac{\varepsilon_1}{2\omega_1}\right)\;.
\end{align}
This may be understood as follows in the 5d CS picture. When the M5-branes M5$_i$ and M5$_j$ intersect in $\mathbb{R}_s\times\mathbb{R}_t$, if the third M5-brane M5$_k$ is above/below the intersecting point, the effective twist parameter $z$ felt by the intersection is $z\pm\frac{\varepsilon_1}  {2\omega_1}$. Its expansion at the $\varepsilon^2_1$-order gives
\begin{equation}
   \left[\mathrm{r}_{12},\mathrm{r}_{13}\right]+\left[\mathrm{r}_{12},\mathrm{r}_{23}\right]+\left[\mathrm{r}_{13},\mathrm{r}_{23}\right]=\frac{\kappa}{\omega_1}\left(\partial_z\mathrm{r}_{12}-\partial_z\mathrm{r}_{13}+\partial_z\mathrm{r}_{23}\right)\;,
\end{equation}
where $\mathrm{r}_{ij}=\mathrm{r}(P_{ij},z)$ is the meromorphic part of $\widehat{\rho}_{ij}$, given explicitly in \eqref{elliptic_r} below. The non-holomorphic terms in $\widehat{\rho}_{ij}$ would cancel in \eqref{eq:DYBE} as will be discussed shortly. As we can see, the right hand side is no longer zero.

\begin{figure}[htbp]
    \centering
    \includegraphics[width=0.5\textwidth]{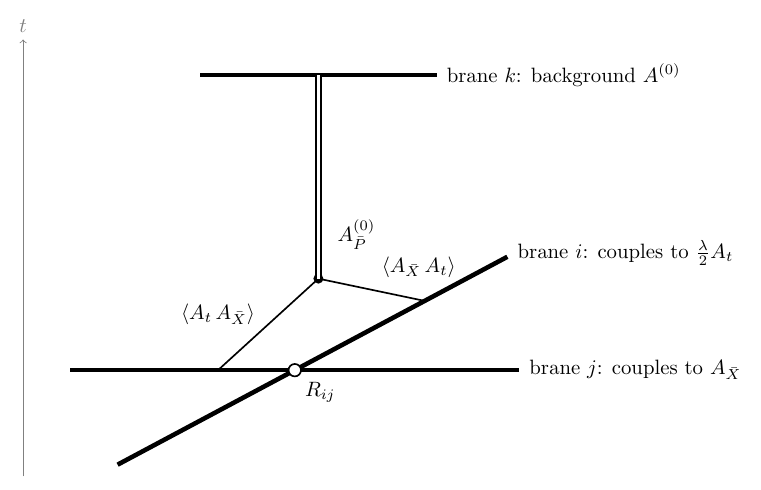}
    \caption{The three-brane interaction at order $\varepsilon_1$. The vertex implies a sum over all trivalent vertices from the Moyal product. The third brane is taken to be far from the other two using topological invariance.}
    \label{fig:three_brane_interaction}
\end{figure}

In fact, this shift in $z_\theta$ is of order $\varepsilon_1$, so it affects the $R$-matrix at the $\varepsilon_1^2$-order\footnote{One may wonder why we do not also account for the $\varepsilon_1^2$-order contribution from the two-brane interaction. In fact, such terms will identically cancel between the two sides of YBE. To see this, note that the theory is invariant under the simultaneous reflection $t\mapsto -t,\varepsilon_1\mapsto -\varepsilon_1$, which maps the $R_+: \mathcal{F}_1\otimes \mathcal{F}_2\to \mathcal{F}_2\otimes \mathcal{F}_1$ to  $R_-:\mathcal{F}_2\otimes \mathcal{F}_1\to \mathcal{F}_1\otimes \mathcal{F}_2$. Here, $R_+$ (resp.~$R_-$) denotes the $R$-matrix from $\lambda>0$ (resp.~$\lambda<0$). On the other hand, the topological invariance (Reidemeister II) implies $R_-(\varepsilon_1)=R_+(\varepsilon_1)^{-1}$. Combining these facts gives $R_+(-\varepsilon_1)= R_+(\varepsilon_1)^{-1}$, and hence $\log R_+$ is an odd function in $\varepsilon_1$.  Therefore, the only possible two-brane terms at $\varepsilon_1^2$-order are those of form $(\varepsilon_1 \widehat{\rho})^2$, i.e., square of the first-order terms, and they cancel against each other on the two sides of YBE.}. A direct candidate for this effect is from the three-brane $\varepsilon_1$-order interaction with two sources from the $W$-currents and one from the background field as shown in \cref{fig:three_brane_interaction}.
The trivalent vertex in \cref{fig:three_brane_interaction} is 
\begin{equation}\label{background_three_brane}
    \frac{1}{\hbar}\int\d P\wedge\d X\wedge A_i\wedge\left[A^{(0)},A_j\right]_{\star}\;. 
\end{equation}

We can move M5$_k$ far away from the intersection point by topological invariance. The background field $A^{(0)}$ here is given by the sum of the flat-space background field at different lattice points. Recall that $\partial_{P}A^{(0)}_{\overline{P},\text{flat}}=-\frac{\varepsilon_1}{4\kappa}\frac{t-t_k}{((t-t_k)^2+|P-P_k|^2)^{3/2}}$. When $|t-t_k|\gg|\omega_1|,|\omega_2|$, the sum on the lattice is asymptotic to its integration divided by $A_E$:
\begin{equation}
    \partial_PA^{(0)}_{\overline{P}}=\sum_{\Lambda}\partial_{P}A^{(0)}_{\overline{P},\text{flat}}\sim-\frac{1}{A_E}\int_\mathbb{C}\d^2P\frac{\varepsilon_1}{4\kappa}\frac{t-t_k}{((t-t_k)^2+|P-P_k|^2)^{3/2}}=-\operatorname{sgn}(t-t_k)\frac{\pi \varepsilon_1}{2\kappa A_E}\;.
\end{equation}
Integrating $P$ back then gives 
\begin{equation}
    A^{(0)}_{\overline{P}}=\sum_{\Lambda}A^{(0)}_{\overline{P},\text{flat}}\sim-\operatorname{sgn}(t-t_k)\frac{\pi \varepsilon_1}{2\kappa A_E}(P-P_k)+f\left(\bar{P}\right)\;,
\end{equation}
where $f$ is an integration constant in $P$, that is, $\partial_Pf=0$. In the rational (resp.~trigonometric) case, the geometry $C_P$ would have non-compact directions, and the flux of the background field would decay as $(t-t_k)^{-2}$ (resp.~$(t-t_k)^{-1}$). This explains why the three-brane effect would only appear in the elliptic case. The Moyal bracket in \eqref{background_three_brane} would then only contain
\begin{equation}\label{moyal_background_commutator}
    \left[A^{(0)},A_j\right]_{\star}=-\operatorname{sgn}(t-t_k)\frac{\pi\varepsilon_1}{2A_E}\d\overline{P}\wedge \partial_X A_j\;.
\end{equation}
Therefore, \eqref{background_three_brane} becomes a bilinear term in $A_{\overline{X}}$, $A_t$ and contributes an effective correction to the propagator $\mathcal{P}_{t\overline{X}}$. Explicitly, this modifies the differential operator as $\d\to\d-\operatorname{sgn}(t_{ij}-t_k)\frac{\pi \varepsilon_1}{2A_E}\,\d\overline{P}\wedge\partial_X$, where $t_{ij}$ is the $t$-coordinate at which M5$_i$ and M5$_j$ cross. On the mode $\ee^{nX}$, it becomes $\operatorname{sgn}(t_{ij}-t_k)\frac{\pi\varepsilon_1}{2A_E}n$ (after integration by parts). Therefore, the equation satisfied by $\widehat{\mathcal{K}}_n$ is given by
\begin{equation}\label{Kn_equation}
    \left(\partial_{\overline{P}}+\operatorname{sgn}(t_{ij}-t_k)\frac{\pi n\varepsilon_1}{2A_E}\right)\left(\widehat{\mathcal{K}}_n+\delta\widehat{\mathcal{K}}_n\right)=\pi \delta^2(P)\;.
\end{equation}
To the first order in $\varepsilon_1$, the correction $\delta\widehat{\mathcal{K}}_n$ is given by
\begin{equation}\label{elliptic_delta_K}
    \delta\widehat{\mathcal{K}}_{n}=-\operatorname{sgn}(t_{ij}-t_k)\frac{\varepsilon_1n}{2A_E}\widehat{\mathcal{K}}_n*\widehat{\mathcal{K}}_n\;,
\end{equation}
where $*$ represents the convolution on $E_{\tau}$. To compute this, we need the identity
\begin{equation}\label{eqn:convolution}
    \widehat{\mathcal{K}}_n*\widehat{\mathcal{K}}_n=-\frac{2\pi\ii A_E}{\omega_1\operatorname{Im}\tau}\operatorname{Im}(P/\omega_1)\widehat{\mathcal{K}}_n(P;z_{\theta})+\frac{A_E}{n\omega_1}\partial_{z_\theta}\widehat{\mathcal{K}}_n(P,z_{\theta})
\end{equation}
for $nz_\theta\notin\mathbb{Z}+\tau\mathbb{Z}$, which can be seen as follows. Apply $\partial_{\overline{P}}$, both sides give $\pi\widehat{\mathcal{K}}_n$. On the left hand side, this is due to $\partial_{\overline{P}}\widehat{\mathcal{K}}_n=\pi\delta^2(P)$. On the right hand side, this is due to $\partial_{\overline{P}}\operatorname{Im}(P/\omega_1)=\ii/(2\overline{\omega}_1)$ and $A_E=|\omega_1|^2\operatorname{Im}\tau$, while $\partial_{z_\theta}\widehat{\mathcal{K}}_n$ is regular at $P=0$ since the residue of $\widehat{\mathcal{K}}_n$ does not depend on $z_\theta$. Both sides are also invariant under $P\to P+\omega_1$, and they would pick up a factor of $\ee^{2\pi\ii nz_\theta}$ under $P\to P+\omega_2$. Now, on the right hand side, the shift of $\operatorname{Im}(P/\omega_1)$ by $\operatorname{Im}\tau$ is compensated by $\partial_{z_\theta}$ acting on this factor. Therefore, their difference is an entire function with these multipliers, which vanishes for $nz_\theta\notin\mathbb{Z}+\tau\mathbb{Z}$.

Plugging this into \eqref{elliptic_delta_K} and using $\overline{\omega}_1/A_{E}=1/(\omega_1\operatorname{Im}\tau)$, we obtain (to the first order in $\varepsilon_1$)
\begin{equation}\label{corrected_Kn_elliptic}
    \widehat{\mathcal{K}}_n(P,z_{\theta})+\delta\widehat{\mathcal{K}}_n(P,z_{\theta})=\left(1+\operatorname{sgn}(t_{ij}-t_k)\frac{\ii\pi n \varepsilon_1\overline{\omega}_1\operatorname{Im}(P/\omega_1)}{A_E}\right)\widehat{\mathcal{K}}_n\left(P,z_{\theta}-\operatorname{sgn}(t_{ij}-t_k)\frac{\varepsilon_1}{2\omega_1}\right)\;. 
\end{equation}
Here, $\operatorname{sgn}(t_{ij}-t_k)$ depends on whether M5$_k$ is below or above the intersection of the other two branes.

In summary, we should replace the $\widehat{\mathcal{K}}_n(P,z_\theta)$ factors with $\widehat{\mathcal{K}}_n(P,z_\theta)+\delta\widehat{\mathcal{K}}_n(P,z_\theta)$ in $\widehat{\rho}(P,z_\theta)$. Denote this by $\widehat{\rho}^\text{eff}\left(P,z-\operatorname{sgn}(t_{ij}-t_k)\frac{\varepsilon_1}{2\omega_1}\right)$. However, there are factors non-holomorphic in $P$ and $\tau$ in $\widehat{\rho}^\text{eff}$, and the actual classical $R$-matrix is given by $\mathrm{r}=\widehat{\rho}^\text{eff}-(\text{non-holomorphic factors})$. In other words, the non-holomorphic terms would cancel among themselves in the YBE. This includes the non-holomorphic part in $\widehat{\mathcal{K}}_0$ as mentioned above. Explicitly, we have
\begin{align}\label{elliptic_r}
    \mathrm{r}(P,z_\theta)=&-\kappa\sum_{n\neq0}\sum_{q_2-p_2=p_1-q_1=n}\frac{1}{\omega_1}\mathsf{F}\left(\frac{P_{12}+\kappa\left(\frac{q_1+p_1}{2}-\frac{q_2+p_2}{2}\right)}{\omega_1},-nz_\theta\right)E^{[1]}_{q_1p_1}E^{[2]}_{q_2p_2}\nonumber\\
    &-\frac{\kappa}{\omega_1}\sum\limits_{p,q\in\mathbb{Z}+\frac{1}{2}}\frac{\vartheta_1'\left(\frac{P_{12}+\kappa(p-q)}{\omega_1}\right)}{\vartheta_1\left(\frac{P_{12}+\kappa(p-q)}{\omega_1}\right)}E^{[1]}_{pp}E^{[2]}_{qq}-\sum_pF_1(p)E^{[1]}_{pp}+\sum_pF_2(p)E^{[2]}_{pp}\;,
\end{align}
where
\begin{equation}
    F_1(p)=\frac{\kappa}{\omega_1}\sum_{j\geq0}\frac{\vartheta_1'\left(\frac{P_{12}+\kappa(p-j-\frac{1}{2})}{\omega_1}\right)}{\vartheta_1\left(\frac{P_{12}+\kappa(p-j-\frac{1}{2})}{\omega_1}\right)}\;,\quad F_2(p)=-\frac{\kappa}{\omega_1}\sum_{j\geq0}\frac{\vartheta_1'\left(\frac{P_{12}-\kappa(p-j-\frac{1}{2})}{\omega_1}\right)}{\vartheta_1\left(\frac{P_{12}-\kappa(p-j-\frac{1}{2})}{\omega_1}\right)}\;.
\end{equation}
Notice that our discussions here are only for generic $z_\theta$ such that $nz_\theta\notin\mathbb{Z}+\tau\mathbb{Z}$ for all $n\in\mathbb{Z}$. For a subspace of energy no greater than $N$, the generic points are given by $z_\theta\notin\frac{1}{n}(\mathbb{Z}+\tau\mathbb{Z})$ with all $1\leq|n|\leq N$.

\paragraph{A holomorphic frame} In the above discussions, we removed the non-holomorphic factors in \eqref{elliptic_kernel_2} and \eqref{corrected_Kn_elliptic} by hand. Here, let us explain how the holomorphic form could arise from a gauge transformation. Note that far from $\mathrm{M5}_k$, we have $A^{(0)}=-\d \xi_k$ with
\begin{equation}
    \xi_k = \operatorname{sgn} (t-t_k) \frac{\pi \varepsilon_1}{\kappa \operatorname{Im} \tau} \left(\operatorname{Im} \frac{P-P_k}{\omega_1}\right)^2\;,
\end{equation}
up to an anti-holomorphic function of $\overline{P}$, which is central with respect to $\star$. The same holds for the other two background fields. We can absorb them into the gauge transformation generated by $\xi:=\xi_i+\xi_j+\xi_k$. This gauge transformation then multiplies the component $\ee^{nX}$ of fluctuations by $\ee^{-n\kappa\partial_P\xi}$, with
\begin{equation}
    \kappa \partial_P \xi_k = -\operatorname{sgn} (t-t_k) \frac{\ii \pi \varepsilon_1}{\omega_1 \operatorname{Im}\tau} \operatorname{Im} \frac{P-P_k}{\omega_1}\;.
\end{equation}
It transforms the gauge field as $A\mapsto \ee^{-\xi} \star A \star \ee^{\xi}+\d \xi $, and hence removes the background field $A^{(0)}=-\d \xi$ since it commutes with $\xi$. On a fluctuation mode $a_n(P)\ee^{nX}$, it acts as $a_n(P)\ee^{nX}\mapsto e^{-n\kappa\partial_P\xi}a_n(P)\ee^{nX}$, and the twist becomes $z_{\theta}\to z_{\theta} - \operatorname{sgn}(t-t_k) \frac{\varepsilon_1}{2\omega_1}$.

Moreover, as in \eqref{charge_in_shear_coordinates}, the gauge transformation acts on the Fock space of $\mathrm{M5}_i$ as a conjugation by the operator $\mathsf{W}_i:=\exp Q^{[i]}(\xi)$:
\begin{equation}
    Q^{[i]}\left(\ee^{\operatorname{ad}\xi}f\right) = \mathsf{W}_i Q^{[i]}(f)\mathsf{W}_i^{-1}\;. 
\end{equation}
Note that $\xi$ depends on $\operatorname{sgn}(t-t_k)$. As the $R$-matrix maps the Fock spaces before the M5-M5 crossing to those after this crossing, it becomes $\mathsf{W}_{\mathrm{after}}^{-1}R_{ij}\mathsf{W}_{\mathrm{before}}$ after the gauge transformation. There are two different effects from $\xi_i,\xi_j$ and $\xi_k$ respectively:
\begin{itemize}
    \item At the crossing of $\mathrm{M5}_i$ and $\mathrm{M5}_j$, $Q^{[i]}(\xi_j)$ and $Q^{[j]}(\xi_i)$ change sign. For $R_{ij} = 1+\beta \widehat{\rho}_{ij}+\dots$ with $t_i>t_j$ after the crossing, $\mathsf{W}_{\mathrm{after}}^{-1}R_{ij}\mathsf{W}_{\mathrm{before}}$ changes $\widehat{\rho}_{ij}$ by
     \begin{equation}
        -\frac{2}{\beta}\left(Q^{[i]}(\xi_j)+ Q^{[j]}(\xi_i)\right)\bigg|_{t_i>t_j} = -\frac{2\pi \ii \kappa}{\omega_1 \operatorname{Im}\tau} \operatorname{Im}\frac{P_{ij}}{\omega_1} \left(L_0^{[i]}+L_0^{[j]}\right) +\frac{\pi \kappa^2}{2\omega_1^2\operatorname{Im}\tau} \left(\sum_{p}p^2\left(E_{pp}^{[i]}-E_{pp}^{[j]}\right)\right)\;,
    \end{equation}
    up to terms proportional to $j_0^{[i]}$, $j_0^{[j]}$ and  higher-order terms that drop out of $\varepsilon_1^2$-order CYBE. This exactly cancels the contribution from non-holomorphic terms in $\mathcal{Z}(u)$ to the one-body terms.
    \item Since the parts of $\mathsf{W}_i$ and $\mathsf{W}_j$ from $\xi_k$ do not change at the crossing, they only conjugate $R_{ij}$. As discussed above, the net effect of this conjugation will be a pure shift, so the effective two-body integrated propagator becomes
    \begin{equation}
        \widehat{\mathcal{K}}_n+ \delta\widehat{\mathcal{K}}_n = \frac{1}{\omega_1} \mathsf{F}\left(\frac{P}{\omega_1}, -n\left(z_{\theta} - \operatorname{sgn} (t_{ij}-t_k) \frac{\varepsilon_1}{2\omega_1}\right)\right)\;,\quad n\neq 0\;.
    \end{equation}
\end{itemize}
Therefore, $\widehat{\rho}$ in this holomorphic frame is holomorphic in $P$, $\tau$, and $z_{\theta}$ with the correct dynamical shift. However, it is no longer a function on $C_P=E_\tau$. Rather, it is now quasi-periodic:
\begin{equation}
    \widehat{\rho}(P_{12}+\omega_2) = \ee^{2\pi \ii z_{\theta} L_{0}^{[1]}}\widehat{\rho}(P_{12})\ee^{-2\pi \ii z_{\theta} L_{0}^{[1]}} - \frac{2\pi \ii \kappa}{\omega_1}\left(L_0^{[1]}+L_0^{[2]}\right)\;.
\end{equation}
The extra term is the analogue of the Cartan term $2\pi \ii \sum\limits_a \mathsf{E}_{aa}\otimes \mathsf{E}_{aa}$ in the quasi-periodicity of Felder's $r$-matrix. It can be absorbed into a normalisation.

\subsection{Generalisations to \texorpdfstring{$\mathfrak{gl}_K$}{gl(K)}}\label{glKtrigell}
We shall now briefly explain how to generalise the above discussions to the $\mathfrak{gl}_K$ 5d CS theory. The main novel feature in the non-abelian case would be the existence of a Cartan holonomy which would further twist the components of the fields.

\paragraph{Cartan holonomies} In the $\mathfrak{gl}_K$ case, in addition to the twist $\theta_j$, we can also add a holonomy\footnote{Here, we shall only introduce such a holonomy in the $P$-plane. In principle, one can also introduce the holonomy around $S^1\subset\mathbb{C}_X^\times$, but its physical interpretation is still not clear.} valued in the Cartan torus $\mathfrak{h}$ after going around each cycle $\omega_j$:
\begin{equation}
    A(t,P+\omega_j, X+2\pi\ii\theta_j) = g_j A(t,P,X) g_j^{-1}\;,\quad g_j = \operatorname{diag} \left(\ee^{2\pi\ii \lambda_1^{(j)}},\dots,\ee^{2\pi\ii \lambda_K^{(j)}}\right)\;.
\end{equation}
In this way, the component $A^{ab}$ would pick up a phase $\ee^{2\pi\ii\lambda_{ab}^{(j)}}$ with $\lambda_{ab}^{(j)}:= \lambda_a^{(j)}-\lambda_b^{(j)}$ after going around $\omega_j$. The boundary condition becomes
\begin{equation}
    A^{ab}(t,P+\omega_j,X+2\pi\ii\theta_j)=\ee^{2\pi\ii\lambda_{ab}^{(j)}} A^{ab}(t,P,X)\;.
\end{equation}

\paragraph{Propagators and integrated propagators} The propagator $\mathcal{P}_0$ is the propagator $\mathcal{P}_0$ of the $\mathfrak{gl}_1$ case multiplied by the Casimir element $\sum\limits_{a,b}\mathsf{E}_{a,b}\otimes\mathsf{E}_{b,a}\in\mathfrak{gl}_K\otimes\mathfrak{gl}_K$. Then $\mathcal{P}$ must be modified to be compatible with the boundary condition. Every summand must carry the corresponding phase:
\begin{equation}
    \mathcal{P}^{ab}=\sum_{k\in\mathbb{Z}}\sum_{m\in\mathbb{Z}^r}\ee^{-2\pi\ii m\cdot\lambda_{ab}}\mathcal{P}_0(t,P+m\cdot\omega,X+2\pi\ii(k+m\cdot\theta))\;,
\end{equation}
where $\lambda_{ab}$ is the vector of $\lambda^{(j)}_{ab}$. Now, all the discussions in \cref{sec:integrated_propagators} would still hold after we make the substitution
\begin{equation}
   n\theta_j \to n\theta_j + \lambda_{ab}^{(j)}\;,\quad j=1,\dots,r\;. 
\end{equation}
For generic $\theta$, the integrated propagators are
\begin{equation}
    \mathcal{K}_n^{ab}=\begin{cases}
        \frac{2\pi\ii}{\omega}\frac{w^{n\theta+\lambda_{ab}-\lfloor n\theta+\lambda_{ab} \rfloor}}{w-1}\;,&\text{trigonometric}\;,\\
        \frac{1}{\omega_1}\ee^{2\pi\ii\left(n\theta_1+\lambda_{ab}^{(1)}\right)P/\omega_1}\mathsf{F}(P/\omega_1,-(nz_\theta+z_{ab}))\;,&\text{elliptic}\;. 
    \end{cases}
\end{equation}
where $z_a:=\lambda_a^{(2)}-\tau\lambda_a^{(1)}$ and $z_{ab}:=z_a-z_b$. For non-generic $\theta$, the results are the same as the above subsections.

As in the $\mathfrak{gl}_1$ case, we can remove the factor $w^{n\theta+\lambda_{ab}}$ (resp.~$\ee^{2\pi\ii\left(n\theta_1+\lambda_{ab}^{(1)}\right)P/\omega_1}$) in the trigonometric (resp.~elliptic) case by multiplying $\mathcal{K}_n$ with the Cartan gauge transformation
\begin{equation}
    \operatorname{diag}\left(\ee^{-2\pi\ii\lambda^{(1)}_1P/\omega_1},\dots,\ee^{-2\pi\ii\lambda^{(1)}_KP/\omega_1}\right)\;.
\end{equation}
In other words, $\mathcal{K}^{ab}_n\mapsto\widehat{\mathcal{K}}^{ab}_n=\ee^{-2\pi\ii\lambda^{(1)}_{ab}P/\omega_1}\mathcal{K}^{ab}_n$. The resulting integrated propagators are
\begin{equation}
    \widehat{\mathcal{K}}_n^{ab}=\begin{cases}
        \frac{2\pi\ii}{\omega}\frac{w^{-\lfloor n\theta+\lambda_{ab}\rfloor}}{w-1}\;,&\text{trigonometric}\;,\\
        \frac{1}{\omega_1}\mathsf{F}(P/\omega_1,-(nz_{\theta}+z_{ab}))\;,&\text{elliptic}\;.
    \end{cases}
\end{equation}
Equivalently, this action can be written as the conjugation $\rho_{\mathfrak{gl}_K}\mapsto\widehat{\rho}_{\mathfrak{gl}_K}=(\mathsf{U}_{\mu}\mathsf{V})^{-1}\rho_{\mathfrak{gl}_K}(\mathsf{U}_\mu\mathsf{V})$, where
\begin{equation}
    \mathsf{V}=\exp\left(\frac{2\pi\ii}{\omega_1}\sum_a \lambda^{(1)}_aQ(P\mathsf{E}_{aa})\right)\;.
\end{equation}
In the trigonometric case, it is piecewise constant in $\theta$, $\lambda$ with walls $n\theta+\lambda_{ab}\in \mathbb{Z}$. Below, we shall focus on the trigonometric case to see how the standard Borel decompositions in quantum affine algebras (see, for example, \cite[Section 9]{Costello:2017dso}) would appear in this case.

\subsubsection{Borel Decompositions off the Walls in the Trigonometric Case}\label{Borel}
Let us now generalise the wall-crossing phenomenon in the trigonometric case discussed above. For a general Cartan holonomy, write $a\sim b$ if $\lambda_{ab}\in\mathbb{Z}$. This splits the colours into equivalence classes $I$ of sizes $K_I$. Since $\lambda_a\to \lambda_a+1$ acts on $\widehat{\rho}$ by conjugation, we may assume that $\lambda_{ab}=0$ for $a\sim b$. Let $\mathfrak{h}\subset\mathfrak{gl}_K$ be the Cartan subalgebra of diagonal matrices, and let $\mathfrak{g}_0:=\text{span}\{\mathsf{E}_{ab}:a\sim b\}\cong\bigoplus\limits_I\mathfrak{gl}_{K_I}$ be the subalgebra of $\mathfrak{gl}_K$ commuting with the holonomy. We have $\mathfrak{h}\subseteq\mathfrak{g}_0$. Then there will be $K+\sum\limits_IK_I(K_I-1)=\sum\limits_IK_I^2$ zero modes $\widehat{\mathcal{K}}_0^{ab}$, one for each $\mathsf{E}_{ab}\in\mathfrak{g}_0$. The $K$ diagonal zero modes $\widehat{\mathcal{K}}_0^{aa}$ are Cartan elements and would drop out in the classical YBE. However, the $\sum\limits_IK_I(K_I-1)$ remaining non-diagonal zero modes will have non-trivial contributions. For generic $\theta$, a direct calculation shows that
\begin{align}
    \text{CYBE}\left(\widehat{\rho}_{\mathfrak{gl}_K}\right)=&-\pi^2(\kappa/\omega)^2\sum_{a\sim b\sim c}\left(j^{[1]}_0(\mathsf{E}_{ab})j^{[2]}_0(\mathsf{E}_{ca})j^{[3]}_0(\mathsf{E}_{bc})-j_0^{[1]}(\mathsf{E}_{ab})j_0^{[2]}(\mathsf{E}_{bc})j_0^{[3]}(\mathsf{E}_{ca})\right)\nonumber\\
    =&\pi^2(\kappa/\omega)^2[\Omega_{12},\Omega_{23}]\;,
\end{align}
where $\Omega_{ij}:=\sum\limits_{a\sim b}j_0^{[i]}(\mathsf{E}_{ab})j_0^{[j]}(\mathsf{E}_{ba})$ is the Casimir element of $\mathfrak{g}_0$. It vanishes if and only if all $K_I=1$, i.e., $\mathfrak{g}_0=\mathfrak{h}$. When the Cartan holonomy is trivial, that is, $\lambda_{ab}=0$ for all $a,b$, there is a single class, namely, $\mathfrak{g}_0=\mathfrak{gl}_K$, and $\Omega_{ij}$ is the Casimir element of $\mathfrak{gl}_K$.

\begin{figure}[htbp]
    \centering
    \includegraphics[width=10cm]{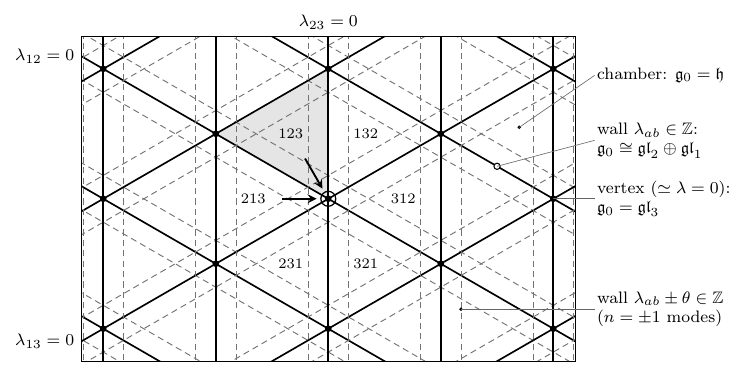}
    \caption{Walls in the $\lambda$-plane for $\mathfrak{gl}_3$ in the trigonometric case at generic $\theta$. The solid lines are $\lambda_{ab}\in\mathbb{Z}$, and the dashed lines are $\lambda_{ab}\pm\theta\in\mathbb{Z}$. They correspond to the walls of the $n=0$ and $n=\pm1$ modes respectively. All vertices are gauge equivalent to $\lambda=0$ (the circled one). The chamber labelled by $abc$ corresponds to $\lambda_a>\lambda_b>\lambda_c$. Approaching $\lambda=0$ from this chamber (as indicated by the arrows) corresponds to choosing the Borel subalgebra $\mathfrak{b}=\mathfrak{h}\oplus\text{span}\{\mathsf{E}_{ab},\mathsf{E}_{ac},\mathsf{E}_{bc}\}$ of $\mathfrak{gl}_3$ for this ordering.}\label{fig:walls-gl3}
\end{figure}

This deviation from the classical YBE is a familiar phenomenon in the quantum affine algebras/4d CS on $\mathbb{R}^2\times \mathbb{C}^{\times}$. The symmetric $r$-matrix only gives a quasi-triangular Lie quasi-bialgebra. One must choose a Borel subalgebra to break its symmetry and get an asymmetric $r$-matrix that satisfies the classical YBE. In the 5d CS framework, such a choice corresponds to approaching the wall from one side. Within each class $I$, this deforms the holonomy to $\lambda+\varepsilon v$ with $v_a$ pairwise distinct so that $\mathfrak{g}_0=\mathfrak{h}$ for $\varepsilon>0$. The classical YBE would hold away from the wall. In the limit $\varepsilon\to0^+$, the non-diagonal zero mode becomes $\frac{2\pi\ii}{\omega}\frac{1}{w-1}$ for $v_a>v_b$ and $\frac{2\pi\ii}{\omega}\frac{w}{w-1}$ for $v_a<v_b$. In other words, the symmetric integrated propagator $\widehat{\mathcal{K}}^{ab}_0$ (with $a\sim b$ and $a\neq b$) would get shifted by $\mp\frac{\ii\pi}{\omega}$. As a result, $\widehat{\rho}_{ij}$ would acquire the antisymmetric term
\begin{equation}
    \ii\pi\frac{\kappa}{\omega}\sum_{\substack{a\sim b\\ v_a>v_b}}\left(j_0^{[i]}(\mathsf{E}_{ab})j_0^{[j]}(\mathsf{E}_{ba})-j_0^{[i]}(\mathsf{E}_{ba})j_0^{[j]}(\mathsf{E}_{ab})\right)\;,
\end{equation}
which corresponds to the classical twist that gives rise to the standard (Drinfeld--Jimbo) $r$-matrix and cancels the deviation above. The ordering of $v$ would select a Borel subalgebra of each $\mathfrak{gl}_{K_I}$, and different orderings are related by twists. On the stable envelope side, this is the familiar prescription to take the slope $s$ to be generic with $s\rightarrow s_*^\pm$ when approaching the walls. An illustration can be found in \cref{fig:walls-gl3}.

\subsubsection{Different Kinds of \texorpdfstring{$R$-Matrices}{R-Matrices} in the Elliptic Case}\label{twokindsRmat}
In the elliptic case, there are two natural choices of the bundle on $E_\tau$, and they lead to two different kinds of elliptic $R$-matrices. For the $\mathrm{GL}_K$-bundle with generic Cartan holonomies, the classical $R$-matrix satisfies Felder's classical dynamical YBE \cite{Felder:1994be}. For the $\mathrm{PGL}_K$-bundle with some 't Hooft flux, we would get the Belavin $R$-matrix without colour dynamical parameters \cite{Belavin:1981ix}.

\paragraph{Colour dynamical shifts and the Felder $R$-matrix}
Let us consider the elliptic case with generic $z_{\theta}$ and $z_a$. In the elliptic $\mathfrak{gl}_K$ case, there is a new three-brane effect. The background field is of form $A^{(0)}1_{K}$, so it still only shifts $z_{\theta}$ in exactly the same way as discussed above. However, there is a new diagram of order $\varepsilon_1^2$ and $\kappa^0$ coming from the non-abelian cubic vertex $\frac{1}{3\hbar}\int \d P \wedge \d X\wedge \tr A\wedge A\wedge A$. In this case, the third brane $\mathrm{M5}_k$ can contribute shifts in $z_{a}$ through its  colour charges of zero-modes\footnote{Note that we only require the total charge to vanish, i.e., $\sum\limits_aN_a^{[k]} =0$. Therefore, the M5-branes can have non-trivial colour charges.} $N_a^{[k]}:=j_0^{[k]}(\mathsf{E}_{aa})$.

Far from the intersection of $\mathrm{M5}_i$ and $\mathrm{M5}_j$, through the propagator $\left\langle A_{\overline{P}}A_{\overline{X}}\right\rangle$, the $\mathrm{M5}_k$ sources an effective far-field
\begin{equation}
    A_{\overline{P}} \sim -\operatorname{sgn}(t-t_k)\frac{\pi \varepsilon_1}{2A_E} \left(\frac{P-P_k}{\kappa}1_K + N^{[k]} \right)\;,\quad N^{[k]}:=\operatorname{diag}\left(N_1^{[k]},...,N_K^{[k]}\right)\;. 
\end{equation}
The first term acts through the Moyal bracket, and the second acts through the matrix commutator. Hence, $\partial_X$ in \eqref{moyal_background_commutator} becomes $\partial_X + \operatorname{ad}N^{[k]}$, and \eqref{Kn_equation} and \eqref{elliptic_delta_K} hold with $n$ replaced by $n-N^{[k]}_a+N^{[k]}_b$. The resulting effective integrated propagator (in the holomorphic frame) is
\begin{equation}
    \widehat{\mathcal{K}}_n^{ab}+\delta \widehat{\mathcal{K}}_n^{ab} = \frac{1}{\omega_1} \mathsf{F} \left(\frac{P}{\omega_1}, -(nz_{\theta}+z_{ab})+ \operatorname{sgn}(t_{ij}-t_k) \frac{\varepsilon_1}{2\omega_1} \left(n-N_a^{[k]}+N_{b}^{[k]}\right)\right)\;.
\end{equation}
The corresponding $\widehat{\rho}_{\mathfrak{gl}_K}$ satisfies Felder's classical dynamical YBE with the weights given by colour charge on the third brane:
\begin{equation}
    \operatorname{CYBE}\left(\widehat{\rho}_{\mathfrak{gl}_K}\right) = \frac{\kappa}{\omega_1} \left( \left(\partial_z -N^{[3]}_a\partial_{z_a}\right)\widehat{\rho}_{12} -\left(\partial_z -N^{[2]}_a\partial_{z_a}\right)\widehat{\rho}_{13} + \left(\partial_z -N^{[1]}_a\partial_{z_a}\right)\widehat{\rho}_{23} \right)\;.
\end{equation}
Unlike the $\mathfrak{gl}_1$ case, the equation depends on the concrete states of the M5-branes.

\paragraph{The 't Hooft flux and the Belavin $R$-matrix} As the fields are in the adjoint representation\footnote{Although the fermions on the M5-branes are in the fundamental representation, the branes do not extend in the $P$-direction. Therefore, we can still introduce a 't Hooft flux along the $P$-direction. In fact, only $E_{pq}$ from the fermions would appear in the result of the $R$-matrix, and this transforms as the adjoint representation.}, the bundle on $E_{\tau}$ actually only needs to be a $\mathrm{PGL}_K$-bundle. This allows us to turn on a 't Hooft flux, which is a class $m\in H^2(E_{\tau};\mathbb{Z}_K)\cong \mathbb{Z}_K$. This may be lifted to a $\mathrm{GL}_K$-bundle but with its degree restricted to be $m$ mod $K$. As a result, the holonomies around the two cycles only commute up to a centre, that is, $g_1g_2 = \ee^{2\pi \ii m/K}g_2g_1$.

\begin{figure}[htbp]
    \centering
    \includegraphics{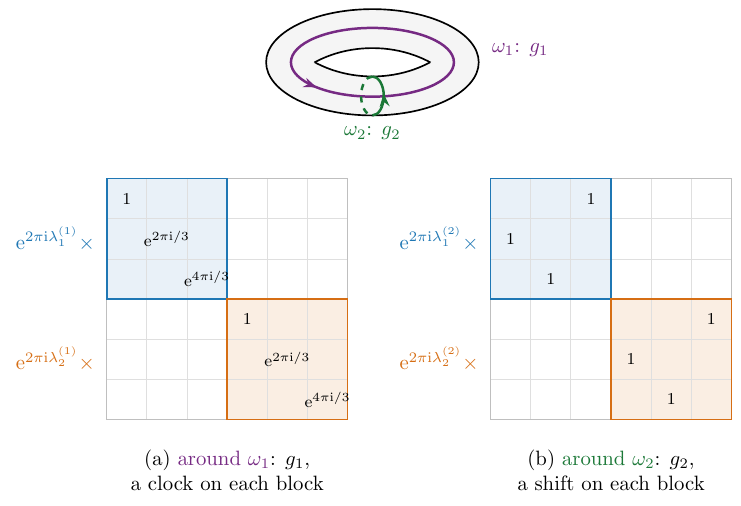}
    \caption{The holonomies \eqref{hol_general} for $K=6$ and $m=2$, i.e., $d=2$ blocks of $K'=3$ colours. The flux fixes them up to the phases $\ee^{2\pi\ii\lambda^{(j)}_a}$, which form $h_j$.}
    \label{fig:flux_holonomies}
\end{figure}

For $m\neq 0$, $g_1$ and $g_2$ cannot be simultaneously conjugated into the Cartan torus. Instead, with $d:=\operatorname{gcd}(m,K)$, $K':=K/d$ and $m'=m/d$, the flux forces the holonomies to be (up to a conjugation)
\begin{equation}\label{hol_general}
    g_1 = \mathsf{C}^{m'}\otimes h_1\;,\quad g_2 = \mathsf{S}\otimes h_2\;,\quad h_j:=\operatorname{diag}\left(\ee^{2\pi \ii \lambda_1^{(j)}},\dots,\ee^{2\pi \ii \lambda_d^{(j)}}\right)\;,
\end{equation}
where $\mathsf{C}:=\operatorname{diag}\left(1,\ee^{2\pi\ii d/K},\dots,\ee^{2\pi\ii d(K'-1)/K}\right)$ and $\mathsf{S}=\sum\limits_{i\in \mathbb{Z}_{K'}}\mathsf{E}_{i+1,i}$ are the clock and shift matrices of size $K'$. Therefore, the $K$ colours fall into $d$ blocks of $K'$, and on each block $g_1$ (resp.~$g_2$) is a clock (resp.~shift) matrix. Each block thus carries a single pair (instead of $K'$ pairs) of holonomies, and $\mathfrak{gl}_K = \mathfrak{gl}_{K'}\otimes \mathfrak{gl}_d$, with $\mathfrak{gl}_{K'}$ acting within the blocks and $\mathfrak{gl}_d$ on their labels. An example of this structure is shown in \cref{fig:flux_holonomies}.

An adjoint field gets conjugated by $g_j$ as it goes one loop around $\omega_j$. As before, we expand it in common eigenvectors of $\operatorname{ad} g_1$ and $\operatorname{ad} g_2$. A basis of such eigenvectors is $\mathsf{J}_{\gamma}\otimes\mathsf{E}_{\mu\nu}$ and $\mathsf{J}_{\gamma}:=\mathsf{C}^{\gamma_1}\mathsf{S}^{\gamma_2}$, where $\mu,\nu=1,\dots,d$ and $\gamma=(\gamma_1,\gamma_2)\in\mathbb{Z}_{K'}^2$. Indeed, as $\mathsf{C}\mathsf{S}\mathsf{C}^{-1}=\ee^{2\pi \ii/K'}\mathsf{S}$, we have $\operatorname{ad}\mathsf{C}^{m'}$ and $\operatorname{ad}\mathsf{S}$ multiplying $\mathsf{J}_{\gamma}$ by $\ee^{2\pi \ii m'\gamma_2/K'}$ and $\ee^{-2\pi \ii \gamma_1/K'}$ respectively, together with $\operatorname{ad}h_j$ multiplying $\mathsf{E}_{\mu\nu}$ by $\ee^{2\pi \ii \lambda_{\mu\nu}^{(j)}}$. The phases are thus those in the above discussions with $\lambda_{ab}^{(1)},\lambda_{ab}^{(2)}$ replaced by $\left(m'\gamma_2/K'+\lambda_{\mu\nu}^{(1)},-\gamma_1/K'+\lambda_{\mu\nu}^{(2)}\right)$. In this basis, the Casimir is $\sum\limits_{a,b}\mathsf{E}_{ab}\otimes \mathsf{E}_{ba} = \frac{1}{K'}\sum\limits_{\gamma, \mu,\nu}(\mathsf{J}_{\gamma}\otimes \mathsf{E}_{\mu\nu})\otimes (\mathsf{J}_{\gamma}^{-1}\otimes \mathsf{E}_{\nu\mu})$. Combining all these, the integrated propagator of each component is
\begin{equation}
    \widehat{\mathcal{K}}_n^{\gamma,\mu\nu}(P) = \frac{1}{\omega_1} \ee^{2\pi \ii m' \gamma_2P/(K'\omega_1)}\mathsf{F}\left(P/\omega_1,-(nz_{\theta} +z_{\gamma}+z_{\mu\nu})\right)\;,\quad z_{\gamma}:=-\frac{\gamma_1+m'\gamma_2\tau}{K'}\;.
\end{equation}
Note that we have kept the factor $\ee^{2\pi \ii m'\gamma_2P/(K'\omega_1)}$ here. Unlike the corresponding factors for the geometric twist and the Cartan holonomies, it cannot be gauged away\footnote{In fact, without this factor, all components would be periodic around $\omega_1$. In other words, $\operatorname{ad}g_1$ would become trivial, and hence $g_1g_2=g_2g_1$. This is not possible since one cannot eliminate the flux by a gauge transformation.}. Comparing this with the previous results, the flux has the following three effects.
\begin{itemize}
    \item \textbf{Fewer dynamical parameters:} The flux  would freeze the relative holonomies within each block, and only the phases of $h_j$ would remain free. As a result, the dynamical parameters are $z_{\theta}$ and $z_{\mu}$ for each block instead of one $z_{a}$ for each colour. Correspondingly, the phases $\ee^{2\pi \ii m'\gamma_2/K'}$ and $\ee^{-2\pi\ii \gamma_1/K'}$ of $\mathsf{J}_{\gamma}$ are both trivial only for $\gamma=0$. Then for generic $z_{\theta}$ and $z_{\mu}$, the only zero modes are $1_{K'}\otimes \mathsf{E}_{\mu\mu}$ at $n=0$, one for each block. In particular, for $d=1$, the only zero mode is $1_K$.
    \item \textbf{Block charge conservation:} As $g_2$ permutes the colours within each block, a gauge boson winding around $\omega_2$ would get its $\mathfrak{gl}_{K'}$ indices shifted. Therefore, only the total charge of each block would be conserved.
    \item \textbf{Block colour shift:} The colour charges of the third brane $\mathrm{M5}_k$ would source fields from the diagonal $\mathsf{C}^{\gamma_1}\otimes \mathsf{E}_{\mu\mu}$. Those with $\gamma_1\neq 0$ would pick up a non-zero mass and decay away from $\mathrm{M5}_k$. What would survive are those sourced by the block average $\sum\limits_{\mu=1}^d\left({N'}_{\mu}^{[k]}/K'\right)1_{K'}\otimes\mathsf{E}_{\mu\mu}$, where ${N'}_{\mu}^{[k]}:=j_0^{[k]}(1_{K'}\otimes\mathsf{E}_{\mu\mu})=\sum\limits_{a\in\mu}N_a^{[k]}$ is the total charge of the block $\mu$. The effective integrated propagator becomes
    \begin{align}
        \widehat{\mathcal{K}}_n^{\gamma,\mu\nu}+\delta\widehat{\mathcal{K}}_n^{\gamma,\mu\nu}=&\frac{1}{\omega_1} \ee^{2\pi \ii m' \gamma_2P/(K'\omega_1)}\nonumber\\
        &\mathsf{F}\left(P/\omega_1,-(nz_{\theta} +z_{\gamma}+z_{\mu\nu})+\operatorname{sgn} (t_{ij}-t_k) \frac{\varepsilon_1}{2\omega_1}\left(n-\frac{{N'}_{\mu}^{[k]}-{N'}_{\nu}^{[k]}}{K'}\right)\right)\;.
    \end{align}
    In particular, for $d=1$, the $N^{[k]}$ terms vanish, and $\widehat{\rho}_{\mathfrak{gl}_K}$ satisfies the standard classical dynamical YBE with no colour dependence. 
\end{itemize}
Although $z_\theta$ still remains, we shall refer to the (classical) $R$-matrix as the (classical) Belavin $R$-matrix without colour dynamical parameters, or simply the (classical) Belavin $R$-matrix, in the case of $d=1$. For general $d$, we expect the $R$-matrix here to be related to the one in \cite{Levin:2012ih}, which interpolates between the Felder $R$-matrix and the Belavin $R$-matrix. It would also be interesting to find what the flux would correspond to in stable envelopes and in the DN construction that is discussed below.

\section{Towards a Unification of 5d CS and Stable Envelopes from M-Theory}\label{sec:unification}
In this section, we shall briefly recall the concept of stable envelopes and the physical construction by Dedushenko and Nekrasov \cite{Dedushenko:2021mds,Dedushenko:2023qjq}. See also the related construction by Bullimore and Zhang in \cite{Bullimore:2021rnr}. Then we shall discuss the connections between these concepts and the 5d CS theory.

\subsection{The 5d CS Theory from the Twisted M-Theory}\label{subsec:Review_of_5dCS}
The 5d CS theory under consideration above was originally proposed as a twisted M-theory with $\Omega$-deformation. According to the results from \cite{Costello:2016nkh}, the $\mathfrak{gl}_K$ 5d CS theory can be obtained from a twisted 11d supergravity (as the low-energy limit of M-theory) defined on the background spacetime
\begin{equation}\label{background}
    \mathbb{R}_t\times\mathbb{C}_{P}\times\mathbb{C}_{X}^{\times}\times\mathbb{C}_{\varepsilon_1}\times\mathrm{S}\;,\quad\mathrm{S}=\mathrm{TN}_K\;,
\end{equation}
where $\mathrm{TN}_K$ is the Taub--NUT space with an $A_{K-1}$-singularity at its centre. Denote the radius of the Taub--NUT space, i.e., the asymptotic radius of the $S^1$ fibre, by $R_{\mathrm{TN}}$. In the limit $R_{\mathrm{TN}}\to \infty$, $\mathrm{TN}_K$ degenerates to the $(\mathbb{C}_{\varepsilon_2}\times\mathbb{C}_{\varepsilon_3})/\mathbb{Z}_K$ singularity\footnote{In Costello's twisted M-theory, $R_{\mathrm{TN}}$ is $\mathcal{Q}$-exact, and hence irrelevant.}.

\paragraph{The supersymmetric twist and the $\Omega$-deformation} The definitions of the supersymmetric twist and the $\Omega$-deformation in supergravity are more complicated than those in rigid SQFTs. Here, we refer the readers to \cite[Section 3]{Costello:2016nkh} and \cite{Costello:2016mgj} for more details. To obtain the 5d CS, a generalised Killing spinor $\psi_M$ is picked (together with a background $C$-field) such that
\begin{equation}
    \psi_M=\psi_{M,0}+\psi_{M,1}\;,\quad(\psi_{M,0})^2=0\;,\quad(\psi_M)^2=\varepsilon_1\mathrm{J}_1+\varepsilon_2\mathrm{J}_2+\varepsilon_3\mathrm{J}_3\;,
\end{equation}
where $\mathrm{J}_{1,2,3}$ are generators of the rotations along $\mathbb{C}_{\varepsilon_{1,2,3}}$ and $\varepsilon_1+\varepsilon_2+\varepsilon_3=0$. All the products are understood in the sense of the spinor bilinear form $\Gamma: \mathrm{Sym}^2S\to T_{\mathbb{C}}M$. The first term $\psi_{M,0}$ is a nilpotent Killing spinor that can be written as $\psi_{PX}\otimes\psi_{G_2}$. Here, $\psi_{PX}$ is a spinor on $\mathbb{C}_P\times\mathbb{C}_X^{\times}$ annihilated by Clifford multiplication by $\partial_{\overline{P}}$ and $\partial_{\overline{X}}$, and $\psi_{G_2}$ is a real spinor that is preserved by a $G_2$-structure\footnote{The choice of this $G_2$ structure is generally non-unique.} on $\mathbb{R}_t\times \mathbb{C}_{\varepsilon_1}\times \mathrm{S}$. Consequently, $(\psi_{M,0})^2=0$ and $\text{Im}(\text{-}\cdot\psi_{M,0})=T_{\mathbb C}(\mathbb R_t\times\mathbb C_{\varepsilon_1}\times \mathrm{S})\oplus\text{span}\{\partial_{\overline{P}},\partial_{\overline{X}}\}$. Moreover, $\psi_{M,1}$ is nilpotent and spacetime dependent. Its commutator with $\psi_{M,0}$ generates the rotation in $\mathbb{C}_{\varepsilon_1}\times\mathrm{S}$.

After setting the bosonic ghost field background to be $\psi_M$ and opening a background $C$-field such that $\psi_M$ is the Killing spinor\footnote{This should be seen as the definition of the supersymmetric twist and the $\Omega$-deformation in supergravity.}, it was argued in \cite{Costello:2016nkh} that the twisted theory can be localised to the 5d CS theory. Roughly speaking, this includes the following steps.
\begin{enumerate}
    \item Take $\mathrm{S}=\mathrm{TN}_K$ and reduce the theory along its $S^1$ fibre to obtain the IIA theory with D6-brane(s) at the centre of $\mathrm{S}$. The twisted bulk theory on it is a 7d non-commutative CS theory. Its non-commutativity comes from reducing the background $C$-field to a $B$-field on $\mathbb{C}_P\times\mathbb{C}^\times_X$.
    \item Perform the $\Omega$-deformation to reduce the 7d theory on D6 to a 5d holomorphic-topological theory. The resulting theory can be identified with the 5d CS theory.
\end{enumerate}
Moreover, this construction can be generalised to configurations with M2-branes wrapping $\mathbb{R}_t\times \mathbb{C}_{\varepsilon_1}$ and M5-branes wrapping $\mathbb{C}_{X}^{\times }\times \mathrm{S}$. Upon twisting and localisation, in the 5d CS theory, the M2-branes become Wilson lines along $\mathbb{R}_t$, and the M5-branes become surface defects wrapping $\mathbb{C}_X^{\times}$ with chiral fermions living on them.

Note that only horizontal M5-branes that are localised on $\mathbb{R}_t$ were considered in \cite{Costello:2016nkh}. We conjecture that the same construction may also work for tilted M5-branes upon some modifications, and to the $\varepsilon_1$-order, the bulk-M5 coupling is exactly the one pulled back from the horizontal M5-branes. We remark that this construction leading to the 5d CS theory only works for the cases of type A.

\paragraph{The explicit form of $\psi_{M,0}$} For later discussions, let us work out the explicit form of $\psi_{M,0}$. The 11-dimensional Clifford algebra in the Euclidean signature is $\left\{\gamma^a,\gamma^b\right\} = 2\delta^{ab}$ with $a,b=1,\dots,11$. This algebra can also be represented by five pairs of fermionic oscillators $b_{k},b_{k}^{\dagger}$ with $k\in\{P,X,1,2,3\}$ such that $\left\{b_{k},b_{l}^{\dagger}\right\}=\delta_{kl}$. Denote the coordinates of the five complex planes collectively as $z_k:= x_k+iy_k$. We have the standard relations
\begin{equation}
    \gamma^{x_k} = b_{k}^{\dagger}+b_{k}\;,\quad \gamma^{y_k} = \ii\left(b_k^{\dagger}-b_k\right)\;,\quad \gamma^t =  (-1)^{\sum\limits_kb_{k}^{\dagger}b_k}\;.
\end{equation}
The space of spinors is isomorphic to the Fock space of these oscillators. We shall denote the basis by $|r_{P},r_{X};r_1,r_2,r_3\rangle$. The label $r_k=+$ (resp.~$r_k=-$) indicates that the action of $b_{k}^{\dagger}b_{k}$ on the state gives 0 (resp.~1). In this way, $r_k$ is also the weight of the spinor under the rotation on the $k^\text{th}$ plane.

On $\mathbb{C}_P\times\mathbb{C}_X^{\times}$, the spinor annihilated by both $\partial_{\overline{P}}$ and $\partial_{\overline{X}}$ is $\psi_{PX}=|+,+\rangle$. On $\mathbb{R}_t\times\mathbb{C}_{\varepsilon_1}\times\mathbb{C}_{\varepsilon_2}\times\mathbb{C}_{\varepsilon_3}$, the spinors invariant under SU(3)$\subset G_2$ are $|+,+,+\rangle$ and $|-,-,-\rangle$. The $G_2$-invariant spinor is a combination $\psi_{G_2} = |+,+,+\rangle+\lambda|-,-,-\rangle$, where $\lambda$ is a unit complex number whose phase depends on the choice of the $G_2$-structure. Therefore, we have (up to a relative $\U(1)$ phase)
\begin{equation}
    \psi_{M,0}=|+,+;+,+,+\rangle+|+,+;-,-,-\rangle\;.
\end{equation}

\subsection{Stable Envelopes and Janus Interfaces}\label{sec:review_DN}
Let us now briefly recall the geometric origin of the MO $R$-matrices, namely the stable envelopes \cite{Maulik:2012wi}. Let $\mathcal{X}$ be a smooth complex symplectic variety. There is a complex torus $T$ acting on $\mathcal{X}$, with an $r$-dimensional sub-torus $\mathsf{A}\subset T$ preserving the symplectic form. In chosen coordinates, a cocharacter $\lambda_m\in\mathrm{Hom}(\mathbb{C}^\times,\mathsf{A})$ has the form
\begin{equation}
    \lambda_m(t)=\left(t^{m_1},\dots,t^{m_r}\right)\;,\quad m\in\mathbb{Z}^r\;.
\end{equation}
This moves points $x\in \mathcal{X}$ with trajectories $t\mapsto\lambda_m(t)\cdot x$. The cocharacters form a lattice whose rank equals $r$. This lattice may be extended to a real vector space
\begin{equation}
    \mathfrak{a}_\mathbb{R}=\mathrm{Hom}(\mathbb{C}^\times,\mathsf{A})\otimes_{\mathbb{Z}}\mathbb{R}\cong\mathbb{R}^r\;.
\end{equation}

Consider a character $\alpha:\mathsf{A}\rightarrow\mathbb{C}^\times$ of the form $\langle\alpha,a\rangle=\prod\limits_{i=1}^ra_i^{c_i}$ in coordinates for some integers $c_i$. Then
\begin{equation}
    \alpha(\lambda_m(t))=t^{\langle\alpha,m\rangle}\;,\quad\langle\alpha,m\rangle=\sum_{i=1}^rc_im_i\;.
\end{equation}
For a non-zero character, this defines the hyperplane
\begin{equation}
    H_\alpha=\{m\in\mathfrak{a}_\mathbb{R}\,|\,\langle\alpha,m\rangle=0\}\;.
\end{equation}
On this hyperplane, the cocharacters take values in $\ker\alpha$. Choose $\alpha$ to be primitive, that is, $\gcd(|c_i|)=1$. Then we say that $H_\alpha$ is a wall if there exists some connected component $F\subseteq \mathcal{X}^\mathsf{A}$ such that $F$ is strictly contained in a connected component of $\mathcal{X}^{\ker\alpha}$. Let $\varPhi$ be the set of $\alpha$ for the walls. The walls divide $\mathfrak{a}_\mathbb{R}$ into finitely many open components:
\begin{equation}
    \mathfrak{a}_\mathbb{R}\bigg\backslash\bigcup_{\alpha\in\varPhi}H_\alpha=\bigsqcup_i\mathfrak{C}_i\;.
\end{equation}
Each component $\mathfrak{C}_i$ is called a chamber. Equivalently, for a point $m_0\in\mathfrak{a}_\mathbb{R}$ not on the walls, its chamber is given by
\begin{equation}
    \mathfrak{C}(m_0)=\{m\in\mathfrak{a}_\mathbb{R}\,|\,\alpha(m)\alpha(m_0)>0\;,\,\forall\alpha\in\varPhi\}\;.
\end{equation}
Given a chamber $\mathfrak{C}$, a point $x\in \mathcal{X}$ is said to be $\mathfrak{C}$-stable if the limit $\lim\limits_{t\rightarrow0}\lambda(t)\cdot x\in \mathcal{X}^\mathsf{A}$ exists for one (or equivalently, all) $\lambda\in\mathfrak{C}$. This limit is independent of the choice of $\lambda$, and we may denote it as $\lim\limits_\mathfrak{C}(x)$. Given a subvariety $Y\subset \mathcal{X}^\mathsf{A}$, the set of points attracted to $Y$ by the cocharacters in $\mathfrak{C}$ is given by
\begin{equation}
    \mathrm{Attr}_\mathfrak{C}(Y)=\left\{x\in \mathcal{X}\,|\,\lim_\mathfrak{C}(x)\in Y\right\}\;.
\end{equation}
This induces a partial ordering on the connected components of $\mathcal{X}^\mathsf{A}$. Given two connected components $F$ and $F'$, we have $F\succeq F'$ if $\overline{\mathrm{Attr}_\mathfrak{C}(F)}\cap F'\neq\varnothing$. The full attracting set of a connected component $F$ of $\mathcal{X}^\mathsf{A}$ is then
\begin{equation}
    \mathrm{Attr}^f_\mathfrak{C}(F)=\bigsqcup_{F'\preceq F}\mathrm{Attr}_\mathfrak{C}(F')\;,
\end{equation}
which is closed in $\mathcal{X}$.

Choose a chamber $\mathfrak{C}$ (and a polarisation of $\mathcal{X}^\mathsf{A}$). The stable envelope is defined to be an invertible map
\begin{equation}
\operatorname{Stab}_{\mathfrak{C}}:H_{T}^*\left(\mathcal{X}^\mathsf{A}\right)\rightarrow H_T^*(\mathcal{X})\;,
\end{equation}
where $H_T^*$ is the equivariant cohomology. This map is canonical in the sense that it is the unique map satisfying the conditions in \cite[Theorem 3.3.4]{Maulik:2012wi}. The dependence on the chamber can be seen, for example, from the condition on the support of the stable envelope, which says that $\mathrm{supp}(\operatorname{Stab}_\mathfrak{C}(F))\subset\mathrm{Attr}^f_\mathfrak{C}(F)$. With this map, the MO $R$-matrix is defined to be
\begin{equation}
    R_{\mathfrak{C}_2\gets\mathfrak{C}_1}:=\operatorname{Stab}_{\mathfrak{C}_2}^{-1}\circ\operatorname{Stab}_{\mathfrak{C}_1}\in\mathrm{End}\left(H_T^*\left(\mathcal{X}^\mathsf{A}\right)\right)\;.
\end{equation}

\paragraph{The physical interpretation} The mathematical construction of stable envelopes can also be interpreted in the physical picture of an equivariant SQM with a mass Janus interface. In \cite{Dedushenko:2021mds,Dedushenko:2023qjq,Bullimore:2021rnr}, the authors considered the 3d $\mathcal{N}=4$ gauge theory on $\mathbb{R}_s\times E_{\tau}$. In what follows, we shall mainly focus on the formulation by Dedushenko--Nekrasov \cite{Dedushenko:2021mds,Dedushenko:2023qjq}, where they concretely construct the Type IIA brane realisations of the SQFTs. The Higgs branch $\mathcal{X}$ is a hyperK\"ahler quotient. For the cases associated to type A, we have a quiver gauge theory, and $\mathcal{X}$ is a Nakajima quiver variety. From the perspective of the underlying integrable structure, the $\mathfrak{gl}_1$ case corresponds to the ADHM theory described by the Jordan quiver. The gauge group is $\U(v)$ with $\U(w)$ flavour. Write $V=\mathbb{C}^v$ and $W=\mathbb{C}^w$. The multiplets are
\begin{equation}
    B_1,B_2\in\mathrm{End}(V)\;,\quad I\in\mathrm{Hom}(W,V)\;,\quad J\in\mathrm{Hom}(V,W)\;,
\end{equation}
with the moment maps
\begin{equation}
    \mu_{\mathbb{C}}=[B_1,B_2]+IJ\;,\quad\mu_{\mathbb{R}}=\left[B_1,B_1^{\dagger}\right]+\left[B_2,B_{2}^{\dagger}\right]+II^{\dagger}-J^{\dagger}J\;.
\end{equation}
The Higgs branch is $\mathcal{X}=\{\mu_{\mathbb{C}}=0,\mu_{\mathbb{R}} =\zeta_\mathbb{R}\}/\mathrm{U}(v)=:\mathcal{M}(v,w)$, which is the moduli space of $v$ instantons of $\mathrm{U}(w)$ gauge theory on $\mathbb{C}^2$.

The torus acting on $\mathcal{X}$ is $T=\mathsf{A}\times\mathrm{U}(1)_{\delta}\times\U(1)_{\epsilon}$, where $\mathsf{A}$ is the maximal torus of the flavour symmetry\footnote{The global $\mathrm{U}(1)$ can be absorbed into a gauge transformation, so only $\mathsf{A}/\mathrm{U}(1)$ would be physically relevant.}. Moreover, $\mathrm{U}(1)_{\delta}$ is the flavour symmetry that rotates $B_1,B_2$ by weights $\pm\delta=\pm \frac{1}{2}(\varepsilon_2-\varepsilon_3)$ respectively, and  $\mathrm{U}(1)_{\epsilon}$ is the anti-diagonal part of the $\SU(2)_H\times\SU(2)_C$ R-symmetry\footnote{Note that $\mathrm{U}(1)_{\epsilon}$ is not a flavour symmetry. In fact, it only commutes with one $\mathcal{N}=2$ subalgebra.}, which rotates $B_1,B_2$ simultaneously with weight $\epsilon/2 = (\varepsilon_2+\varepsilon_3)/2$. The infinitesimal action on the fields is
\begin{equation}\label{equivariant_action_DN}
    \delta_{(a,\delta,\epsilon)}(B_1,B_2,I,J)= (\varepsilon_2B_1,\varepsilon_3B_2,-Ia,aJ+(\varepsilon_2+\varepsilon_3)J)\;,\quad a=\mathrm{diag}(a_1,...,a_w)\;.
\end{equation}

Let us list some important parameters that will play key roles in the DN construction:
\begin{itemize}
    \item \textbf{Masses of the scalars:} Open a background vector multiplet of $\mathsf{A}$. There are three real scalars in this multiplet. Consider the $\U(1)_C\subset\SU(2)_C$ in the Coulomb branch R-symmetry. The real scalar neutral under $\U(1)_C$ has a real mass $m\in\mathrm{Lie}(\mathsf{A})_{\mathbb{R}}$. The remaining two form a complex scalar charged under $\U(1)_C$ with a complex mass $m_{\mathbb{C}}$. In the $\mathcal{N}=2$ language, they are the scalars in the $\mathcal{N}=2$ vector multiplet and adjoint chiral multiplet respectively.

    \item \textbf{Equivariant parameters:} Open a flat holonomy of $T$ on $E_{\tau}$. As we shrink $E_{\tau}$ to zero size, they become complex numbers $\varsigma=(a,\delta,\epsilon)\in \mathrm{Lie}(T)_{\mathbb{C}}$.
\end{itemize}
In addition, $\epsilon\neq0$ would reduce the number of supercharges from 8 to 4, and the parameters with $\U(1)_{\epsilon}$ charges ($m_\mathbb{C}$ and $\zeta_{\mathbb{C}}$) are set to zero.

\paragraph{The rational case} As we take the rational limit $E_{\tau}\to\text{pt}$, we obtain an $\mathcal{N}=4$ gauged SQM. This corresponds to the standard stable envelope (i.e., the rational case). The 3d $\mathcal{N}=4$ vector multiplet gives rise to a 1d vector multiplet (containing a gauge field, a real scalar, and a complex scalar coming from the two components of the gauge field along $E_{\tau}$) and an adjoint chiral multiplet $\Phi$. The hypermultiplet gives chiral multiplets $B_1,B_2,I,J$ with superpotential $\mathcal{W} = \tr \Phi \mu_{\mathbb{C}}$. The background 3d $\mathcal{N}=4$ vector multiplet of the flavour symmetry $\mathsf{A}$ has a similar structure. In particular, it includes one real scalar $m$ and two complex scalars $\varsigma$, $m_{\mathbb{C}}$, where $m_{\mathbb{C}}$ is set to be 0. In the low-energy limit, it becomes an SQM with target space $\mathcal{X}=\mathcal{M}(v,w)$. The wavefunctions are differential forms on $\mathcal{X}$, and the supercharge picked by DN is
\begin{equation}
    \mathcal{Q}_{\mathrm{DN}} = \ee^{-h}\left( \d - \iota_{V_\varsigma} \right) \ee^{h} = \d+ \d h\wedge -\iota_{V_\varsigma}\;,\quad h:= \langle m,\mu_{\mathsf{A}}\rangle\;,\quad (\mathcal{Q}_{\mathrm{DN}})^2 = -\mathscr{L}_{V_\varsigma}\;.
\end{equation}
Here, $\mathscr{L}$ is the Lie derivative. Moreover, $V_\varsigma$ is the vector field generated by $\varsigma$ on $\mathcal{X}$, and $\mu_\mathsf{A}$ is the moment map of $\mathsf{A}$. Note that the real mass $m$ only enters through the Morse deformation term $\ee^h$ while $\varsigma$ enters through the Killing vector.

The hyperplanes defined by $\langle m,\alpha_m\rangle=0$, where $\alpha_m$ runs over the $\mathsf{A}$-weights of the tangent spaces at $\mathcal{X}^{\mathsf{A}}$, divide $\mathrm{Lie}(\mathsf{A})_{\mathbb{R}}$ into different chambers. A careful study of the ground states of this model shows that when $m$ is in a chamber so that all directions charged under $\mathsf{A}$ are massive, the space of ground states would be given by $H_T^*\left(\mathcal{X}^{\mathsf{A}}\right)$. On the other hand, the space of ground states would be $H_T^*(\mathcal{X})$ in the degenerate case $m=0$. This suggests that the map $\mathrm{Stab}_{\mathfrak{C}}$ can be described as a map from the vacua at $m\in\mathfrak{C}$ to the vacua at $m=0$. This is what was proposed in \cite{Dedushenko:2021mds}. More concretely, the real mass depends on the time direction, i.e., $m=m(s)$, and an auxiliary field of the background vector multiplet is opened:
\begin{equation}\label{DN_D_background_janus}
    D = \partial_sm(s)\;,
\end{equation}
so that the variation of the gaugino vanishes for half of the supercharges (including $\mathcal{Q}_{\mathrm{DN}}$):
\begin{equation}\label{DN_var_of_gaugino}
    \delta \lambda \propto D-\partial_s m=0\;.
\end{equation}
The auxiliary fields couple to the matter fields through the moment map, and hence the Hamiltonian is modified to 
\begin{equation}
    H_{\mathrm{DN}}(s) =  \frac{1}{2}\left\{\mathcal{Q}_{\mathrm{DN}}(s),\mathcal{Q}_{\mathrm{DN}}^{\dagger}(s)\right\} + \langle\partial_s m, \mu_{\mathsf{A}} \rangle\;.
\end{equation}
Take $m(-\infty)$ to be in the chamber $\mathfrak{C}$ and $m(+\infty)=0$. The (adiabatic) Hamiltonian evolution $U_{\mathfrak{C}}=\mathcal{P}\exp\left(-\int\d s\,H_{\mathrm{DN}}(s)\right)$ then gives a map from $H_T^*\left(\mathcal{X}^{\mathsf{A}}\right)$ to $H_T^*(\mathcal{X})$. It was argued in \cite{Dedushenko:2021mds} that
\begin{equation}
    \mathrm{Stab}_{\mathfrak{C}} = U_{\mathfrak{C}}\;. 
\end{equation}
In this way, one may further identify $R_{\mathfrak{C_2}\gets\mathfrak{C_1}} $ as the adiabatic evolution from $m(-\infty)\in \mathfrak{C}_1$ to $m(+\infty)\in \mathfrak{C}_2$.

\paragraph{The elliptic case} The general case corresponds to the elliptic stable envelope \cite{Aganagic:2016jmx} (where the K-theoretic one is the trigonometric limit). Schematically, we may treat the corresponding 3d SQFT as the SQM above with target space $\operatorname{Map}(E_{\tau},\mathcal{X})$. In addition, we can also introduce a flat background connection $A^{\mathrm{top}}$ on $E_\tau$ for the topological symmetry $U(1)_{\mathrm{top}}$, which has no counterpart in the rational case. For the ADHM theory, the centre of $G=\U(v)$ is a single $\U(1)$, so there is one $\U(1)_{\mathrm{top}}$. Its current is $\star\tr\frac{F}{2\pi}$, and its charge is the vortex number\footnote{Note that this is not the instanton number, which is the rank of $G$.} $\int\tr\frac{F}{2\pi}$, and $A^{\mathrm{top}}$ couples through $\frac{\ii}{2\pi}\int A^{\mathrm{top}}\wedge\tr F$. Its holonomies along the two cycles of $E_\tau$ combine into one K\"ahler parameter $z_{\mathrm{K}} \in \mathrm{Pic}(\mathcal{X})\otimes E_{\tau}^{\vee}$.

\paragraph{A brane construction} A Type IIA realisation of the above theory was also given in \cite{Dedushenko:2021mds}. Take the spacetime to be $\mathbb{R}_{s}\times E_{\tau}\times \mathbb{R}^3\times\mathrm{S}$ (in the large radius limit of $\mathrm{S}$), with $v$ D2-branes along $\mathbb{R}_s\times E_{\tau}$ and $w$ D6-branes along $\mathbb{R}_s\times E_{\tau}\times\mathrm{S}$. Different choices of $\mathrm{S}$ give rise to different quiver gauge theories. For example, $\mathrm{S}=\mathbb{C}^2$ corresponds to the ADHM theory, and $\mathrm{S}=\mathbb{C}^2/\Gamma$ corresponds to the McKay quiver gauge theory. Moreover, $A^{\mathrm{top}}$ can be identified with the $C_1$ field on D2, and its coupling to $\star F$ is the standard Wess--Zumino coupling on D2.

For our purpose here, we recall that the D2-D6 system can be related to the D0-D4 system by T-dualities along $E_{\tau}$. Then the D2 become D0 along $\mathbb{R}_s$, and the D6 become D4 along $\mathbb{R}_s\times\mathrm{S}$. The holonomies of $C_1$ along the cycles $A$, $B$ of $E_\tau$ would become holonomies of the T-dual $C_1$ along $\widetilde{B}$, $\widetilde{A}$ of $\widetilde{E}_{\tau'}$, with the two cycles exchanged. Note that the dual torus $\widetilde{E}_{\tau'}$ would reduce to $\mathbb{C}^{\times}$ or $\mathbb{C}$ as one or two cycles shrink to zero size.

\paragraph{Generalisations to $\mathfrak{gl}_K$} In the $\mathfrak{gl}_K$ case, the above discussions would still apply with a generalisation to $\mathrm{S}=\mathbb{C}^2/\mathbb{Z}_K$. Now, we have a necklace quiver with the gauge group $\prod\limits_{i\in\mathbb{Z}_K}\U(v_i)$ and the flavour group $\prod\limits_{i\in\mathbb{Z}_K}\U(w_i)$. The Chan--Paton spaces decompose as $V=\bigoplus\limits_iV_i$ and $W=\bigoplus\limits_iW_i$. The matter content is given by
\begin{align}
    &B_1\in\bigoplus_i\mathrm{Hom}(V_i,V_{i+1})\;,\quad B_2\in\bigoplus_i\mathrm{Hom}(V_{i+1},V_i)\;,\quad\Phi\in\bigoplus_i\mathrm{End}(V_i)\;,\nonumber\\
    &I\in\bigoplus_i\mathrm{Hom}(W_i,V_i)\;,\quad J\in\bigoplus_i\mathrm{Hom}(V_i,W_i)\;,
\end{align}
with the moment maps
\begin{align}
    &(\mu_{\mathbb C})_i=B_1^{(i-1)}B_2^{(i-1)}-B_2^{(i)}B_1^{(i)}+I_iJ_i\;,\nonumber\\
    &(\mu_{\mathbb R})_i=B_1^{(i-1)}B_1^{(i-1)\dagger}-B_1^{(i)\dagger}B_1^{(i)}+B_2^{(i)}B_2^{(i)\dagger}-B_2^{(i-1)\dagger}B_2^{(i-1)}+I_iI_i^\dagger-J_i^\dagger J_i=\zeta_i1_{V_i}\;.
\end{align}

Each gauge node $\U(v_i)$ now has a corresponding topological symmetry $\U(1)_i$, whose background field $A^\text{top}_i$ couples through $\frac{\ii}{2\pi}\int A^\text{top}_i\wedge\tr F_i$. In the elliptic case, the holonomies $\Theta_i^A=\oint_AA^\text{top}_i$ and $\Theta_i^B=\oint_BA^\text{top}_i$ along the two cycles of $E_\tau$ combine into the K\"ahler parameter of each gauge node:
\begin{equation}
    z_{\mathrm{K},i}=\frac{1}{2\pi}\left(\Theta_i^A-\tau'\Theta_i^B\right)\;,\quad z_{\mathrm{K}}=\sum_iz_{\mathrm{K},i}\frac{\tr F_i}{2\pi}\;,
\end{equation}
where $\tau'$ is the modulus of the dual torus $\widetilde{E}_{\tau'}$. For $K=1$, this is the single K\"ahler parameter of the ADHM theory above.

In the brane construction, these background fields come from the RR fields. On the D0-D4 side, a fractional D0-brane on the $i^\text{th}$ gauge node\footnote{For the $0^\text{th}$ node, there is no such vanishing cycle. The corresponding fractional D0-brane comes from a D0 bound to a negatively charged D2 wrapping $\Sigma_1+\dots+\Sigma_{K-1}$. Therefore, $A^\text{top}_0=C_1-\sum\limits_{i\geq1}\int_{\Sigma_i}C_3$. This corresponds to the affine root $\alpha_0=\delta-\sum\limits_{i\geq1}\alpha_i$ in the root system.} comes from the fractional D2-brane wrapping the vanishing cycle $\Sigma_i$ for $i\geq1$. It couples to the 3-form via $\int_{\mathbb{R}_s\times\Sigma_i}C_3$ and is charged under $A^\text{top}_i=\int_{\Sigma_i}C_3$. A regular D0-brane, which carries one unit of charge on every node, only couples to the RR 1-form $C_1=\sum\limits_iA^\text{top}_i$ as in the $\mathfrak{gl}_1$ case. Since the holonomies along the $A$- and $B$-cycles become those along the $\widetilde{B}$- and $\widetilde{A}$-cycles of $\widetilde{E}_{\tau'}$, we have
\begin{equation}\label{glK_RR_holonomies}
    \oint_{\widetilde{A}}C_1=\sum_i\Theta_i^B\;,\quad\oint_{\widetilde{B}}C_1=\sum_i\Theta_i^A\;,\quad\oint_{\widetilde{A}\times\Sigma_i}C_3=\Theta_i^B\;,\quad\oint_{\widetilde{B}\times\Sigma_i}C_3=\Theta_i^A\quad(i\geq1)\;.
\end{equation}
In particular, when a fractional D0-brane on the $i^\text{th}$ node winds once around $\widetilde{A}$ (resp.~$\widetilde{B}$), its coupling contributes the phase $\ee^{\ii\Theta_i^B}$ (resp.~$\ee^{\ii\Theta_i^A}$).

The trigonometric case can be recovered by reducing the $B$-cycle on the D2-D6 side, or equivalently, by decompactifying $\widetilde{B}$ so that $\widetilde{E}_{\tau'}$ becomes $\mathbb{C}^\times$. The 3d $\mathcal{N}=4$ theory then reduces to a 2d theory on $\mathbb{R}_s\times S^1_A$, and only the holonomies along $B$, or equivalently, along $\widetilde{A}$, remain. Writing $\Theta_i:=\Theta_i^B$, the coupling of $A^\text{top}_i$ reduces to the 2d $\theta$-term:
\begin{equation}
    \frac{\ii}{2\pi}\sum_i\Theta_i\int\tr F_i\;.
\end{equation}
The slope of the K-theoretic stable envelope is the vector formed by $\Theta_i/(2\pi)$ \cite{Dedushenko:2021mds}.

We summarise the correspondence of the parameters for general $K$ in \cref{tab:dn-parameters}.
\begin{longtable}{%
>{\raggedright\arraybackslash}p{\dimexpr\textwidth*23/100-2\tabcolsep\relax}
>{\raggedright\arraybackslash}p{\dimexpr\textwidth*42/100-2\tabcolsep\relax}
>{\raggedright\arraybackslash}p{\dimexpr\textwidth*35/100-2\tabcolsep\relax}}
\hline
Parameters & D2-D6 picture & D0-D4 picture \\ \hline
Gauge group $\prod\limits_{i\in\mathbb{Z}_K}\U(v_i)$ & $v_i$ fractional D2-branes of type $i$ along $\mathbb{R}_s\times E_\tau$ (Chan--Paton factor in the irrep $\rho_i$ of $\mathbb{Z}_K$) & $v_i$ fractional D0-branes of type $i$ \\ \hline
Flavour group $\prod\limits_{i\in\mathbb{Z}_K}\U(w_i)$ & $w_i$ D6-branes whose gauge field has holonomy $\rho_i$ along $S^3/\mathbb{Z}_K$ at the infinity of $\mathrm{S}$ & $w_i$ D4-branes with the same holonomy \\ \hline
Real mass $m\in\mathrm{Lie}(\mathsf{A})_{\mathbb{R}}$, $\mathsf{A}\subset\prod\limits_i\U(w_i)$ & Positions of the D6s in $\mathbb{R}^3$ along the rotation axis of $\U(1)_\epsilon$ & Positions of the D4s along the same axis \\ \hline
Complex mass $m_{\mathbb{C}}=0$ & Positions of the D6s in the plane of $\mathbb{R}^3$ perpendicular to the axis of $\U(1)_\epsilon$ & Positions of the D4s in the same plane \\ \hline
Equivariant parameter $\varsigma$ & Wilson loops of the D6 worldvolume gauge fields around the two cycles of $E_\tau$ & Positions of the D4s on the dual torus \\ \hline
$\epsilon$, $\delta$ & Flat connections of $\U(1)_\epsilon$, $\U(1)_\delta$ along $E_\tau$; both commute with $\mathbb{Z}_K\subset\SU(2)$, and hence act on $\mathrm{S}=\mathbb{C}^2/\mathbb{Z}_K$ & Fluxtrap background of \cite{Hellerman:2011mv,Hellerman:2012zf}\footnote{In the D2-D6 picture, the flat connections geometrically give rise to the twists on the torus. For the twists along the two cycles, the T-dual background is expected to be (some generalisation of) the fluxtrap, and we leave the details to future work.}? \\ \hline
FI parameters, diagonal part $\zeta_0=\dots=\zeta_{K-1}$ & Self-dual $B$-field on $\mathrm{S}$ & Self-dual $B$-field on $\mathrm{S}$ \\ \hline
FI parameters, traceless part $\zeta_i-\overline{\zeta}_i$, $i=1,\dots,K-1$ & Kähler periods $\int_{\Sigma_i}\omega_I$ of the resolved $A_{K-1}$ singularity, where $\Sigma_i$ are the exceptional curves & Same \\ \hline
K\"ahler parameters $z_{\mathrm{K},i}$ & $\oint C_1$ and $\oint\int_{\Sigma_i}C_3$ along the $A$-, $B$-cycles in $E_\tau$ & $\oint C_1$ and $\oint\int_{\Sigma_i}C_3$ along the $\widetilde{B}$-, $\widetilde{A}$-cycles in $\widetilde{E}_{\tau'}$ \\ \hline
\caption{Parameters of the Dedushenko--Nekrasov construction in the two brane setups.}
\label{tab:dn-parameters}
\end{longtable}

\subsection{Connections of the Two Pictures from M-Theory}\label{twopictures}
We have reviewed in \cref{subsec:Review_of_5dCS} the M-theory origin of the 5d CS theory with (tilted) M5-branes. In \cref{sec:review_DN}, we have also recalled that the equivariant SQM in the DN construction can be realised in a D0-D4 system. The well-known relation between the $S^1$-reduction of M-theory and the D0-D4 system strongly suggests a direct connection between the two pictures. Since the MO $R$-matrix is uniquely fixed by its intertwining property, the agreement of the computations from the two pictures is naturally expected.
\begin{tcolorbox}
    The crossing surface defects in the 5d CS theory and the mass Janus interface in the DN construction are two weak coupling computations of the same protected amplitude in the twisted, $\Omega$-deformed M-theory. This amplitude is the evolution operator of two M5-branes exchanging their order along $\mathbb{R}_t$.
\end{tcolorbox}

Again, let us start with the $\mathfrak{gl}_1$ case. The generalisation to $\mathfrak{gl}_K$ is straightforward, and we will comment on this below. The configuration of two crossing M5-branes\footnote{This picture can be generalised to the case with more M5-branes. However, crossings among more branes can always be decomposed into a series of crossings between two branes.} in M-theory admits two Type IIA reductions:
\begin{itemize}
    \item Reducing the Taub--NUT circle in $\mathrm{S}$ yields D4-branes intersecting a D6-brane, where the amplitude is computed by the 5d CS theory.
    \item Reducing the angular circle $S^1\subset\mathbb{C}_{X}^\times$ yields D0-branes bound to two D4-branes, where it is computed by the ADHM theory with a mass Janus interface.
\end{itemize}
We will see that there is a correspondence given by
\begin{equation}
    \text{Crossing M5}\leftrightarrow\text{mass Janus interface}\;,\quad t_1-t_2\leftrightarrow m_{\mathbb{R}}\;,\quad P_{12}\leftrightarrow-a,\quad\varepsilon_1 \leftrightarrow-\epsilon\;.
\end{equation}
Under this dictionary, we have
\begin{equation}\label{eq:main_conj}
  R_+(u;\varepsilon_1)=U_{\mathfrak{C}_-\leftarrow\mathfrak{C}_+}(a;\epsilon)\Big|_{a=\kappa u,\,\epsilon=-\varepsilon_1}
\end{equation}
as operators on $\mathcal{F}_1(u_1)\otimes\mathcal{F}_2(u_2)\cong\bigoplus\limits_vH^*_T\left(\mathcal{M}(v,2)^\mathsf{A}\right)$. Here, $R_+$ means the tilt $\lambda>0$.

Now, let us provide some evidence of the correspondence. In summary, we have the following arguments.
\begin{enumerate}
    \item We shall first show that, with the $\Omega$-deformation turned off, the configuration of one tilted and one horizontal M5-brane reduces, upon compactification along $S^1\subset\mathbb{C}^\times_X$, to the $\mathcal{N}=4$ SQM with the mass Janus interface in \cref{sec:review_DN} at $\epsilon=\delta=0$. We shall also show that the supercharge preserved by this configuration coincides with the one that was used for twisted supergravity in \cite{Costello:2016nkh}.
    \item We propose that, with an (appropriately defined) $\Omega$-deformation turned on\footnote{The $\Omega$-deformation may or may not be those defined in \cite{Costello:2016nkh} or \cite{Dedushenko:2023qjq}. Their equivalence is still not clear, but we expect a unified definition that correctly works for both reductions.}, the same compactification yields the equivariant SQM in \cref{sec:review_DN}, and that the torus action generated by $\mathcal{Q}_{\mathrm{red},\Omega}^2$ in the SQM is precisely the geometric action $\varepsilon\cdot\mathrm{J}=\varepsilon_1\mathrm{J}_1+\varepsilon_2\mathrm{J}_2+\varepsilon_3\mathrm{J}_3$ of the $\Omega$-background in M-theory. More precisely, we have
    \begin{equation}
        (\mathcal{Q}_{\mathrm{red},\Omega})^2=a\mathrm{J}_{\mathsf{A}}+\epsilon\mathrm{J}_{\epsilon}+\delta\mathrm{J}_\delta\;.
    \end{equation}
    The first term, which is already present at $\varepsilon=0$, comes from the separation of the two M5-branes in $\mathbb{C}_P$. The remaining two terms are identified with $\varepsilon\cdot\mathrm{J}$. On the 5d CS side, we expect that (a modified version of) Costello's arguments would hold in this configuration and (at least to the $\varepsilon_1$-order) would give the 5d CS theory with two chiral defects considered in this paper.
    \item We shall identify various parameters in the 5d CS theory with those in the DN construction. As a non-trivial consistency check, we shall discuss how the twist parameters $\theta$ introduced above may originate from the DN construction via this correspondence.
\end{enumerate}

In the following discussions on Step 1 and 2, we shall mainly focus on the rational case, where the D0- and D4-branes sit in the non-compact $\mathbb{C}_P$, and the D0-D4 system reduces to the ADHM quantum mechanics. In the trigonometric and elliptic cases, $\mathbb{C}_P$ becomes $\mathbb{C}^\times$ and $E_{\tau}$ respectively, and the open strings winding around the compact directions must be kept. Following \cite{Taylor:1996ik}, they can be included by placing infinitely many copies on the covering space with a quotient by the lattice of periods. We expect the argument to extend in this way, but we shall not expound the details here.

\begin{figure}[htbp]
    \centering
    \includegraphics[width=\linewidth]{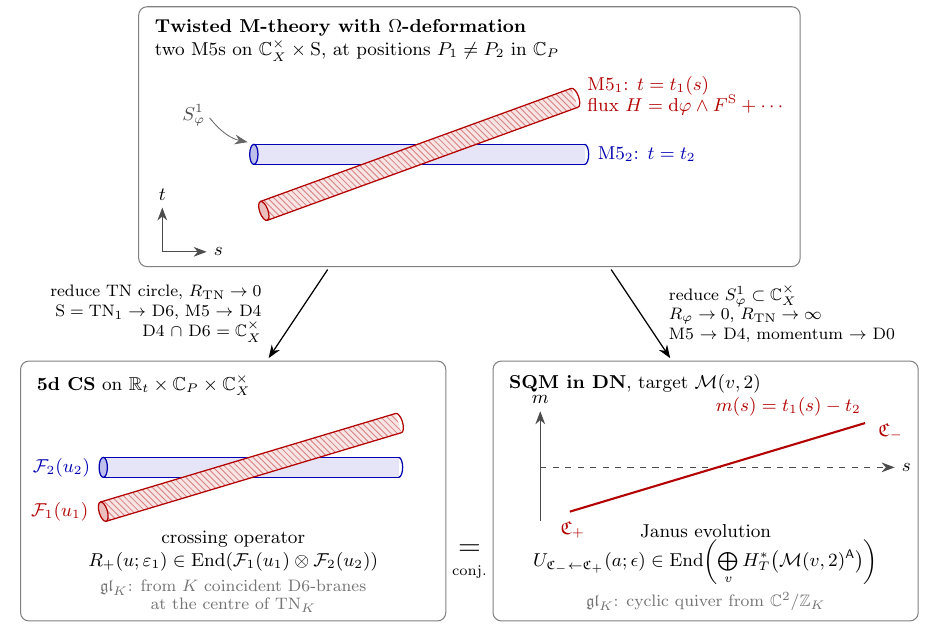}
    \caption{The physical realisations reduced from the configuration in M-theory. Top: Two M5-branes wrap $\mathbb{C}_X^\times\times\mathrm{S}$ (drawn as tubes, whose circle is $S^1_\varphi$) at different points in $\mathbb{C}_P$. Here, M5$_1$ is tilted with $t=t_1(s)$, and carries the worldvolume flux $H=\d\varphi\wedge F^{\mathrm{S}}+\cdots$. Left: Reducing the Taub--NUT circle gives two crossing surface defects in the 5d CS theory. Right: Reducing $S^1_\varphi$ gives the SQM in the DN construction, where the tilt becomes the mass profile $m(s)$, and the flux becomes the D-term $D=\partial_sm(s)$.}
\label{fig:two_reductions}
\end{figure}

An illustration of the correspondence and the physical interpretation can be found in \cref{fig:two_reductions}, where we start from M-theory and get the 5d CS theory and the SQM via different reductions. Although this is not the main focus of this paper, we remark that there is also a Type IIB construction that can be connected to both pictures. By taking the T-duality along the $S^1_\varphi$ direction and the S-duality on the left realisation in \cref{fig:two_reductions}, we can obtain a necklace configuration of the D1-D3-NS5 system. This can also be obtained from the right realisation in \cref{fig:two_reductions} by taking the T-duality along the $S^1_\text{TN}$ direction. In this Type IIB setting, the MO $R$-matrix may then be interpreted as the exchange of two D3-branes along the $\mathbb{R}_t$ direction.

\subsubsection{The Reduction of M-Theory with M5-Branes}\label{reduction}
We first review the familiar situation where the  M5-branes are parallel. Consider the M-theory on the background $\mathbb{R}_t\times \mathbb{C}_P\times\mathbb{C}_X^\times\times\mathbb{C}\times \mathrm{S}$ with $\mathbb{C}_X^{\times}=\mathbb{R}_s\times S^1_{\varphi}$ and $\mathrm{S}\cong\mathbb{C}^2$, where we shall take the limit $R_{\mathrm{TN}}\to \infty$ in this reduction\footnote{The discussion in this part is standard and can be found in various literature, such as \cite{Berkooz:1996is,Douglas:1995bn,Kim:2011mv}. Nevertheless, we shall include it here for completeness.}. Now, let the two M5-branes wrap $\mathbb{C}_{X}^\times\times\mathrm{S}$ and localise in the other five directions $\mathbb{R}_t\times \mathbb{C}_P\times\mathbb{C}_{\varepsilon_1}$ at $(t_i,P_i,z_i)$ with $i=1,2$. Take $S^1_{\varphi}$ to be the M-theory circle with the limit $R_{\varphi}\to0$. Then we have the weakly coupled Type IIA string theory \cite{Witten:1995ex,Townsend:1995kk}:
\begin{itemize}
    \item The M5 wrapping $S^1_{\varphi}\subset\mathbb{C}_{X}^\times$ become D4 with wrapping $\mathbb{R}_s\times \mathrm{S}$.
    \item The $v$ units of momenta along $S^1_{\varphi}$ become $v$ D0, and $s$ becomes the Euclidean time of worldlines of the D0.
    \item The M2 wrapping $S^1_{\varphi}$ become fundamental strings.
\end{itemize}
In the limit $R_{\varphi}\to0$, the string coupling $g_s\propto R_{\varphi}^{3/2}$ goes to zero, and the closed strings decouple. We further take the field theory limit with the parameters of the D0 quantum mechanics fixed. The fields on the D4-branes are frozen as background fields, leaving the light degrees of freedom from the open strings ending on the D0-branes. Therefore, the states on $2$ parallel M5 with momentum $v$ become the D0-D4 bound states with $v$ D0 and $2$ D4. The D0-branes preserve 16 supercharges satisfying $\ii\gamma^{x_X}\gamma^{y_X}\psi=-\psi$, i.e., $r_X=+$. The D4-branes preserve the 16 supercharges satisfying $\ii\gamma^{x_X y_X}\gamma^{x_2y_2}\gamma^{x_3y_3}\psi=\psi$, i.e., $r_Xr_2r_3=+$. Therefore, the D0-D4 system preserves 8 supercharges:
\begin{equation}\label{Eight_supercharges}
    |r_P,+;r_1,r,r\rangle\;,\quad r_P,r_1,r=\pm\;.
\end{equation}
This is precisely the D0-D4 system discussed at the end of \cref{sec:review_DN} with $\mathbb{R}^3=\mathbb{R}_t\times \mathbb{C}_{\varepsilon_1}$. Here, $\mathbb{R}_t$ is the rotation axis of $\U(1)_{\epsilon}$, and $\mathbb{C}_P$ is the dual torus in the rational limit. Its low-energy theory is the ADHM theory with target $\mathcal{M}(v,2)$.

Let us also recall how the fields and the parameters in this SQM can be realised in string theory. The D0-D0 strings give
\begin{equation}
    \text{vec}:\,A_s\;,\underbrace{X^t,\sigma,\Phi}_{\substack{\text{positions in}\\\mathbb{R}_t,\mathbb{C}_P,\mathbb{C}_{\varepsilon_1}}}\quad\text{hyper}:\,\underbrace{B_1, B_2}_{\substack{\text{positions}\\\text{in }\mathrm{S}}}\;.        
\end{equation}
The D0-D4 strings give $(I,J)$, and the D4-D4 strings give the background $\U(2)$ vector multiplet, whose scalars are the positions of the D4-branes:
\begin{equation}
    t_{\text{D4-D4}} = \operatorname{diag}(t_1,t_2)\;,\quad P_{\text{D4-D4}} = \operatorname{diag}(P_1,P_2)\;,\quad z_{\text{D4-D4}} = \operatorname{diag}(z_1,z_2)\;.   
\end{equation}

\paragraph{Tilted M5} Now, let the height of the first M5 vary with respect to $s$ so that $t_1=t_1(s)$, and the second M5 remains horizontal at $t_2$. After reducing $S^1_\varphi$, the background parameter $t_1(s)-t_2$ seen by the D0-branes becomes time-dependent. In what follows, we shall argue that we must open a flux on the D4-branes to preserve supersymmetries on such a D0-D4 system. This gives exactly the Janus background \eqref{DN_D_background_janus}. We shall also argue that this Janus background is the only effect as this tilting angle must be of $\alpha'$-order, and hence all the other effects are suppressed in the limit $\alpha'\to0$. 
 
To the leading order in $\alpha'$, the bulk theory on a D4-brane is a 5d SYM. The variation of its gaugino is
\begin{equation}
    \delta_\psi\lambda = \left( \gamma^{\mu} \gamma_I \partial_{\mu} Y^I +\frac{1}{2}F^{\mathrm{S}}_{\mu\nu}\gamma^{\mu\nu} \gamma^{\varphi} \right)\psi\;,
\end{equation}
where $Y_I$ are the transverse directions of the D4, and $\psi$ are valued in the eight supercharges of \eqref{Eight_supercharges}. Using $\partial_sY^t=\dot{t}_1$ (where the dot means the derivative with respect to $s$), we obtain 
\begin{equation}\label{D4_gaugino_variation}
    \delta_\psi\lambda = \gamma^s\left(r_Pr_1\dot{t}_1 -r F^{\mathrm{S}}_{\mathrm{sd}}\right)\psi\;,
\end{equation}
where $F^{\mathrm{S}}_{\mathrm{sd}}:=F^{\mathrm{S}}_{x_2y_2}+F^{\mathrm{S}}_{x_3y_3}$ is the self-dual flux on $S\cong \mathbb{C}_{\varepsilon_2}\times\mathbb{C}_{\varepsilon_3}$. Therefore, there are at most 4 preserved supercharges, which are
\begin{equation}\label{two_choices}
    \begin{cases}
        \{|r_P,+;r_1,r,r\rangle|\,r_Pr_1r=+\}\;,&F^{\mathrm{S}}_{\mathrm{sd}}=\dot{t}_1\;,\\
        \{|r_P,+;r_1,r,r\rangle|\,r_Pr_1r=-\}\;,&F^{\mathrm{S}}_{\mathrm{sd}}=-\dot{t}_1\;.
    \end{cases}
\end{equation}
Comparing \eqref{DN_var_of_gaugino} and \eqref{two_choices} with \eqref{D4_gaugino_variation}, we find that $D=F_{\mathrm{sd}}^{\mathrm{S}}$ if $r_Pr_1r=+$ is chosen\footnote{This identification can also be verified from their quantum numbers: $D$ is a scalar on the D0 worldline, which is a singlet under the transversal $\SO(5)$ and a triplet under the $\SU(2)$ R-symmetry. The only such bosonic field on D4 is $F_{\mathrm{sd}}^{\mathrm{S}}$.}. We shall keep this choice in the following discussion.

To explain why there are no other effects from tilting the branes (such as modifications on the superpotential or other terms), notice that the tilting angle and the flux in string units are both of $\alpha'$-order. Since $x^t=2\pi\alpha't_1$, the slope of the tilted D4 is $\d x^t/\d s=2\pi\alpha'\dot{t}_1$, and likewise $2\pi\alpha'F^{\mathrm{S}}_{\mathrm{sd}}=2\pi\alpha'\dot{t}_1$. Both would enter the open strings only through their boundary conditions, and only the mass formula $M^2=L_0/\alpha'$ can turn them into finite effects. The interaction vertices, which carry no factors of $1/\alpha'$, change only at $O(\alpha'\dot{t}_1)$. Therefore, in the limit $\alpha'\to0$, the only effects\footnote{More concretely, in the Dirichlet direction $x^t$, the string is stretched over $\Delta x=2\pi\alpha'(t_1-X^t)$, which adds $(\Delta x)^2/4\pi^2\alpha'$ to $L_0$, i.e., $(t_1-X^t)^2$ to $M^2$; the tilt only makes this $s$-dependent. Along $\mathrm{S}$, the string is Neumann at the D4 end and Dirichlet at the D0 end. Therefore, in the NS sector, the worldsheet fermions along $\mathrm{S}$ have zero modes, and the ground state is a spinor of $\SO(4)_\mathrm{S}$, whose two components $I$ and $J^\dagger$ carry spins $\pm\left(\frac{1}{2},\frac{1}{2}\right)$ in the planes $z_2$, $z_3$. The flux rotates the Neumann condition in the plane $z_k$ by $\theta_k\simeq2\pi\alpha'F_{x_ky_k}$ and shifts the modes of these zero modes by $\theta_k/\pi$. This changes their masses by $\alpha'\delta M^2=\mp(\theta_2+\theta_3)/2\pi$, i.e., $\delta M^2=\mp F_{\mathrm{sd}}^{\mathrm{S}}$ for $I$ and $J$. The resulting potential $F^{\mathrm{S}}_{\mathrm{sd}}\mu_1$ with $\mu_1=|J_1|^2-|I_1|^2$ is exactly the D-term coupling with $D=F_{\mathrm sd}^{\mathrm S}$ .}  would be the time dependence of $t_1(s)$ and the D-term $D=F^{\mathrm{S}}_{\mathrm{sd}}$ for the masses of the D0-D4 strings ending on the tilted D4.

\subsubsection{The Twist and the \texorpdfstring{$\Omega$-Deformation}{Omega-Deformation}}\label{twistOmega}
We have seen that 4 out of the 32 supercharges are preserved in the tilted D0-D4 system if we open $F^{\mathrm{S}}_{\mathrm{sd}}= \dot{t}_1$. Under $\varepsilon\cdot\mathrm{J}$ which rotates $\mathbb{C}_{\varepsilon_1}\times\mathbb{C}_{\varepsilon_2}\times\mathbb{C}_{\varepsilon_3}$ with weights $(\varepsilon_1,\varepsilon_2,\varepsilon_3)$, the supercharges have weights
\begin{align}
    &|+,+;+,+,+\rangle\;,\ \ |+,+;-,-,-\rangle:\quad\pm\frac{1}{2}(\varepsilon_1+\varepsilon_2+\varepsilon_3)\;,\\
    &|-,+;+,-,-\rangle\;,\ \ |-,+;-,+,+\rangle:\quad\pm\frac{1}{2}(\varepsilon_1-\varepsilon_2-\varepsilon_3)\;.
\end{align}
Hence, only the first two supercharges are preserved as we take $\varepsilon_1+\varepsilon_2+\varepsilon_3=0$. We denote them by $\mathcal{Q}_+$ and $\overline{\mathcal{Q}}_+$ respectively. Their anti-commutator (acting on open strings) is
\begin{equation}
    \left\{\mathcal{Q}_+,\overline{\mathcal{Q}}_+\right\}=\Delta P\;,
\end{equation}
where $\Delta P$ is the separation in $\mathbb{C}_P$ between the two endpoints of the open string. It is immediate to find that their combination $\mathcal{Q}_0=\mathcal{Q}_++\overline{\mathcal{Q}}_+$ is just $\psi_{M,0}$ used for twisting the M-theory in \cref{subsec:Review_of_5dCS}.

Let $\mathcal{Q}$ denote the $\Omega$-deformation of $\mathcal{Q}_0$, which is expected to square to $\mathcal{Q}^2=\Delta P+\varepsilon\cdot\mathrm{J}$. On the fields, $\Delta P$ is a gauge transformation by $-\sigma$ together with an $\mathsf{A}$-transformation by $-P_{\text{D4-D4}}=-\operatorname{diag}(P_1,P_2)$, i.e., $\Delta P=P_{\text{D4}}-P_{\text{D0}}$ on $I$ and $P_{\text{D0}}-P_{\text{D4}}$ on $J$, while $\varepsilon\cdot\mathrm{J}$ acts by rotations:
\begin{align}\label{geometry_equivariant_action}
    &\mathcal{Q}^2B_1 = -[\sigma,B_1]+\varepsilon_2B_1\;,\quad \mathcal{Q}^2B_2 = -[\sigma,B_2] +\varepsilon_3B_2\;,\quad \mathcal{Q}^2 \Phi = -[\sigma,\Phi]+\varepsilon_1\Phi\;,\nonumber\\
    &\mathcal{Q}^2I = -\sigma I+IP_{\text{D4-D4}}-\frac{\varepsilon_1}{2}I\;,\quad \mathcal{Q}^2 J = -P_{\text{D4-D4}}J+J\sigma-\frac{\varepsilon_1}{2}J\;.
\end{align}
The fields $\Phi$, $B_1$, $B_2$ are positions of the D0-branes (i.e., the lowest modes of the D0-D0 strings) and carry the weights of coordinates. The fields $I$, $J$ come from the D0-D4 strings, and $\varepsilon\cdot \mathrm{J}$ acts on them through the spin $\pm(1/2,1/2)$ of the D0-D4 ground states. Up to a gauge transformation (which changes the weights of $I,J$ from $(-1/2,-1/2)$ to $(0,-1)$), \eqref{geometry_equivariant_action} is torus action \eqref{equivariant_action_DN} in the DN construction. Moreover, comparing the $I$, $J$ terms with \eqref{equivariant_action_DN} identifies $a=-P_{\text{D4-D4}}$. In other words, we have $a_1-a_2=-P_{12}=\kappa u$. The weights of $B_1$, $B_2$ give $\epsilon=\varepsilon_2+\varepsilon_3=-\varepsilon_1$.

\paragraph{The correspondence with the DN construction} Comparing with \cref{sec:review_DN}, we can have a correspondence of the parameters in different physical pictures. This is summarised in \cref{tab:M5_DN}.
\begin{longtable}{lll}
\hline
M5-branes & D0-D4 & ADHM SQM \\ \hline
$v$ units of momenta along $S^1_\varphi$ & $v$ D0 & gauge group $\U(v)$ \\
two M5-branes & two D4s & flavour $\U(2)$ with $\mathsf{A}\cong\U(1)$ \\
height difference $t_1(s)-t_2$ & height difference $t_1(s)-t_2$ & real mass $m(s)$ \\
flux $H=\d\varphi\wedge F^{\mathrm{S}}+\cdots$ & flux $F^{\mathrm{S}}_{\mathrm{sd}}=\dot{t}_1$ on D4$_1$ & $D=\partial_s m$ \\
separation $-(P_1-P_2)$ & separation $-(P_1-P_2)$ & equivariant parameter $a_1-a_2$ \\
M5 at the origin of $\mathbb{C}_{\varepsilon_1}$ & D4 at the origin of $\mathbb{C}_{\varepsilon_1}$ & $m_{\mathbb{C}}=0$ \\
$-\varepsilon_1$, $\frac{1}{2}(\varepsilon_2-\varepsilon_3)$ & $-\varepsilon_1$, $\frac{1}{2}(\varepsilon_2-\varepsilon_3)$ & $\epsilon$, $\delta$ \\
$\psi_{M,0}$ & $\mathcal{Q}_++\overline{\mathcal{Q}}_+$ & $\mathcal{Q}_{\text{DN}}$ \\ \hline
\caption{Key parameters of the M5-brane/D0-D4 configuration and of the ADHM theory.}\label{tab:M5_DN}
\end{longtable}

\paragraph{The source of geometric twists} Now, we can also explain the source of the geometric twist parameters $\theta$ or $z_{\theta}$ we introduced in \cref{sec:trig_ell}. We have seen from the D0-D4 side that these twists correspond to the flat RR fields $C_1$ along $C_P$. Therefore, we can lift it into the M-theory where it becomes the Kaluza--Klein field along $S^1_{\varphi}$, which is part of the background metric. In fact, the metric on $\mathbb{R}_s \times S^1_{\varphi}\times C_P$ becomes
\begin{equation}
    |\d P|^2+ \d s^2 + (\d \varphi +C_1)^2 = |\d P|^2+|\d X|^2\;,\quad X = s + \ii \left( \varphi + \int_0^P C_1 \right)\;.
\end{equation}
We can take the flat representative of $C_1$ to be 
\begin{equation}\label{C1_flat_representative}
    C_1 =
    \begin{cases}
        2 \pi \theta \operatorname{Re} \frac{\d P}{\omega}\;, & \text{trigonometric}\;,\\
        \frac{2\pi }{\operatorname{Im}\tau} \operatorname{Im} \left( \overline{z}_{\theta} \frac{\d P}{\omega_1} \right)\;, & \text{elliptic}\;.
    \end{cases}
\end{equation}
Then in terms of $X$, the identification $(P,\varphi)\sim (P,\varphi+2\pi)\sim (P+\omega_j,\varphi)$ becomes
\begin{equation}
    (P,X)\sim (P,X+2\pi \ii)\sim (P+\omega_j,X+2\pi \ii \theta_j)\;,
\end{equation}
which is precisely $\Lambda$ we defined in \eqref{lattice_action_def_Lambda}. Upon the other reduction along the TN fibre, we then obtain a 5d CS theory on this quotient.

\subsubsection{Generalisations to \texorpdfstring{$\mathfrak{gl}_K$}{glK}}\label{glKunification}
The above discussions may be generalised to the $\mathfrak{gl}_K$ case with a few modifications. As discussed in \cite{Costello:2016nkh}, taking $\mathrm{S}$ to be the Taub--NUT space $\mathrm{TN}_K$ in the twisted M-theory with $\Omega$-deformation would give rise to the $\mathfrak{gl}_K$ 5d CS theory.

In the quiver quantum mechanics, besides the regular D0-branes from the momenta, we can also have fractional D0-branes with charges $\bm{v}=(v_0,\dots,v_{K-1})$. In the M-theory picture, these charges originate from the M2-branes wrapping the vanishing cycles $\Sigma_i$ of $\mathrm{S}=\mathrm{TN}_K$. Following the standard duality between M-theory and Type IIA string theory \cite{Witten:1995ex}, these M2-branes become the strings stretched between D6-branes\footnote{In the 5d CS theory, such M2 charges are carried by the off-diagonal $\mathfrak{gl}_K$ gluons.}.

For the M5-branes, they carry an extra label $l\in\mathbb{Z}_K$. This comes from the holonomy of the 2-form field $B$ of the M5-brane on $S^1_\varphi\times S^1_\text{TN}$ at the infinity of $\mathrm{S}$, where the TN circle $S^1_\mathrm{TN}$ is the fibre of the TN boundary $S^3/\mathbb{Z}_K$. More explicitly, we have $\exp\left(\ii\oint_{S^1_\varphi\times S^1_{\mathrm{TN}}}B\right)\bigg|_\infty=\ee^{2\pi\ii\,l/K}$. Upon reduction on $S^1_\varphi$, this becomes the holonomy of the D4 background gauge field at infinity. In other words, $\oint_{S^1_\varphi\times S^1_{\mathrm{TN}}}B=\oint_{S^1_{\mathrm{TN}}}A$. In the quiver quantum mechanics, this label $l$ determines which flavour node each D4-brane would sit in, where $w_l=1$ and all the other $w_i$ would vanish. The real mass parameter, which takes the value in the Cartan of the flavour symmetry, would still correspond to the height difference(s) of the M5-brane(s).

On the 5d CS side, the label $l$ is the fermion number on the surface defect mod $K$, and this deserves some more comments. Recall that the $K$ complex fermions $\Psi_x$ act on the Fock space $\mathcal{F}$. Their modes $a_{p,x}$, $a^\dagger_{p,x}$ generate the affine $\mathcal{W}$-algebra on the defect. In particular, the fermion number
\begin{equation}
    N=\sum_p\sum_x:a^\dagger_{p,x}a_{p,x}:
\end{equation}
commutes with the defect algebra. Therefore, the Fock space decomposes into different sectors based on $N$:
\begin{equation}
    \mathcal{F}=\bigoplus_{N\in\mathbb{Z}}\mathcal{F}_N\;,
\end{equation}
where $\mathcal{F}_N$ can be further written as $\mathcal{F}_N=\pi_N\otimes\varLambda_l$. Here, $\pi_N$ is the Fock module of the $\widehat{\mathfrak{u}}(1)$ current $\sum:\Psi^\dagger_x\Psi_x:$ with charge $N$, and $\varLambda_l$ is a level-one integrable $\widehat{\mathfrak{sl}}_K$ module. On a single M5-brane, this $\widehat{\mathfrak{sl}}_K$ module has the lowest weight state $a^\dagger_{-1/2,1}a^\dagger_{-1/2,2}\dots a^\dagger_{-1/2,l}|\varnothing\rangle$ (or acting $a_{1/2,x}$ on the vacuum state for negative $N$). Notice that all the states with $l$ distinct $a^\dagger_{-1/2,x}$ modes acting on the vacuum state lie in the same module. As a result, the $\widehat{\mathfrak{sl}}_K$ part only depends on $l\equiv N\;(\text{mod }K)$. This can also be seen as follows. The current $:\Psi^\dagger_1\dots\Psi^\dagger_K:$ is an $\SU(K)$ singlet with $\U(1)$ charge $K$ under the gauge group $\U(K)$. Its modes commute with $\widehat{\mathfrak{sl}}_K$ and would map $\mathcal{F}_N$ to $\mathcal{F}_{N+K}$. Therefore, these two sectors should have the same $\widehat{\mathfrak{sl}}_K$ module. In \cite{Costello:2016nkh}, the discussions were mainly about the $l=0$ sector. Therefore, a more rigorous treatment of the extension to general $l$ for the 5d CS theory would still require further investigations.

Moreover, the $\mathbb{Z}_K$ action acts trivially on the preserved supercharges. It also commutes with the tilt, the worldvolume flux on M5/D4, and the action $\varepsilon\cdot\mathrm{J}$. Therefore, we expect the above correspondence to extend to the $\mathfrak{gl}_K$ case with the MO $R$-matrix acting on $\bigoplus\limits_{\bm{v}}H^*_T\left(\mathcal{M}(\bm{v},\bm{w})^\mathsf{A}\right)$. This correspondence is summarised in \cref{tab:dictionary}.
{\renewcommand{\arraystretch}{1.2}
\begin{longtable}{>{\raggedright}p{6.2cm}>{\raggedright\arraybackslash}p{6.8cm}}
\hline
5d CS/M-theory & DN construction and quiver quantum mechanics \\ \hline
$\mathrm{S}=\mathrm{TN}_K$; reducing on the TN circle gives $K$ coincident D6-branes and the gauge algebra $\mathfrak{gl}_K$ & $\mathrm{S}=\mathbb{C}^2/\mathbb{Z}_K$; D-branes on it give the cyclic quiver of type $\widehat{A}_{K-1}$ with gauge group $\prod\limits_{i\in\mathbb{Z}_K}\U(v_i)$ \\
Momentum along $S^1_\varphi$ and M2-branes on the vanishing cycles $\Sigma_i$ of $\mathrm{TN}_K$ & Regular D0-branes and fractional D0-branes \\
$L_0$ eigenvalue and $\mathfrak{gl}_K$ Cartan charges & Dimension vector $\bm{v}=(v_0,\dots,v_{K-1})$ \\
Coincident centres of $\mathrm{TN}_K$ and the self-dual $B$-field & FI parameters $\zeta_0=\dots=\zeta_{K-1}>0$ \\
Radial time $s$ & Time $s$ \\
Relative $t$-translation of the two branes & Flavour torus $\mathsf{A}\cong\U(1)$ \\
Separation in $\mathbb{C}_P$: $P_1-P_2=-\kappa u$ & Equivariant parameter $a=\kappa u$ \\
Height difference $t_1-t_2$ & Real mass $m$ \\
Vertical order (M5$_1$ below) & Chamber ($\mathfrak{C}_+$) \\
M5 at the origin of $\mathbb{C}_{\varepsilon_1}$ & Complex mass $m_{\mathbb{C}}=0$ \\
$\varepsilon_1$ & $\epsilon=-\varepsilon_1$ \\
Tilted M5 & Mass Janus \\
Crossing operator $R_+$ of two defects & $U_{\mathfrak{C}_-\leftarrow\mathfrak{C}_+}=\operatorname{Stab}_{\mathfrak{C}_-}^{-1}\operatorname{Stab}_{\mathfrak{C}_+}$ \\ \hline
\caption{The dictionary between the 5d CS theory and the DN construction.}\label{tab:dictionary}
\end{longtable}
}

Let us also mention the physical origin of the geometric twists in the $\mathfrak{gl}_K$ case. We have seen from the D0-D4 side in \eqref{glK_RR_holonomies} that they correspond to the flat RR fields $C_1$ and $\int_{\Sigma_i}C_3$ along $C_P$. Lifting to M-theory, $C_1$ is again the Kaluza--Klein field along $S^1_{\varphi}$, and its flat representative \eqref{C1_flat_representative} gives rise to the twists $\theta_j$ as in the $\mathfrak{gl}_1$ case. The phase of a state with one unit of momentum along $S^1_\varphi$ under $\Lambda_j$ then comes from the phase picked up by a winding regular D0-brane.

Moreover, the 1-forms $\int_{\Sigma_i}C_3$ get lifted to $\int_{\Sigma_i}C^{(11)}_3$ for the 3-form $C^{(11)}_3$ in M-theory\footnote{More precisely, we have assumed that the NS-NS 2-form $B_2$ has no period on the vanishing cycles $\Sigma_i$. In other words, the second term vanishes in $\oint_{\gamma\times\Sigma_i}C^{(11)}_3=\oint_{\gamma\times\Sigma_i}C_3+\oint_\gamma C_1\int_{\Sigma_i}B_2$ for $\gamma=\widetilde{A},\widetilde{B}$. If this were not zero, then the W-boson would be massive and break the $\mathfrak{gl}_K$ symmetry.}. These periods are given by a flat background $\mathsf{a}=\operatorname{diag}(\mathsf{a}_1,\dots,\mathsf{a}_K)$ for the Cartan part of the gauge field along $C_P$:
\begin{equation}
    \int_{\Sigma_i}C^{(11)}_3=\mathsf{a}_i-\mathsf{a}_{i+1}\;,\quad i=1,\dots,K-1\;.
\end{equation}
We can take the flat representative of $\mathsf{a}$ to be
\begin{equation}
    \mathsf{a}_a =
    \begin{cases}
        2 \pi \lambda_a \operatorname{Re} \frac{\d P}{\omega}\;, & \text{trigonometric}\;,\\
        \frac{2\pi }{\operatorname{Im}\tau} \operatorname{Im} \left( \overline{z}_{a} \frac{\d P}{\omega_1} \right)\;, & \text{elliptic}\;,
    \end{cases}
\end{equation}
where $z_a=\lambda_a^{(2)}-\tau\lambda_a^{(1)}$. After removing this background by the Cartan gauge transformation $\exp\left(\ii\int_0^P\mathsf{a}\right)$, the identification $(P,X)\sim(P+\omega_j,X+2\pi\ii\theta_j)$ acts on the gauge field as
\begin{equation}
    A(t,P+\omega_j,X+2\pi\ii\theta_j)=g_jA(t,P,X)g_j^{-1}\;,\quad g_j=\exp\left(\ii\oint_{\omega_j}\mathsf{a}\right)=\operatorname{diag}\left(\ee^{2\pi\ii\lambda_1^{(j)}},\dots,\ee^{2\pi\ii\lambda_K^{(j)}}\right)\;.
\end{equation}
This is precisely the Cartan holonomy in \cref{glKtrigell}. Comparing with \eqref{glK_RR_holonomies}, the K\"ahler parameters of the quiver are identified as
\begin{equation}
    z_{\mathrm{K},0}=z_\theta+z_{K1}\;,\quad z_{\mathrm{K},i}=z_{i,i+1}\quad(i=1,\dots,K-1)\;.
\end{equation}
In the trigonometric case, only $\theta$ and $\lambda_a$ remain, and the slope is given by $(\theta+\lambda_{K1},\lambda_{12},\dots,\lambda_{K-1,K})$.

\paragraph{A remark on the scope of the picture} We remark that the above construction only applies to $\mathrm{S}= \mathrm{TN}_1/\mathbb{Z}_{K}\simeq \mathbb{C}^2/\mathbb{Z}_K$, which corresponds to the $\mathfrak{gl}_K$ gauge algebra on the 5d CS side and the affine A-type quiver on the DN side. We expect that our picture could be generalised to more generic $\mathrm{S}$ or even more general CY$_3$ manifolds that account for $\mathbb{C}_{\varepsilon_1}\times\mathrm{S}$. On the DN side, the string theory construction applies for generic $\mathbb{C}^2/\Gamma$ with $\Gamma$ being a finite subgroup of $\SU(2)$, which gives the quiver gauge theories of affine ADE type. On the other side, the construction by Costello only applies to the $\Gamma=\mathbb{Z}_K$ case, which gives the $\mathfrak{gl}_K$ 5d CS theory. We expect that this construction could be generalised to more general $\Gamma$ although the resulting theory may not be the 5d CS theory with other gauge algebras or even 5d CS theory.

\section*{Acknowledgement}
We are grateful to Meer Ashwinkumar, Saebyeok Jeong, Masahito Yamazaki, and Yehao Zhou for enjoyable discussions. JB would like to thank IBS-CGP for warm hospitality where part of the work was conducted. JB is supported by a National Research Foundation of Korea (NRF) grant funded by the Korean government (MSIT) (Grant No.~RS-2026-25604009). DZ was supported by FoPM, WINGS Program, the University
of Tokyo.

\paragraph{On the use of AI} The authors have used Claude and ChatGPT for assistance in computations, proofs, and exploring new ideas, from which the authors have also learnt many interesting physics and mathematics concepts. The authors take full responsibility for the content of the paper.

\appendix

\section{Existence of Classically Gauge-Invariant Tilted M5-Branes}\label{app:all_order_existence_of_tilted_brane}
In \cref{sec:5d_CS_Tilted_M5}, we argued that the naive minimal coupling is not gauge invariant for tilted M5-branes. We also introduced a correction term to fix the gauge invariance at $\kappa$-order. However, we did not discuss whether this process can be safely pushed to all orders.

In this appendix, we shall give an explicit construction of such a completely gauge invariant coupling of tilted M5-branes. However, we emphasise that this gauge invariant lift may be non-unique.

Consider the 5d CS theory with gauge group $\mathfrak{gl}_K$. We shall work in the BV formalism and denote the full BV superfield by
\begin{equation}
    \mathfrak{A}:= c+A+A^++c^{+}\;,\quad (\text{0-, 1-, 2-, 3-forms})\;.
\end{equation}
For simplicity, define 
\begin{equation}
    \varpi(a,b):= \frac{1}{4\pi^2\varepsilon_1}\int \d P \wedge \d X \wedge \mathrm{tr}(a\wedge b)\;. 
\end{equation}
Suppose that a brane at $\Sigma_0 =\{t=0,P=P_0\}$ is coupled to the bulk theory by a minimal coupling $S_{\text{brane}}^0$. Now, let us consider a tilted M5-brane $\Sigma_1= \left\{t=t_1\left(X,\overline{X}\right), P = P_0\right\}$ and find a gauge invariant coupling $S_{\mathrm{brane}}^1$. For this purpose, define the following functionals and generators:
\begin{equation}
    I_{t_1}:= \frac{1}{2}\varpi(\mathfrak{A}, t_1\iota_{\partial_t}\mathfrak{A})\;,\quad \Psi_{t_1}:= \{S_{\text{bulk}}, I_{t_1}\}_{\text{BV}} =\varpi(t_1 \iota_{\partial_t}\mathfrak{A}, \mathscr{F})\;,\quad F_{t_1}:= \exp\{\text{-},\Psi_{t_1}\}_{\text{BV}}\;.\label{def_F_tau}
\end{equation}
Note that $\Psi_{t_1}$ automatically commutes with $S_{\text{bulk}}$:
\begin{equation}
    \{S_{\text{bulk}}, \Psi_{t_1}\}_{\text{BV}} = \{S_{\text{bulk}}, \{S_{\text{bulk}}, I_{t_1}\}_{\text{BV}}\}_{\text{BV}} = \frac{1}{2}\{\{S_{\text{bulk}},S_{\text{bulk}}\}_{\text{BV}}, I_{t_1}\}_{\text{BV}} = 0\;.\label{jacobi_eqn}
\end{equation}
Then the transformation generated by $\Psi_{t_1}$ is 
\begin{equation}\label{delta_tau_A}
    \delta_{t_1}\mathfrak{A}=\underbrace{(\d h_{t_1}+h_{t_1}\d)\,\mathfrak{A}}_{\mathcal{L}_{t_1\partial_t}\mathfrak{A}}+\underbrace{h_{t_1}(\mathfrak{A}\star\mathfrak{A})-(h_{t_1}\mathfrak{A})\star\mathfrak{A}+\mathfrak{A}\star(h_{t_1}\mathfrak{A})}_{t_1[\iota_{\partial_t}\mathfrak{A},\mathfrak{A}]_\star-[t_1\iota_{\partial_t}\mathfrak{A},\mathfrak{A}]_\star}\;,\quad h_{t_1}:=t_1\iota_{\partial_t}\;.
\end{equation}
\begin{theorem}
    Suppose that $t_1\left(X,\overline{X}\right)$ is an arbitrary differentiable function and $F_{t_1}$ defined as in \eqref{def_F_tau}, then
    \begin{enumerate}
        \item[(i)] $F_{t_1}$ is a symmetry of the bulk theory $F_{t_1}^*S_{\textup{bulk}} = S_{\textup{bulk}}$. 
        \item[(ii)] The functional
        \begin{equation}
            S^1 := S_{\textup{bulk}}+F_{t_1}^*S_{\textup{brane}}^0\label{GI_action_on_tilted_m5}
        \end{equation}
        satisfies the master equation $\left\{S^1,S^1\right\}_{\text{BV}}=0$.
        \item[(iii)] $F_{t_1}$ acts on the bulk gauge field by $F_{t_1}^*\mathfrak{A}=\ee^{\delta_{t_1}}\mathfrak{A}$.
    \end{enumerate}
\end{theorem}
\begin{proof}
    (i) By \eqref{jacobi_eqn}, the canonical transformation generated by $\Psi_{t_1}$ leaves $S_{\textup{bulk}}$ invariant.
    
    (ii) A canonical transformation preserves the antibracket. Using (i), we have
    \begin{equation}
        \left\{S^1,S^1\right\}_{\text{BV}}=\left\{F_{t_1}^*(S_{\text{bulk}}+S_{\text{brane}}^0),F_{t_1}^*(S_{\text{bulk}}+S_{\text{brane}}^0)\right\}_{\text{BV}}=F_{t_1}^*\{S_{\text{bulk}}+S_{\text{brane}}^0,S_{\text{bulk}}+S_{\text{brane}}^0\}_{\text{BV}}=0\;,
    \end{equation}
    where the last step is the master equation of the (horizontal) M5-bulk system.

    (iii) This is \eqref{delta_tau_A}. Here, $I_{t_1}$ indeed generates $\mathfrak{A}\mapsto h_{t_1}\mathfrak{A}$, with $h_{t_1}:=t_1\iota_{\partial_t}$, since $h_{t_1}$ is (graded) skew with respect to $\varpi$, that is, $\varpi(h_{t_1}a,b)\pm\varpi(a,h_{t_1}b)\propto\int t_1\iota_{\partial_t}(ab)$. This vanishes as $ab$ is not a 4-form.
\end{proof}

To understand the meaning of $F_{t_1}$ more clearly, we can write down the concrete expansion of $\Psi_{t_1}$:
\begin{equation}
    \Psi_{t_1}=\frac{1}{4\pi^2\varepsilon_1}\int\d P\wedge\d X\wedge t_1\tr\left(A_t\,\D_\star A^++\iota_{\partial_t}A^+\wedge F+\iota_{\partial_t}c^+\wedge\D_\star c+A_t\left[c,c^+\right]_\star+\iota_{\partial_t}A^+\wedge\left[c,A^+\right]_\star\right)\;.
\end{equation}
Then the infinitesimal transformation induced by $F_{t_1}$ can be summarised as in \cref{tab:psi}.
{\renewcommand{\arraystretch}{1.2}
\begin{longtable}{@{}>{\raggedright\arraybackslash}p{3.8cm}>{\raggedright\arraybackslash}p{5.6cm}>{\raggedright\arraybackslash}p{5.2cm}@{}}
\hline
Term in $\Psi_{t_1}$ & Transformation it generates & Meaning \\ \hline
$t_1 A_t\D_\star A^+$ & $\delta A=\D_\star(t_1A_t)$ & gauge transformation with parameter $t_1A_t$ \\
$t_1\iota_{\partial_t}A^+\wedge F$ & $\delta A=t_1\iota_{\partial_t}F$ & trivial symmetry, proportional to the equations of motion \\
$t_1\iota_{\partial_t}c^+\wedge\D_\star c$, $t_1 A_t[c,c^+]_\star$ & $\delta c=t_1\partial_tc+\left(t_1[A_t,c]_\star-[t_1A_t,c]_\star\right)$ & the field-dependent gauge parameters on the tilted brane \\
$t_1\iota_{\partial_t}A^+\wedge[c,A^+]_\star$ & $\delta A=t_1\left[\iota_{\partial_t}A^+,c\right]_\star-\left[t_1\iota_{\partial_t}A^+,c\right]_\star$ & antifields that vanish on-shell \\ \hline
\caption{The infinitesimal transformation induced by $F_{t_1}$.}\label{tab:psi}
\end{longtable}
}
Restricting it to $\Sigma_0$ generates the transformation
\begin{equation}
    \delta A_{\overline{X}}=\underbrace{t_1\partial_t A_{\overline{X}}+\partial_{\overline{X}}t_1A_t}_{\text{naive coupling}}+\underbrace{\left[A_{\overline{X}},t_1 A_t\right]_\star-t_1\left[A_{\overline{X}},A_t\right]_\star}_{\text{correction}}+\underbrace{t_1\left[A^+_{t\overline{X}},c\right]_\star-\left[t_1A^+_{t\overline{X}},c\right]_\star}_{\text{antifield term}}\;,
\end{equation}
which is exactly the modified transformation rule worked out in \cref{sec:5d_CS_Tilted_M5}.

We can also check the result by expanding $F_{t_1}^*$ in $\kappa$. We have
\begin{equation}
    F_{t_1}^* \mathfrak{A} = \phi_{t_1}^*\left(\mathfrak{A}+\kappa\partial_Xt_1(\iota_{\partial_t}\mathfrak{A}) (\partial_P \mathfrak{A})\right)+O\left(\kappa^2\right)\;,\label{FtauA}
\end{equation}
where $\phi_{t_1}(t,P,X):=\left(t+t_1\left(X,\overline{X}\right),P,X\right)$ is the diffeomorphism map from $\Sigma_1$ to $\Sigma_0$. Plug \eqref{FtauA} into \eqref{GI_action_on_tilted_m5}. We have
\begin{align}\label{eq:Sone}
    S^1_{\text{tot}}=&S_{\text{bulk}}+\alpha_s\sum_{m\geq0}\frac{1}{m!}\int\d^2X\,W^{(m+1)}(X)\,\partial_P^m\left[A_{\overline{X}}+\partial_{\overline{X}}t_1A_t\right]_{\Sigma_1}\nonumber\\
    &+\alpha_s\kappa\sum_{m\geq0}\frac{1}{m!}\int\d^2X\,W^{(m+1)}(X)\,\partial_Xt_1\,\partial_P^m\left[A_t\partial_P\left(A_{\overline{X}}+\partial_{\overline{X}}t_1A_t\right)\right]_{\Sigma_1}\nonumber\\
    &+\alpha_s\kappa\sum_{m\geq0}\frac{1}{m!}\int\d^2X\,W^{(m+1)}(X)\,\partial_Xt_1\,\partial_P^m\left[A^+_{t\overline{X}}\partial_Pc\right]_{\Sigma_1}+O\left(\kappa^2\right)\;.
\end{align}
This recovers the expression in \eqref{corrected_interaction}.

\section{ Anomaly Cancellations, Koszul Duality, and Deformation Quantisation}\label{anomaly_cancellations_general}
In this appendix, we review the general principle of anomaly cancellations on defects in the (perturbative) BV formalism with Feynman diagrams. The following arguments are only at a formal level and may suffer from various divergences that must be regularised in appropriate ways. For a more rigorous treatment of this topic, readers are referred to \cite{Costello:2011book,Costello:2016factorization,Costello:2021factorization}. See also \cite{Gaiotto:2024higher,Paquette:2021koszul}.

\subsection{Generalities}\label{generalities}
Given a QFT with action $S[a]=S^{0}[a]+S^{1}[a]$, where $S^{0}[a]$ is its kinetic part and $S^{1}[a]$ is the remaining part, its perturbative effective action $W_{\mathrm{eff}}$ can be defined as
\begin{equation}\label{BV_effective_action}
     \ee^{-W_{\mathrm{eff}}[A]/\hbar} = \int \D a \, \ee^{-(S^0[a]+S^1[a+A])/\hbar} = \ee^{\hbar \partial_{\mathrm{BV} }} \ee^{-S^{1}[A]/\hbar}\;,\quad \partial_{\mathrm{BV}}:=\frac{1}{2} \iint \mathcal{P}^{bc}(x,y) \frac{\delta}{\delta A^b(x)}\frac{\delta}{\delta A^c(y)}\;. 
\end{equation}
Here, $\mathcal{P}$ is the propagator defined with respect to the free BV supercharge $Q_{\mathrm{BV}}^{0}$ such that $Q_{\mathrm{BV}}^{0} \mathcal{P} = -\mathcal{K}_{\mathrm{BV}}$, where $\mathcal{K}_{\mathrm{BV}}$ is the integration kernel of the BV Laplacian. Apply $Q_{\mathrm{BV}}^{0}$ to the left hand side of \eqref{BV_effective_action}, and use $Q^0_{\mathrm{BV}}\ee^{\hbar\partial_{\mathrm{BV}}}=\ee^{\hbar \partial_{\mathrm{BV}}}(Q^0_{\mathrm{BV}}-\hbar\Delta)$ and $\hbar\Delta \ee^{-S^1/\hbar} = (-\Delta S^1+\frac{1}{2\hbar} \{S^1,S^1\}_{\text{BV}})\ee^{-S^1/\hbar}$. We have
\begin{equation}
    Q_{\mathrm{BV}}^{0}\ee^{-W_{\mathrm{eff}}/\hbar}=-\ee^{\hbar\partial_{\mathrm{BV}}}\left(\frac{1}{\hbar} \left(Q_{\mathrm{BV}}^{0}S^1+\frac{1}{2}\left\{S^1,S^1\right\}_{\text{BV}}-\hbar\Delta S^1\right)\ee^{-S^1/\hbar}\right)\;.
\end{equation}
As $\ee^{\hbar\partial_{\mathrm{BV}}}$ is invertible, the quantum master equation is satisfied if and only if $Q_{\mathrm{BV}}^0\ee^{-W_{\mathrm{eff}}/\hbar}=0$.

\paragraph{Applying to the bulk-defect system} Now, let us apply the general principle above to a bulk system coupled to a defect supported on $D$ with action $S_{\mathrm{tot}}[a,\varphi] = S_{\mathrm{bulk}}[a]+ S_{\mathrm{defect}}[a,\varphi]$, where $a$ is the bulk field, and $\varphi$ stands for all the fields on the defect. Denote the background fields for $a$, $\varphi$ by $A$, $\phi$.  We can split the operator $\partial_{\mathrm{BV}}$ into two commuting pieces, $\partial_{\mathrm{BV}} = \partial_{\mathrm{BV}}^{\mathrm{bulk}}+\partial_{\mathrm{BV}}^{\mathrm{defect}}$. Then we have
\begin{equation}\label{e_to_Weff}
    \ee^{-W_{\mathrm{eff}}[A,\phi]/\hbar} = \ee^{\hbar \partial_{\mathrm{BV}}^{\mathrm{bulk}}} \left(\ee^{-S^1_{\mathrm{bulk}}[A]/\hbar} \ee^{\hbar \partial_{\mathrm{BV}}^{\mathrm{defect}}}  \ee^{-S^1_{\mathrm{defect}}[A,\phi]/\hbar}\right)\;.
\end{equation}
The inner factor is the defect theory with its fluctuations integrated out in the background $A$, $\phi$. We can also express it as defect operators by integrating out the fluctuations:
\begin{equation}\label{defect_operator_form}
    \mathcal{T} \exp\left(\hbar^{-1} \int_D A^i\mathcal{O}_i \right) = \int \D \varphi\, \ee^{-S_{\mathrm{defect}}[A,\varphi+\phi]/\hbar} = \ee^{\hbar\partial_{\mathrm{BV}}^{\mathrm{defect}}} \ee^{-S_{\mathrm{defect}}^1[A,\phi]/\hbar}\;.
\end{equation}
The operator $\mathcal{O}_i $ is given by the coefficient of $A^i$ in $-S^1_{\mathrm{defect}}$. We have also required $Q_{\mathrm{BV}}^0\phi=0$ here, i.e., $\phi$ to be on-shell, to guarantee $S^0_{\mathrm{defect}}[\varphi+\phi]=S^0_{\mathrm{defect}}[\varphi]$. This ensures the second equality above to hold. The product $\mathcal{T}$ on the defect is defined by
\begin{equation}
    \mathcal{T}\{ f_1(x_1)\dots f_n(x_n)\}:=\int \D \varphi\, \ee^{-S_{\mathrm{defect}}[0,\varphi+\phi]/\hbar} f_1(\varphi+\phi)(x_1)\dots f_n(\varphi+\phi)(x_n)\;. 
\end{equation}
The second equality in \eqref{defect_operator_form} indicates how this path integral can be computed: the fields at different points are contracted to give defect propagators, and the result is a functional of $\phi$. For $n=2$, the product $\mathcal{T}$ defines a product of defect operators (which depends on the positions of the operators). As the points approach each other, this product gives the OPE $\mathcal{T}\{f(x)g(y)\}=\sum\limits_kc_k(x-y)h_k(y)$. Then the defect operators together with their OPEs form an algebra $\mathcal{A}_{\mathrm{defect}}$. Moreover, the OPEs are associative\footnote{Mathematically, this structure can be formalised by factorization algebras \cite{Costello:2016factorization,Costello:2021factorization}.}.

Now, let us come back to \eqref{e_to_Weff}. By \eqref{defect_operator_form}, it can be written as
\begin{equation}
    \ee^{-W_{\mathrm{eff}}[A,\phi]/\hbar} = \ee^{\hbar \partial_{\mathrm{BV}}^{\mathrm{bulk}}} \left(\ee^{-S^1_{\mathrm{bulk}}[A]/\hbar} \mathcal{T} \exp\left( 
    \hbar^{-1} \int_D A^i\mathcal{O}_i\right)\right) = \ee^{-W_{\mathrm{bulk}}[A]/\hbar} \mathtt{Z}_{D}[A,\phi]\;,
\end{equation}
where $\mathtt{Z}_D$ is the $\mathcal{A}_{\mathrm{defect}}$-valued effective coupling:
\begin{equation}
    \mathtt{Z}_D[A,\phi]:=\frac{\ee^{\hbar\partial_{\mathrm{BV}}^{\mathrm{bulk}}}\left(\ee^{-S^1_{\mathrm{bulk}}[A]/\hbar} \   \mathcal{T} \exp\left(\hbar^{-1} \int_D A^i\mathcal{O}_i\right)\right)}{\ee^{-W_{\mathrm{bulk}}[A]/\hbar}}\;. 
\end{equation}
Here, $W_{\mathrm{bulk}}$ is the effective action of the bulk theory alone, so $\mathtt{Z}_D$ is the expectation value of the defect system in the background $A$. The bulk subdiagrams that do not touch $D$ cancel against $\ee^{W_{\mathrm{bulk}}/\hbar}$. Therefore, every external leg in $\mathtt{Z}_D$ is connected to $D$. Note that $\mathtt{Z}_D$ is computed from the bulk propagators and the vertices with the defect operators seen as elements in $\mathcal{A}_{\mathrm{defect}}$. Suppose that the bulk theory is gauge invariant, i.e., $Q_{\mathrm{BV}}^0\ee^{-W_\mathrm{bulk}/\hbar}=0$. Then we find that the coupled system is gauge invariant if and only if
\begin{equation}
    Q_{\mathrm{BV}}^0 \mathtt{Z}_D = 0\;. 
\end{equation}
In the language of Feynman diagrams, this simply says that the $Q_{\mathrm{BV}}^0$-variation of all the diagrams whose legs are all (directly or indirectly) connected to $D$ is zero.

\paragraph{Defects specified by an algebra} The Lagrangian description has served its role now. As mentioned above, $\mathtt{Z}_D$ only depends on the defect through the operators $\mathcal{O}_i$ and their products. The defect fields are needed only to construct $\mathcal{A}_{\mathrm{defect}}$. Its elements are functions of the on-shell defect fields, and $\mathcal{T}$ deforms their products so that $\mathcal{A}_{\mathrm{defect}}$ is a deformation quantisation of a classical function algebra.

Therefore, we may forget about the defect fields and start from an algebra. A defect is then \mbox{specified} by an algebra $\mathcal{A}_{\mathrm{defect}}$ with coupling $\int_D A^i\mathcal{O}_i$, which enters the path integral through \linebreak $\mathcal{T}\exp{\hbar^{-1}\int_DA^i\mathcal{O}_i}$. Again, using $Q_{\mathrm{BV}}^0\ee^{\hbar\partial_{\mathrm{BV}}} = \ee^{\hbar\partial_{\mathrm{BV}}}(Q_{\mathrm{BV}}^0-\hbar \Delta)$ and the gauge invariance of the bulk theory, we find
\begin{equation}\label{Anomaly_free_condition}
    Q_{\mathrm{BV}}^0 \mathtt{Z}_D = \ee^{W_{\mathrm{bulk}}/\hbar}\ee^{\hbar \partial_{\mathrm{BV}}^{\mathrm{bulk}}}\left(\ee^{-S^1_{\mathrm{bulk}}/\hbar} \mathfrak{D} \left(\mathcal{T}\exp{\hbar^{-1}\int_D A^i\mathcal{O}_i}\right)\right)\;,\quad \mathfrak{D} = Q^0_{\mathrm{BV}} + \{S^1_{\mathrm{bulk}},\text{-}\}_{\text{BV}}-\hbar\Delta\;.
\end{equation}
Therefore, the coupled system is consistent if and only if $\mathfrak{D}\mathcal{T}\exp\left(\hbar^{-1}\int_D A^i\mathcal{O}_i\right)=0$. In other words, the defect must be $\mathfrak{D}$-closed as an observable of the bulk theory.

At the lowest order, $\mathtt{Z}_D\simeq 1+\hbar^{-1} \int_D A^i\mathcal{O}_i$. The condition \eqref{Anomaly_free_condition} says that $\left(Q_{\mathrm{BV}}^0 A^i\right)\mathcal{O}_i$ is a total derivative on $D$. In particular, if $A$ is a gauge field and $Q_{\mathrm{BV}}^0 A^i = \d c^i$, the lowest order of \eqref{Anomaly_free_condition} gives $\d \mathcal{O}_i = 0$.
\footnote{
    If the defect has its own differential $Q_{\mathrm{BV}}^{D}$, the $\mathcal{O}_i$ become components of descent towers, $Q_{\mathrm{BV}}^{D} \mathcal{O}_i^{(k)}= \d \mathcal{O}_i^{(k-1)}$, and the bracket $[\mathcal{O}_i,\mathcal{O}_j]$ should be defined by the secondary product of \cite{Beem:2018fng,Oh:2019mcg}.
}
 At higher orders, the quantum effects will enter this computation, and the consistency condition will require the products in $\mathcal{A}_{\mathrm{defect}}$ to satisfy non-trivial relations.

\paragraph{Two examples of defect algebras} Let us illustrate our construction of the defect algebra $\mathcal{A}_{\mathrm{defect}}$ with some examples: one Lagrangian defect in 1d and one non-Lagrangian defect in 2d.
\begin{enumerate}
    \item \textbf{A topological line defect:} Let $D$ be $\mathbb{R}^1$ and carry a free first-order bosonic system, $Q_{\mathrm{BV}}^{0}=\d$, $S^0_{\mathrm{defect}} = -\int_Db \d \overline{b}$. The propagator of this system is $\langle b(t) \overline{b}(t')\rangle = \hbar \theta(t-t')$. The eoms are $\d b=\d \overline{b}= 0$. Therefore, the background $\phi=\left(\beta,\overline{\beta}\right)$ is constant, and the operators can be represented by functions $f\left(\overline{\beta},\beta\right)$. In particular, we have
    \begin{equation}
        \mathcal{T}\{\beta_t \overline{\beta}_{t'}\} = \overline{\beta}_{t'}\beta_t +\hbar\theta(t-t')\;.
    \end{equation}
    Here, the lower indices mark at which point on $D$ these operators are inserted. Its jump at $t=t'$ gives the canonical commutation relation $\left[\beta,\overline{\beta}\right]=\hbar$, so $\mathcal{A}_{\mathrm{defect}}$ is the Weyl algebra.
    \item \textbf{A holomorphic surface defect:} Without a Lagrangian, let us give $\mathcal{A}_{\mathrm{defect}}$ directly. Consider the Heisenberg algebra of a chiral boson at level $\psi_0$, generated by a holomorphic current $J(z)$ with the product
    \begin{equation}
        \mathcal{T}\{J(w)J(z)\} = \frac{\psi_0}{(w-z)^2}+:J(w)J(z):\;,
    \end{equation}
    where $:J(w)J(z):$ is regular at $z=w$. This abstract current algebra can be coupled to a free abelian gauge field $A$ by $\int J \d z \wedge A$. The classical BV equation is automatically satisfied since $\d (J\d z)=0$. As we will see in \cref{app:subsec_feynman_in_practice}, at the next order, $Q_{\mathrm{BV}}^0$ will act on diagrams with two $J$ insertions, and its variation picks up a double pole
    \begin{equation}
        \oint c(w) \frac{\psi_0 \d w}{(w-z)^2} =2\pi \ii \psi_0 \partial c(z)\;.
    \end{equation}
    This is the well-known \emph{chiral anomaly}. It cannot be cancelled unless there is an appropriate interaction in the bulk. One may understand this as a perturbative formulation of the \emph{anomaly inflow}.
\end{enumerate}

\subsection{Computation with Feynman Diagrams in Practice}\label{app:subsec_feynman_in_practice}
We can expand $\mathtt{Z}_D$ in powers of $\hbar$, which now only counts the bulk loops as the defect algebra is treated exactly. The diagrams are also graded by the number $n$ of external legs. Therefore, we require $Q_{\mathrm{BV}}^0\mathtt{Z}_D=0$ to hold separately for each order of $\hbar$ and each $n$.

\begin{figure}[htbp]
    \centering
    \includegraphics{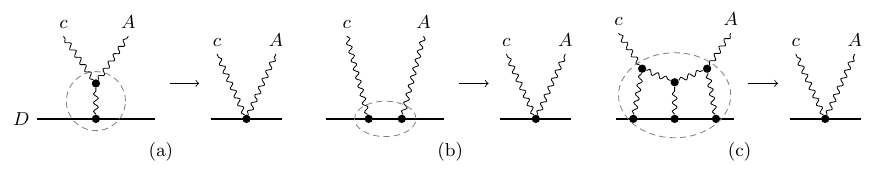}
    \caption{Collisions contributing to $Q^{0}_{\mathrm{BV}}\mathtt{Z}_{D}$. (a) A bulk vertex meets an insertion. (b) Two insertions collide: their commutator or OPE. At the tree level, (a) and (b) cancel, which gives \eqref{tree_level_commutation_relation}. (c) The two-loop diagram of \cite{Costello:2017dso}; its collision, upon regularisation, gives the anomaly whose cancellation deforms $U(\mathfrak{g}[[z]])$ into the Yangian.}
\label{fig:collisions}
\end{figure}

The variation of each diagram commonly localises where the points collide. In general, we can write a diagram as an integral
\begin{equation}
    \Gamma = \int_{\mathrm{Conf}_{\Gamma}}\omega_{\Gamma}
\end{equation}
over the configuration space $\mathrm{Conf}_{\Gamma}$ of the bulk vertices and defect insertions, where no points collide\footnote{Physically, this means that the integrals are defined by some kind of point-splitting regularisation.}. The integrand $\omega_{\Gamma}$ is built from the propagators, external legs and defect operators. For the holomorphic-topological theories we are mostly interested in, $Q^0_{\mathrm{BV}}$ acts as the (holomorphic-topological) exterior derivative $\d=\sum\limits_{\text{top dir}}\d +\sum\limits_{\text{hol dir}}\overline{\partial}$. By Stokes' theorem, we have
\begin{equation}
    Q_{\mathrm{BV}}^0\Gamma = \int_{\mathrm{Conf}_{\Gamma}} \d \omega_{\Gamma} = \sum_{\mathrm{C}}\int_{\partial_{\mathrm{C}}\mathrm{Conf}_{\Gamma}} \omega_{\Gamma}\;,
\end{equation}
where $\mathrm{C}$ runs over the sets of two or more points, and $\partial_{\mathrm{C}}\mathrm{Conf}_{\Gamma}$ is the boundary of $\mathrm{Conf}_{\Gamma}$ where points in $\mathrm{C}$ collide. For instance, for two insertions at $x,y\in D$ as in (b) of \cref{fig:collisions}, the variation is
\begin{equation}\label{bracket_product}
    \int_{x\neq y} \d\left(c^i(x) \mathcal{T}\{\mathcal{O}_i(x)\mathcal{O}_j(y)\} \right)= -\oint_{S_y^{p-1}} c^i(x)\mathcal{T}\{\mathcal{O}_i(x)\mathcal{O}_j(y)\},
\end{equation}
where $p=\dim D$ and $S_y^{p-1}$ is a small sphere around $y$. 

We can classify the possible collisions into four kinds:
\begin{itemize}
    \item two bulk vertices, whose contributions cancel by the quantum master equation of the bulk theory;
    \item a bulk vertex and a defect insertion, where the bulk propagator between them shrinks to a point\footnote{This gives the term $\left\{S^1_{\mathrm{bulk}}, O_D\right\}_{\text{BV}}$.};
    \item two defect insertions, where the operator product is singular\footnote{This picks out the commutator for line defects or the singular part of the OPEs for higher-dimensional defects.};
    \item three or more points at once, which require a  regularisation and may produce further genuine quantum anomalies.
\end{itemize}
The latter three are also plotted in \cref{fig:collisions}\footnote{Here, the ghost legs carry $c$ instead of $\mathrm{d}c$ as in \cref{fig:tree_level_anomaly_cancellation}, and the two are related by Stokes' theorem as in \eqref{bracket_product}.}.

A non-vanishing sum signals $\mathfrak{D}\mathcal{T}\ee^{\hbar^{-1}\int_D A^i\mathcal{O}_i}\neq0$, i.e., an anomaly localised on $D$. It must be cancelled by modifying the coupling, such as by adding counterterms or by deforming the algebra $\mathcal{A}_{\mathrm{defect}}$.

\subsection{Relations to Koszul Duality and Deformation Quantisation}\label{Koszulduality}
At the tree level with two external legs, only the collisions of types (a) and (b) in \cref{fig:collisions} would contribute, and their cancellation has a simple algebraic meaning. In general, the bulk fields near $D$, together with their interactions and gauge transformations, can be packed into an $L_{\infty}$ algebra $\mathfrak{g}_D$ \cite{Costello:2011notes,Jurco:2018sby}. For a CS-type theory, $\mathfrak{g}_D$ is the Lie algebra of gauge transformations near $D$. For example, we have $\mathfrak{g}_D = \mathfrak{g}[[z]]$ for topological line defects in the 4d holomorphic-topological Chern--Simons theory. Let $\mathtt{t}_i$ be a basis of $\mathfrak{g}_D$ with $[\mathtt{t}_i,\mathtt{t}_j]=f_{ij}^k\mathtt{t}_k$, we can expand the bulk fields near $D$ as $A=A^i\mathtt{t}_i$ so that the coupling $\int_D A^i\mathcal{O}_i$ assigns a defect operator $\mathcal{O}_i$ to each $\mathtt{t}_i$. The cancellation between (a) and (b) then requires
\begin{equation}\label{tree_level_commutation_relation}
    [\mathcal{O}_i,\mathcal{O}_j] = \hbar f_{ij}^k \mathcal{O}_k\;,
\end{equation}
where $[\mathcal{O}_i,\mathcal{O}_j]:=-\oint_{S_y^{p-1}} \mathcal{T}\{\mathcal{O}_i(x)\mathcal{O}_j(y)\}$ is the bracket defined as in \eqref{bracket_product}. For a line defect, this is the familiar condition for the gauge invariance of a Wilson line.

This is where \emph{Koszul duality} enters. Equation \eqref{tree_level_commutation_relation} says that $\mathtt{t}_i\mapsto \hbar^{-1} \mathcal{O}_i$ is a homomorphism from $\mathfrak{g}_D$ to $\mathcal{A}_{\mathrm{defect}}$. By the universal property of enveloping algebras, this is the same as an algebra map from the universal enveloping algebra $U(\mathfrak{g}_D)$ into $\mathcal{A}_{\mathrm{defect}}$. In turn, $U(\mathfrak{g}_D)$ is the Koszul dual $C^*(\mathfrak{g}_D)^!$ of the Chevalley--Eilenberg algebra $C^*(\mathfrak{g}_D)$, which describes the classical bulk operators near $D$. The bulk thus determines a universal defect algebra, and every consistent defect is a representation of it (at the tree level).

\paragraph{Bulk interactions and deformation quantisation} Equation \eqref{tree_level_commutation_relation} also shows how an interacting bulk requires deformation quantisation on the defect. If the defect theory is Lagrangian, the coupling may be seen as the moment map for an action of $\mathfrak{g}_D$ on the defect phase space, and \eqref{tree_level_commutation_relation} is its quantisation. For a general line defect, the Koszul dual $U(\mathfrak{g}_D)$ generated by $\mathcal{O}_i$ can be seen as a deformation quantisation of the functions on $\mathfrak{g}_D^*$ with the Lie--Poisson bracket specified by the bulk interaction.

Beyond the tree level, quantum corrections will further deform this quantisation. They come from bulk loop diagrams such as \cref{fig:collisions}(c) where three or more points collide and produce anomalies. In this way, the anomaly cancellation condition adds $\hbar$-corrections to the relations among $\mathcal{O}_i$ order by order. In the 4d holomorphic-topological Chern--Simons theory, these corrections deform $U(\mathfrak{g}[[z]])$ to the Yangian $Y(\mathfrak{g})$. The 5d Chern--Simons case is described below.

\paragraph{The 5d Chern--Simons Theory} Consider the 5d Chern--Simons theory with gauge algebra $\mathfrak{gl}_K$ on $\mathbb{R}_t\times\mathbb{C}_P\times\mathbb{C}_X^\times$, whose holomorphic coordinates are non-commutative, i.e., $[P,X]=\kappa$. For a line defect along $\mathbb{R}_t$, the transverse modes give $\mathfrak{g}_D =\mathfrak{gl}_K\otimes \mathrm{Diff}_{\kappa}(\mathbb{C}^{\times})$, where $\mathrm{Diff}_{\kappa}(\mathbb{C}^{\times})$ is the algebra of differential operators on $\mathbb{C}_X^{\times}$ with $P$ acting as $\kappa\partial_X$. It is expected that the bulk loops deform its Koszul dual $U(\mathfrak{g}_D)$ into the affine Yangian of $\mathfrak{gl}_K$. For a surface defect along $\mathbb{C}_X^{\times}$, the algebra $\mathfrak{g}_D$ is the local Lie algebra of $\mathfrak{gl}_K$-valued differential operators on $\mathbb{C}_X^{\times}$, and $U(\mathfrak{g}_D)$ of the M5-branes is the $\mathfrak{gl}_K$-extended $\mathcal{W}_{1+\infty}$ algebra \cite{Costello:2016nkh}. The intersection of the two defects gives intertwiners, which are the matrix-extended Miura operators \cite{Ishtiaque:2024orn,Ashwinkumar:2024vys}.

\section{Anomaly Cancellations on M5-Branes}\label{appendix:proof_anomaly_cancellations}
We have discussed the gauge invariance of the bulk theory and the coupled system for a general QFT, as well as the connections to Koszul duality, in the above appendix. In this appendix, we shall go through the anomaly cancellations on the horizontal and the tilted M5-branes in more detail.

\subsection{Anomaly Cancellations on Horizontal M5-Branes}\label{appendix:anomaly_cancellation_horizontal_M5}
\begin{figure}[htbp]
    \centering
    \includegraphics[width=1\linewidth]{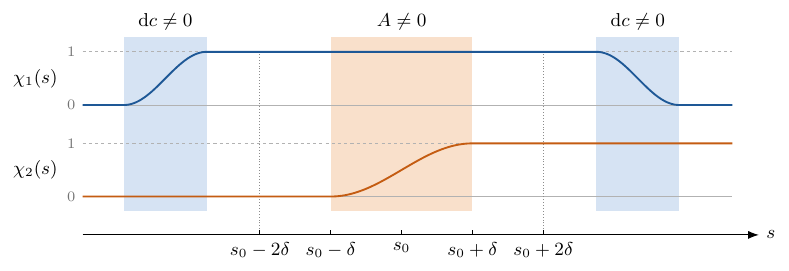}
    \caption{Supports of the trial configuration $c=\chi_1(s)\xi_1$, $A=\mathrm{d}\left(\chi_2(s)\xi_2\right)$ used in the proof, plotted against the radial time $s=\mathrm{Re}X$.}
    \label{fig:support_of_trial_function}
\end{figure}

Let us give a proof of the anomaly cancellation condition \eqref{charge_anomaly_cancellation} for the horizontal M5-branes. First, let us show that \eqref{tree_diagrams_cancellation} implies \eqref{charge_anomaly_cancellation}. Recall that $s=\mathrm{Re}X$. Take
\begin{equation}\label{trial_config}
    c = \chi_1(s)\xi_1\;,\quad A_{\overline{X}} = \frac{1}{2}\chi_2'(s)\xi_2\;.
\end{equation}
Here, the function $\chi_1$ is a plateau function: it has compact support, and $\chi_1(s)=1$ for $s_0-2\delta\le s\le s_0+2\delta$. The function $\chi_2$ is a smooth step: $\chi_2(s)=0$ for $s\le s_0-\delta$, and $\chi_2(s)=1$ for $s\ge s_0+\delta$. Hence, $\chi_2'$ is supported in $[s_0-\delta,s_0+\delta]$, whereas $\chi_1'$ is supported in two intervals, one below $s_0-2\delta$ and one above $s_0+2\delta$. See \cref{fig:support_of_trial_function}.
\begin{lemma}\label{lemma:countour_integral}
    Let $s_0-2\delta<s_i<s_0-\delta$ and $s_0+\delta<s_f<s_0+2\delta$, and let $R=\{s_i<s<s_f\}$ be the corresponding annulus on the cylinder. Let $\mathrm{K}(f,g)=\sum\limits_{k,l\leq N}\mathrm{K}_{kl}(X)\partial_X^kf\partial_X^lg$ with holomorphic coefficients $\mathrm{K}_{kl}$, and let $\varphi$, $\gamma$ be holomorphic on $\overline{R}$. Then
    \begin{equation}
        \int_R\d^2X\,\mathrm{K}\left(\varphi,\partial_{\overline{X}}(\chi_2\gamma)\right)=-\oint\d X\,\mathrm{K}(\varphi,\gamma)\;,
    \end{equation}
    where the right hand side may be evaluated on any circle $s=\textup{const.}$ in $\overline{R}$.
\end{lemma}
\begin{proof}
By holomorphicity of $K_{kl}$ and $\partial_X^k\varphi$, the integrand equals $\partial_{\overline{X}}\mathrm{K}(\varphi,\chi_2\gamma)$. By Stokes' theorem the integral is $-\left(\oint\d X\,\mathrm{K}(\varphi,\chi_2\gamma)\right)_{s=s_i}^{s=s_f}$. Near $s=s_i$, we have $\chi_2\equiv0$. Near $s=s_f$ we have $\chi_2\equiv1$. Therefore, only $-\oint_{s=s_f}\d X\,\mathrm{K}(\varphi,\gamma)$ would survive. Its integrand is holomorphic, so the circle can be moved anywhere in $\overline{R}$.
\end{proof}
Plugging \eqref{trial_config} into the three variations then gives \eqref{charge_anomaly_cancellation}\footnote{For \cref{fig:tree_level_anomaly_cancellation}(a), we have also applied the standard results of radial quantisation.}.

Now, let us show that \eqref{charge_anomaly_cancellation} implies \eqref{tree_diagrams_cancellation}. The sum of the three variations is of the form $\sum\limits_{a,b}\int\d^2X\,\mathrm{K}^{ab}\left(\partial_P^{a-1}c,\partial_P^{b-1}A_{\overline{X}}\right)$, with each $\mathrm{K}^{ab}$ as in Lemma~\ref{lemma:countour_integral}. Integrating by parts in $X$ gives
\begin{equation}
    \sum_{a,b}\int\d^2X\,\left(\partial_P^{a-1}c\right)\mathcal{D}^{ab}\left(\partial_P^{b-1}A_{\overline{X}}\right)\;,\quad\mathcal{D}^{ab}=\sum_{l\leq N}D^{ab}_l(X)\partial_X^l\;,
\end{equation}
with $D^{ab}_l$ single-valued and holomorphic. Since the $P$-derivatives of $c$ and $A_{\overline{X}}$ on the brane are arbitrary and independent, \eqref{tree_diagrams_cancellation} is equivalent to $D^{ab}_l\equiv 0$ for all $a,b,l$.

For any gauge parameters $\xi_1,\xi_2$, let $\varphi_a:=\partial_P^{a-1}\xi_1$ and
$\gamma_b:=\partial_P^{b-1}\xi_2$ on the brane. These are single-valued holomorphic functions of $X$. Evaluating the three variations on the trial configuration as above gives
\begin{equation}
    [Q(\xi_1),Q(\xi_2)]-Q([\xi_1,\xi_2]_{\star})-Z(\xi_1,\xi_2)=\sum_{a,b}\oint\d X\,\mathrm{K}^{ab}(\varphi_a,\gamma_b)=\sum_{a,b}\oint\d X\,\varphi_a\mathcal{D}^{ab}(\gamma_b)\;.
\end{equation}
We have used the integration by parts for $\oint\d X$ in the last step. By \eqref{charge_anomaly_cancellation}, the left hand side vanishes. Take $\xi_1,\xi_2$ with $\varphi_{a'}=\delta_{aa'}\ee^{pX}$ and $\gamma_{b'}=\delta_{bb'}\ee^{qX}$, where $p,q\in\mathbb Z$. Then
\begin{equation}
    0=\oint\d X\,\ee^{pX}\mathcal{D}^{ab}\left(\ee^{qX}\right)=2\pi\ii\sum_lq^l\left(D^{ab}_l\right)_{p+q}\;,
\end{equation}
where $D_l(X)=\sum\limits_r(D_l)_r\ee^{-rX}$. For fixed $r=p+q$, the right hand side is a polynomial in $q$ of degree at most $N$ that vanishes for any integer $q$. Therefore, $(D^{ab}_l)_r=0$. Since $r$ is arbitrary, we have $D^{ab}_l\equiv0$.

\subsection{Anomaly Cancellations on Tilted M5-Branes}\label{appendix:anomaly_cancellation_tilted_M5}
Now, let us turn to the more general case of tilted M5-branes. We shall show that the tree-level anomaly cancellation condition is exactly the same as that of the horizontal case.

As we have seen above, the gauge-invariant coupling between tilted M5-branes and the bulk theory is more complicated. Here, we shall make a simple argument that avoids computing all diagrams. We first note that the transformation map $F_{t_1}$ defined in \cref{app:all_order_existence_of_tilted_brane} satisfies the following properties:
\begin{enumerate}[label=(F\arabic*)]
    \item $F_{t_1}$ preserves the bulk action and the anti-bracket. Hence, for any functional $G$ of the bulk fields,
    \begin{equation}
        \{S_{\mathrm{bulk}},F_{t_1}^*G\}_{\text{BV}} = F_{t_1}^*\{S_{\mathrm{bulk}},G\}_{\text{BV}}\;.\label{a_tem_ref}
    \end{equation}
    It follows that $F^*_{t_1}$ commutes with $\{S_{\mathrm{bulk}},\text{-}\}_{\text{BV}}$. 
    \item The linear part of $F_{t_1}$ is the pullback of $\phi_{t_1}(t,P,X)=(t+t_1,P,X)$. We have
    \begin{equation}
        F_{t_1}^*A = \widetilde{A}+O\left(A^2\right)\;,\quad F_{t_1}^*c = \widetilde{c}+c_1+O\left(A^2c\right)\;,
    \end{equation}
    where $\widetilde{A} = \phi_{t_1}^*A$, $\widetilde{c} = \phi^*_{t_1} c$, and $c_1$ is a bilinear in $A$ and $c$.
\end{enumerate}

In general, the perturbative anomaly is a functional of $c$, $A$ and is linear in $c$. We denote the anomaly of a tilted brane by $\mathrm{A}_{t_1}[c,A]$ and that of its horizontal projection by $\mathrm{A}_0[c,A]$. We may expand them in $A$ as
\begin{equation}
    \mathrm{A}[c,A] = \mathrm{A}^{(0)}[c]+\mathrm{A}^{(1)}[c,A]+\mathrm{A}^{(2)}[c,A,A]+\dots\;.
\end{equation}
For the horizontal brane, we have seen that $\mathrm{A}^{(0)}_0[c]=-S^0[\d c]=0$ and that $\mathrm{A}_{0}^{(1)}=0$ is equivalent to the anomaly cancellation condition \eqref{charge_anomaly_cancellation}.

\paragraph{Anomalies at the tree level} Given a brane coupling $I$, the tree-level $\hbar^0$ anomalies come from the following two types of diagrams:
\begin{itemize}
    \item $Q_{\mathrm{BV}}^0=\{S^0,\text{-}\}_{\text{BV}}$ acts linearly on a vertex of $I$, and the product of operators on the brane are realised by their OPEs. 
    \item A cubic bulk vertex is connected to a vertex of $I$ by a contracted propagator.
\end{itemize}
Let us denote by $\mathcal{T}\ee^{-I}$ the OPE expansion of $\ee^{-I}$. The anomaly is then
\begin{equation}
    Q_{\mathrm{BV}}^0\left(\mathcal{T}\ee^{-I}\right)+\left\{S^1_\text{bulk},\mathcal{T}\ee^{-I}\right\}_{\text{BV}}=\left\{S_{\mathrm{bulk}},\mathcal{T}\ee^{-I}\right\}_{\text{BV}}\;.
\end{equation}
Now, we apply this to the tilted M5-brane and use \eqref{a_tem_ref}. The tree-level anomaly is
\begin{equation}
    \left\{S_{\mathrm{bulk}}, \mathcal{T}\ee^{-F^{*}_{t_1}S^0}\right\}_{\text{BV}}=\left\{S_{\mathrm{bulk}},F_{t_1}^*\left(\mathcal{T}\ee^{-S^0}\right)\right\}_{\text{BV}}=F_{t_1}^*\left\{S_{\mathrm{bulk}},\mathcal{T}\ee^{-S^0}\right\}_{\text{BV}}\;.
\end{equation}
In other words, the anomaly of the tilted brane and the horizontal brane are related by
\begin{equation}
    \mathrm{A}_{t_1}[c,A]=\mathrm{A}_0[F_{t_1}^*c,F_{t_1}^*A]\;.
\end{equation}
This expression can be further expanded to give
\begin{equation}
    \mathrm{A}_{t_1}[c,A] = -S^0[\d \widetilde{c}]+ \left( \mathrm{A}^{(1)}_0[\widetilde{c},\widetilde{A}] -S^0[\d c_1]\right) + O\left(cA^2\right)\;.
\end{equation}
The two $S^0[\d f]$ terms are identically zero, and hence the quadratic term is given by the pullback of the anomaly of the horizontal M5-brane:
\begin{equation}
    \mathrm{A}_{t_1}^{(1)}[c,A] = \mathrm{A}^{(1)}_0[\phi_{t_1}^*c,\phi_{t_1}^*A]\;.
\end{equation}
Therefore, the anomaly cancellation condition of the tilted M5-brane must have exactly the same form as that of the horizontal M5-brane at the order of $\hbar^0$.

\addcontentsline{toc}{section}{References}
\bibliographystyle{ytamsalpha}
\bibliography{references}

\end{document}